\documentclass[aps,prx,twocolumn,floatfix,preprintnumbers,superscriptaddress,amsmath,amssymb,longbibliography]{revtex4-2}
\usepackage{xcolor,bm,lineno,multirow,times}%
\usepackage{physics}
\usepackage{rotating}
\usepackage{verbatim}
\usepackage{graphicx,tabularx}
\usepackage[multiple]{footmisc}
\usepackage[sort&compress]{natbib}
\usepackage[T1]{fontenc}
\usepackage{soul}
\usepackage{dcolumn}
\usepackage{bm}
\usepackage[version=4]{mhchem}
\usepackage{booktabs}
\usepackage{gensymb}
\usepackage{color}
\usepackage{CJKutf8}
\usepackage[hypertexnames=false,colorlinks=true,urlcolor=blue,linkcolor=blue,citecolor=blue]{hyperref}
\usepackage[section]{placeins}

\def\KNSO{K$_2$Ni$_2$(SeO$_3$)$_3$}

\newcommand{\KNSOs}{K$_2$Ni(SeO$_3$)$_2$}
\newcommand{\muB}{\mu_{\mathrm B}}
\newcommand{\figmodel}{Fig.~\ref{fig:se1order}(b)}
\preprint{}

\makeatletter
\let\OriginalCitation\citation
\def\citation#1{%
  \OriginalCitation{#1}%
  \@for\key:=#1\do{\global\@namedef{articleRef@\key}{}}}
\newcommand{\StartSICitations}{\let\citation\OriginalCitation}
\newcommand{\MarkSICitations}{\immediate\write\@auxout{\string\StartSICitations}}
\long\def\SkipReference#1\BibitemShut#2{}
\newcommand{\FilterReferences}[1]{%
  \let\PrintReference\bibitem
  \def\bibitem[##1]##2{%
    \@ifundefined{articleRef@##2}{#1{\SkipReference}{\PrintReference[##1]{##2}}}%
                                {#1{\PrintReference[##1]{##2}}{\SkipReference}}}}
\newcommand{\ArticleReferences}{%
  \def\bibpreamble{\FilterReferences\@firstoftwo}
  \bibliography{references}%
  \let\bibpreamble\@empty
  \edef\ArticleRefCount{\number\c@NAT@ctr}}
\newcommand{\SIReferences}{%
  \begingroup
  \FilterReferences\@secondoftwo
  \let\bibsection\@empty
  \def\thebibliography##1{\NAT@thebibliography{##1}\setcounter{NAT@ctr}{\ArticleRefCount}}%
  \let\endthebibliography\endNAT@thebibliography
  \endgroup}
\makeatother

\begin{document}

\title{
Disentangling Disorder and Quantum Fluctuations in a Triangular Bilayer Antiferromagnet
}

\author{Bhushan Thipe}\thanks{These authors contributed equally to this work.}
\affiliation{Department of Physics \& Astronomy, Louisiana State University, Baton Rouge, LA 70803, USA}
\author{Yi Xu (\begin{CJK*}{UTF8}{gbsn}徐熠\end{CJK*})}
\thanks{These authors contributed equally to this work.}
\affiliation{Department of Physics and Astronomy, Rice University, Houston, Texas 77005, USA}
\affiliation{Department of Physics, Cornell University, Ithaca, NY 14853, USA}
\author{Joseph A. Paddison}
\affiliation{Neutron Scattering Division, Oak Ridge National Laboratory, Oak Ridge, TN 37830, USA}
\author{David Dahlbom}
\affiliation{Neutron Scattering Division, Oak Ridge National Laboratory, Oak Ridge, TN 37830, USA}
\author{Barry Winn}
\affiliation{Neutron Scattering Division, Oak Ridge National Laboratory, Oak Ridge, TN 37830, USA}
\author{Alexander I. Kolesnikov}
\affiliation{Neutron Scattering Division, Oak Ridge National Laboratory, Oak Ridge, TN 37830, USA}
\author{\\Matthew B.~Stone}
\affiliation{Neutron Scattering Division, Oak Ridge National Laboratory, Oak Ridge, TN 37830, USA}
\author{Qiang Zhang}
\affiliation{Neutron Scattering Division, Oak Ridge National Laboratory, Oak Ridge, TN 37830, USA}
\author{Jue Liu}
\affiliation{Neutron Scattering Division, Oak Ridge National Laboratory, Oak Ridge, TN 37830, USA}
\author{Shengzhi Zhang}
\affiliation{National High Magnetic Field Laboratory, Los Alamos National Laboratory, Los Alamos, New Mexico 87545, USA}
\author{Minseong Lee}
\affiliation{National High Magnetic Field Laboratory, Los Alamos National Laboratory, Los Alamos, New Mexico 87545, USA}
\author{Olha Pokhvata}
\affiliation{Department of Chemistry, Louisiana State University, Baton Rouge, LA 70803, USA}
\author{Sviatoslav Baranets}
\affiliation{Department of Chemistry, Louisiana State University, Baton Rouge, LA 70803, USA}
\author{\\David P.~Young}
\affiliation{Department of Physics \& Astronomy, Louisiana State University, Baton Rouge, LA 70803, USA}

\author{Juraj Hasik}
\affiliation{Institute for Theoretical Physics and Delta Institute for Theoretical Physics, University of Amsterdam, Science Park 904, 1098 XH Amsterdam, The Netherlands}
\affiliation{Department of Physics, University of Zurich, Winterthurerstrasse 190, 8057 Zurich, Switzerland}

\author{Philippe~Corboz}
\affiliation{Institute for Theoretical Physics and Delta Institute for Theoretical Physics, University of Amsterdam, Science Park 904, 1098 XH Amsterdam, The Netherlands}

\author{Kipton Barros}
\affiliation{Theoretical Division and CNLS, Los Alamos National Laboratory, Los Alamos, New Mexico 87545, USA}

\author{Andriy H. Nevidomskyy}
\affiliation{Department of Physics and Astronomy, Rice University, Houston, Texas 77005, USA}
\affiliation{Rice Center for Quantum Materials and Advanced Materials Institute, Rice University, Houston, Texas 77005, USA}
\affiliation{Division of Condensed Matter Physics and Materials Science, Brookhaven National Laboratory, Upton, New York 11973, USA}

\author{Xiaojian Bai}
\email{xbai@lsu.edu}
\affiliation{Department of Physics \& Astronomy, Louisiana State University, Baton Rouge, LA 70803, USA}
\date{\today}

\begin{abstract}
Excitation continua in frustrated magnets are often interpreted as signatures of quantum many-body effects, yet quenched disorder can produce similarly broad spectra. Here we investigate their interplay in the spin-1 triangular bilayer antiferromagnet K$_2$Ni$_2$(SeO$_3$)$_3$. Inelastic neutron scattering reveals a broad continuum that dominates the spectrum over much of the Brillouin zone, while sharp excitations persist near the ordering wave vector. Motivated by the local crystal structure, we develop a microscopic model in which positional disorder of Se produces correlated variations in the exchange interactions around triangular plaquettes. The local threefold symmetry of the exchange interactions helps preserve both the sharp collective modes and the observed one-third magnetization plateau despite strong exchange variations. Spin-wave calculations show that exchange disorder predominantly redistributes spectral weight within the one-magnon band, whereas quantum fluctuations renormalize the dispersion and generate a continuum above it. The two effects are nevertheless intertwined, as exchange disorder smears out the signatures of van Hove singularities in the two-magnon continuum.
\end{abstract}

\maketitle

\begin{figure*}[t]
  \centering
  \includegraphics[width=0.95\textwidth]{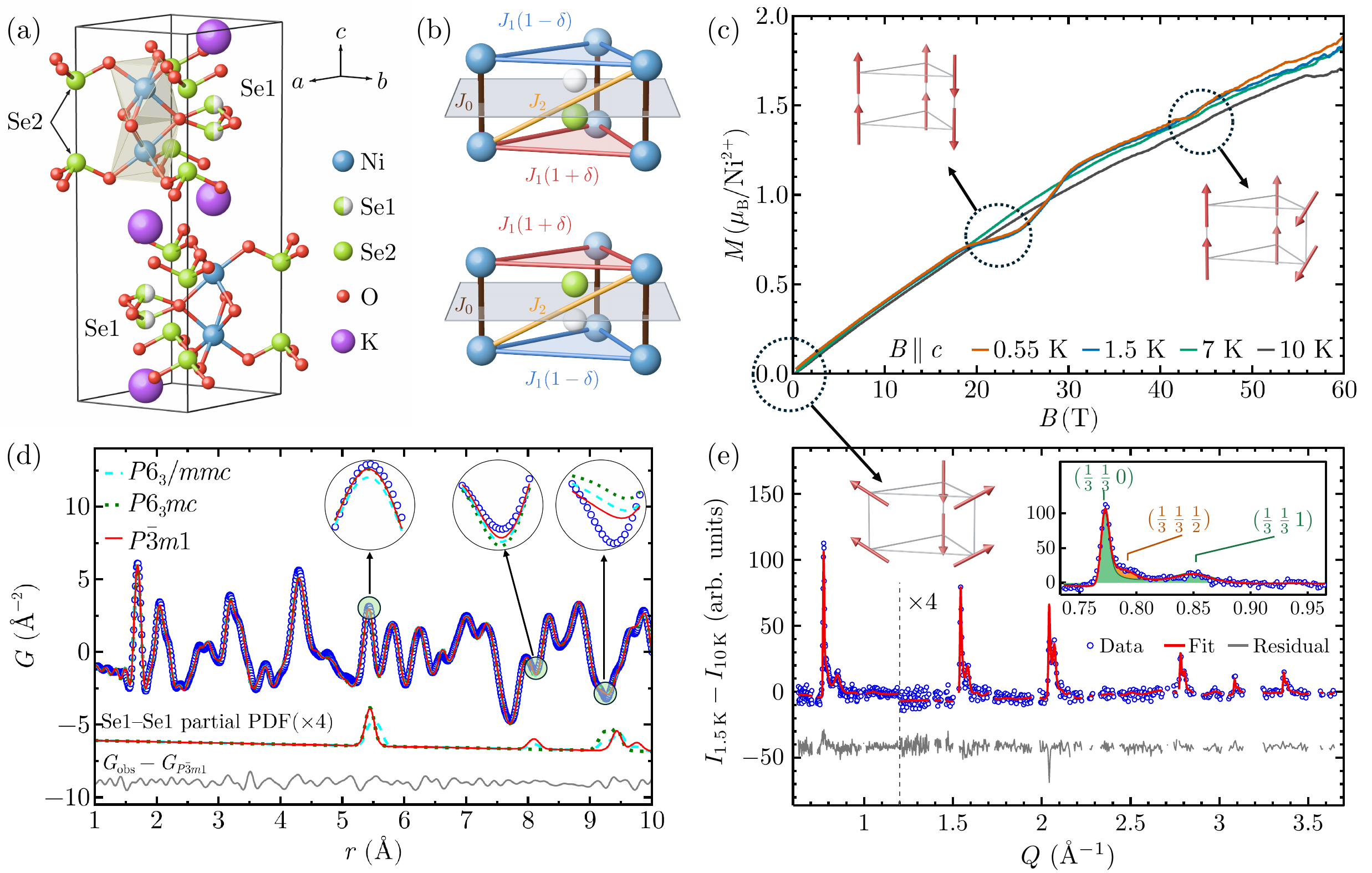}
  \caption{(a) Average crystal structure of K$_2$Ni$_2$(SeO$_3$)$_3$ with space group $P6_3/mmc$. The outlined unit cell shows the face-sharing NiO$_6$ octahedra as polyhedra (top) and in a ball-and-stick representation (bottom).
(b) Exchange interactions for the two Se1 configurations. Green and white spheres denote occupied and vacant Se1 positions, respectively. The three in-plane bonds strengthen together in one sheet (red) and weaken in the other (blue).
(c) Pulsed-field magnetization for $B\parallel c$, calibrated against PPMS measurements between 2 and 9~T. Arrows indicate the corresponding spin configurations.
(d) Neutron PDF at 100~K. The average ($P6_3/mmc$), polar ($P6_3mc$), and antipolar ($P\bar{3}m1$) models (Fig.~\ref{fig:SI_se1_order}) yield $R_w=0.118$, 0.120, and 0.116, respectively, over $0.5\leq r\leq10$~\AA. Both local models better reproduce the peak height near 5.4~\AA, while the minima near 8.1 and 9.2~\AA\ favor antipolar stacking. The Se1--Se1 partial PDFs and the residual for the antipolar model are offset for clarity.
(e) Difference between the zero-field neutron powder diffraction patterns measured on POWGEN at 1.5 and 10~K. The red line shows the fit for the illustrated $120^\circ$ Y structure with ferromagnetic dimers. The fit yields an interbilayer correlation length of $\xi_c=21.0(9)$~\AA. The inset highlights the contributions from $\mathbf{k}_1=(\tfrac{1}{3},\tfrac{1}{3},0)$ (green) and $\mathbf{k}_2=(\tfrac{1}{3},\tfrac{1}{3},\tfrac{1}{2})$ (orange). Intensities above $1.2$~\AA$^{-1}$ are multiplied by four. The residual (gray) is offset vertically.}
  \label{fig:se1order}
\end{figure*}

\textit{Introduction}---The microscopic origin of excitation continua in quantum magnets is a central question in frustrated magnetism~\cite{maStaticDynamicalProperties2016,itoStructureMagneticExcitations2017,macdougalAvoidedQuasiparticleDecay2020,mourigalFractionalSpinonExcitations2013,banerjeeNeutronTomographyMagnetic}. In ordered antiferromagnets, for example, longitudinal spin fluctuations can excite magnon pairs directly, producing a continuum alongside sharp one-magnon bands~\cite{hubermanTwomagnonExcitationsObserved2005,mourigalDynamicalStructureFactor2013,salaVanHoveSingularity2021}. Magnon interactions can transfer additional spectral weight to the continuum and broaden the one-magnon peak where spontaneous decay is allowed~\cite{chernyshevMagnonDecayNoncollinear2006,chernyshevSpinWavesTriangular2009,xie2023a}. In quantum spin liquids, continua can arise from fractionalized excitations such as spinons~\cite{Han2012Fractionalized,shenEvidenceSpinonFermi2016,paddisonContinuousExcitationsTriangularlattice2017} or Majorana fermions~\cite{knolle2014}. Structural disorder can produce similarly broad spectra~\cite{gaoDisorderInducedExcitation2023} by spreading one-magnon intensity over a range of energies at fixed momentum~\cite{laneClassicalSignaturesQuenched2025,ma2021}. Local distortions can modify several exchange paths simultaneously~\cite{rau2018a}, introducing spatial correlations in the exchange disorder~\cite{fogh2022}. How these correlations shape the spectrum and whether quantum contributions can be distinguished from disorder-induced broadening remain open questions.

The single- and double-layer selenites $A_2M$(SeO$_3$)$_2$~\cite{wildnerIsotypismSeleniteCarbonate1992,zhongFrustratedMagnetismLayered2020,liK2NiSeO322023,cuiSpinsupersolidityInducedQuantum2026,shiAbsenceHighFieldSupersolid2025,guiModifiedAnisotropyDistinct2026,zhangTwoDimensionalMagneticOrder2026,wangDirectionalSelection2026,shinFieldInducedIntermediatePhases2026} and $A_2M_2$(SeO$_3$)$_3$~\cite{wildnerStructureK2Co2SeO331994,zhongFrustratedSpin122020,xuFrustratedMagnetismPotential2024,yueMagneticPhaseTransitions2024,liMagnetism1Triangular2024,liDifferencesMagneticProperties2025,chenNMREvidenceSpin2026} ($A=\mathrm{K},\mathrm{Rb}$ and $M=\mathrm{Co},\mathrm{Mn},\mathrm{Ni}$) allow us to study how exchange disorder and quantum fluctuations shape spin dynamics in triangular magnets. With its ordered Se framework, the single-layer series provides a clean benchmark across spin quantum numbers and exchange anisotropies. At zero field, a structured continuum dominates the low-energy spectrum of K$_2$Co(SeO$_3$)$_2$ (effective $S=1/2$), which has strong easy-axis anisotropy~\cite{zhuContinuumExcitationsSpin2024,zhuWannierStatesSpin2025,chenPhaseDiagramSpectroscopic2026,zhuTransverseOrderLongitudinal2026}\footnote{For the microscopic origin of exchange anisotropy in single-layer cobaltates, see Ref.~\onlinecite{onoMicroscopicDesign2026}. For calculations addressing the excitation spectrum of K$_2$Co(SeO$_3$)$_2$, see Refs.~\onlinecite{xuSimulatingSpinDynamics2025,ulagaEasyAxisHeisenberg2025,flores-calderonUnconventionalSpinDynamics2025,mauriNonlinearSpinWave2026,huOptimizedTensorNetwork2026,zengSpinSupersolid2026}.}. In the nearly Heisenberg K$_2$Mn(SeO$_3$)$_2$ ($S=5/2$), nonlinear spin-wave theory describes both the sharp magnons and the weak continuum above them~\cite{zhuDynamicsThermodynamics52026}. In K$_2$Ni(SeO$_3$)$_2$ ($S=1$), a stronger continuum extends to roughly twice the one-magnon bandwidth, and the same theory underestimates the intensity just above the magnon bands~\cite{kimSpinDynamicsSpin12026}.
In the bilayers, two magnetic sheets stack directly above one another to form a triangular lattice of dimers. Single-crystal X-ray diffraction reveals a split Se site in the additional SeO$_3$ group between the sheets~\cite{wildnerStructureK2Co2SeO331994,zhongFrustratedSpin122020,xuFrustratedMagnetismPotential2024,yueMagneticPhaseTransitions2024,liMagnetism1Triangular2024,liDifferencesMagneticProperties2025}. The choice of Se position can affect several exchange paths simultaneously. Previous models of the bilayer phase diagrams and magnetization plateaus omitted this source of disorder~\cite{yueMagneticPhaseTransitions2024,xuCascadeCandidateSpin2026,chenEmergentBerezinskiiKosterlitzThoulessKugelKhomskii2024,fuBerezinskiiKosterlitzThoulessRegionMagnetization2025,zhangMagnetizationPlateausSpinOrbit2026}. In a companion study of K$_2$Co$_2$(SeO$_3$)$_3$, Chen \textit{et al.}~\cite{chenSeDisplacementsK2Co2SeO332026} show that the resulting exchange disorder accounts for the magnetization plateaus near one-half and five-sixths of saturation.

Here we focus on the spin-1 triangular bilayer K$_2$Ni$_2$(SeO$_3$)$_3$. Despite sharing similar $120^\circ$ spin correlations with its single-layer counterpart, the bilayer exhibits a strikingly different excitation spectrum. A broad continuum dominates much of the Brillouin zone, yet well-defined excitations persist near the ordering wave vector. Combining inelastic neutron scattering (INS) and spin-wave calculations, we examine which features of the continuum can be accounted for by correlated exchange disorder and which require quantum fluctuations. We further investigate how local correlations in the exchange disorder affect the stability of the one-third plateau observed in high-field magnetization measurements.

\textit{Crystal structure}---Single crystals of K$_2$Ni$_2$(SeO$_3$)$_3$ were grown by a reactive flux method described in Sec.~\ref{sec:SM-samples} of the Supplemental Material (SM)~\footnote{See the \hyperref[sec:SM-samples]{Supplemental Material} for crystal growth and structure refinement, bulk magnetic characterization, neutron pair distribution function refinements, magnetic diffraction and elastic neutron scattering, additional inelastic neutron scattering data, and details of the calculations.}. Our single-crystal X-ray diffraction measurements at 100~K confirm the previously reported hexagonal $P6_3/mmc$ structure~\cite{yueMagneticPhaseTransitions2024,liMagnetism1Triangular2024}, with $a=5.4279(1)$~\AA\ and $c=17.3551(7)$~\AA. Pairs of face-sharing NiO$_6$ octahedra form Ni$_2$O$_9$ dimers along $c$, with an intradimer Ni--Ni distance of 2.901(2)~\AA\ and a Ni--O--Ni angle of $85.3(1)^\circ$ [Fig.~\ref{fig:se1order}(a)]. The dimers form a triangular lattice in the $ab$ plane with a nearest-neighbor spacing of 5.43~\AA. Neutron powder diffraction on POWGEN~\cite{huqPOWGENRebuildThirdgeneration2019} confirms that the average structure retains $P6_3/mmc$ symmetry at 10~K [Fig.~\ref{fig:SI_POWGEN_nuclear}].

Two types of SeO$_3$ pyramids bridge neighboring dimers. The fully occupied Se2 site lies outside the bilayer, whereas the Se1 site lies between corresponding Ni triangles in the two sheets [Fig.~\ref{fig:se1order}(b)]. The two mirror-related Se1 positions are only 1.24~\AA\ apart, precluding simultaneous occupation. Each Se1O$_3$ pyramid thus points toward either the upper or the lower Ni triangle, giving rise to up-down orientational disorder. To probe correlations between these orientations, we analyzed the neutron pair distribution function (PDF) measured at 100~K on NOMAD~\cite{neuefeindNanoscaleOrderedMAterials2012}. Starting from the refined average structure, we varied only the choice of Se1 position to calculate the PDFs for the two symmetry-distinct arrangements that preserve the parent lattice translations and occupy one position of each split site. Both models assume that the pyramids within each bilayer point in the same direction along $c$. Their orientations in neighboring bilayers are parallel in the polar model ($P6_3mc$) and antiparallel in the antipolar model ($P\bar{3}m1$) [Fig.~\ref{fig:SI_se1_order}]. Both models have identical intrabilayer Se1--Se1 distances and reproduce the peak height near 5.4~\AA\ better than the average structure [Fig.~\ref{fig:se1order}(d), left inset]. The interbilayer features near 8.1 and 9.2~\AA\ favor antipolar stacking [Fig.~\ref{fig:se1order}(d), middle and right insets], particularly the minimum near 9.2~\AA, where the polar model predicts excess intensity.

\textit{Magnetic properties}---The zero-field specific heat exhibits a sharp peak at $T_{\mathrm N}=5.7(1)$~K [Fig.~\ref{fig:SI_bulk}(b)]. After subtraction of the estimated lattice contribution, the magnetic \mbox{entropy} approaches $R\ln 3$ per mole of Ni by 55~K, consistent with the $S=1$ ground state of octahedrally coordinated Ni$^{2+}$ [Fig.~\ref{fig:SI_bulk}(b), inset]. Only about 22\% of this entropy is recovered by $T_{\mathrm N}$, suggesting substantial short-range correlations above the transition. Curie--Weiss fits to the susceptibility yield $\theta_{\mathrm W}^{a}=-55(2)$~K and $\theta_{\mathrm W}^{c}=-51(2)$~K [Fig.~\ref{fig:SI_bulk}(a)], indicating dominant antiferromagnetic interactions with $|\theta_{\mathrm W}|/T_{\mathrm N}\simeq9$. The corresponding effective moments are $3.13(2)$ and $3.28(2)\,\mu_{\mathrm B}$ per Ni, giving $g_a=2.22(1)$ and $g_c=2.32(1)$, respectively. For $B\parallel c$, the magnetization at 0.55~K exhibits a sloping plateau followed by a steep rise near 29~T [Fig.~\ref{fig:se1order}(c)]. The plateau disappears above $T_{\mathrm N}$ and is absent for $B\parallel a$ at all measured temperatures (2--15~K) [Figs.~\ref{fig:SI_bulk}(e) and \ref{fig:SI_bulk}(f)]. These observations are consistent with an $S=1$ triangular-lattice antiferromagnet with easy-axis anisotropy along $c$. The plateau moment of $0.74\,\mu_{\mathrm B}$ per Ni at 21~T is close to the one-third saturation value $g_c S\mu_{\mathrm B}/3\simeq0.77\,\mu_{\mathrm B}$ per Ni expected for a field-induced up--up--down state.

Our zero-field neutron powder diffraction measurements on POWGEN~\cite{huqPOWGENRebuildThirdgeneration2019} at 1.5~K reveal magnetic Bragg peaks with an in-plane propagation vector $\mathbf{k}_{ab}=(\tfrac13,\tfrac13)$, consistent with three-sublattice order within each triangular Ni sheet. The asymmetric Warren line shape indicates limited magnetic coherence along $c$, consistent with the rods of elastic scattering along $l$ through the K points observed in single crystals [Figs.~\ref{fig:SI_SEQ_elastic}(d) and~\ref{fig:SI_SEQ_elastic}(h)]. Intensity maxima near both integer and half-integer $l$ motivate two stacking components with propagation vectors $\mathbf{k}_1=(\tfrac13,\tfrac13,0)$ and $\mathbf{k}_2=(\tfrac13,\tfrac13,\tfrac12)$. A model of ferromagnetic Ni dimers with $120^\circ$ correlations between neighboring dimers reproduces the difference between the diffraction patterns measured at 1.5 and 10~K [Fig.~\ref{fig:se1order}(e)]. Including the second stacking component improves the fit to the high-$Q$ shoulder of the first magnetic peak [Fig.~\ref{fig:se1order}(e), inset], yielding a common interbilayer correlation length of $\xi_c=21.0(9)$~\AA, about 2.4 times the bilayer spacing. The refinement favors a spin plane containing $c$ and perpendicular to $\mathbf{k}_{ab}$, with predominantly ferromagnetic intradimer correlations, although moderate canting within each dimer cannot be excluded [Fig.~\ref{fig:SI_powgen_spin_sensitivity}].

\begin{figure*}[t]
    \centering
    \includegraphics[width=\textwidth]{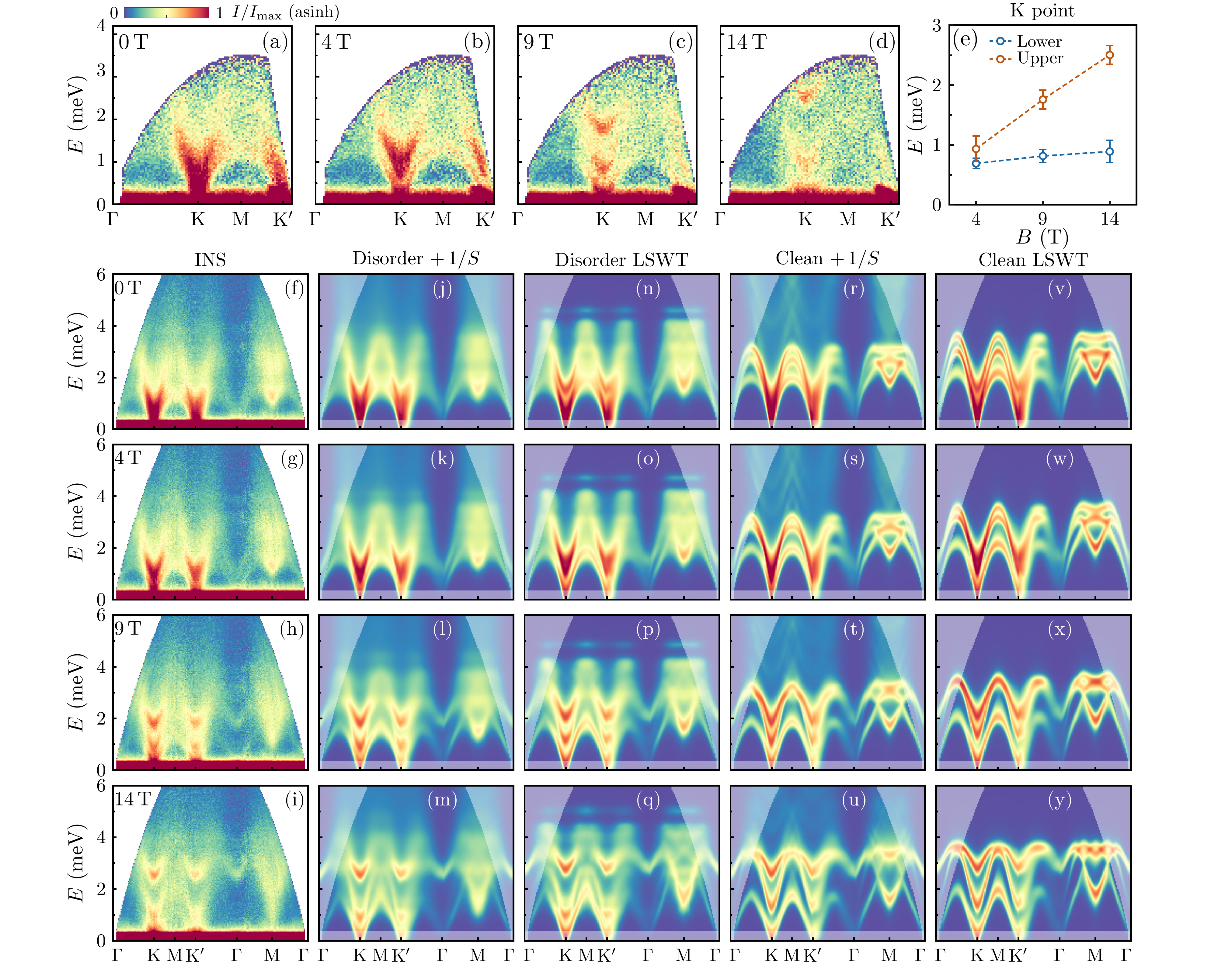}
    \caption{(a)--(d) High-resolution INS spectra measured with $E_i=5.1$~meV at 1.8~K and fields of 0, 4, 9, and 14~T applied along $c$, respectively.
(e) Energies of the two finite-energy modes at the K point, obtained from two-Gaussian fits to the constant-$\mathbf Q$ cuts (Table~\ref{tab:em_k_peaks}). Vertical bars span the observed full widths at half maximum, including instrumental broadening. Dashed lines guide the eye.
(f)--(i) INS spectra measured with $E_i=8.4$~meV.
In (f)--(y), the rows correspond to 0, 4, 9, and 14~T from top to bottom.
Panels (j)--(q) show calculated spectra for the plaquette-disorder model and (r)--(y) for the clean model. For each model, the left column includes the leading $1/S$ corrections and the right column shows the linear spin-wave theory (LSWT) result. All calculated maps include an effective in-plane mosaic spread of $8^\circ$ (FWHM) [Sec.~\ref{sec:SM-spectra} of the SM].
Translucent white shading marks regions outside the experimental coverage or obscured by elastic scattering. All maps use an inverse hyperbolic sine color scale to show the weak high-energy continuum alongside the intense low-energy modes.}
    \label{fig:spectrum}\vspace{-11pt}
\end{figure*}

\textit{Excitation spectrum}---Despite their similar three-sublattice magnetic order, \KNSO\ and its single-layer counterpart \KNSOs\ exhibit markedly different excitation spectra. In the single-layer compound, sharp magnon bands coexist with a broad continuum at higher energies~\cite{kimSpinDynamicsSpin12026}. In the bilayer, our INS measurements on HYSPEC~\cite{winnRecentProgressHYSPEC2015} reveal a broad continuum that dominates the excitation spectrum over much of the Brillouin zone [Figs.~\ref{fig:spectrum}(f)--\ref{fig:spectrum}(i)], yet remarkably well-defined excitations persist near the K point, the magnetic zone center, throughout the measured field range [Figs.~\ref{fig:spectrum}(a)--\ref{fig:spectrum}(d)]. As the field along $c$ increases, the two finite-energy modes at the K point separate. The lower branch remains below 1~meV up to 14~T, whereas the energy of the upper branch increases almost linearly with field, with a slope comparable to $g_c\mu_{\mathrm B}$ [Figs.~\ref{fig:spectrum}(e) and~\ref{fig:SI_hyspec_k_m_comparison}(a)--\ref{fig:SI_hyspec_k_m_comparison}(d)]. Neither branch exhibits discernible dispersion along $l$ [Fig.~\ref{fig:SI_HYS_QE_K}], consistent with the short-range interbilayer correlations inferred from neutron diffraction.

Away from the K point, the well-defined excitations rapidly broaden, giving way to a continuum that spans much of the excitation bandwidth around the M point [Figs.~\ref{fig:spectrum}(f)--\ref{fig:spectrum}(i)]. Most of the spectral weight lies below 4~meV, with weaker scattering extending to at least 6~meV. At zero field, an intensity maximum near 1.3~meV lies just above an apparent gap of approximately 1~meV. Constant-$\mathbf{Q}$ cuts measured on SEQUOIA at 1.4~K reveal that this feature disperses downward toward the K point and upward toward the $\Gamma$ point, consistent with a saddle point [Figs.~\ref{fig:SI_SEQ_INS}(d)--\ref{fig:SI_SEQ_INS}(f)]. With increasing field, this maximum weakens and spectral weight fills the apparent gap, while the spectrum remains broad [Figs.~\ref{fig:SI_hyspec_k_m_comparison}(e)--\ref{fig:SI_hyspec_k_m_comparison}(h)]. A similar redistribution occurs upon warming in zero field. Above $T_{\mathrm N}$, the low-energy maximum disappears and the gap fills in, while broad scattering persists up to 30~K [Fig.~\ref{fig:SI_SEQ_INS}].

\textit{Spin Hamiltonian}---To understand the contrasting field dependences of the two branches at the K point, we first consider a disorder-free bilayer model with the exchange interactions illustrated in \figmodel. The spin Hamiltonian is
\begingroup
\thinmuskip=1mu
\medmuskip=2mu
\thickmuskip=3mu
\begin{align}
\mathcal H={}&J_0\sum_i\mathbf S_{i,1}\cdot\mathbf S_{i,2}
 +J_1\sum_{\langle ij\rangle,\ell}\mathbf S_{i,\ell}\cdot\mathbf S_{j,\ell}
 +J_2\sum_{\substack{\langle ij\rangle\\\ell\ne\ell'}}\mathbf S_{i,\ell}\cdot\mathbf S_{j,\ell'}\notag\\
 &-\sum_{i,\ell}\bigl[D(S_{i,\ell}^z)^2+g_c\muB B S_{i,\ell}^z\bigr],
 \label{eq:hamiltonian}
\end{align}
\endgroup
where $i$ labels the dimers and $\ell=1,2$ the two sheets of a bilayer. $J_0$ denotes the intradimer exchange, while $J_1$ and $J_2$ denote the in-plane and diagonal exchanges between neighboring dimers, respectively. $D>0$ describes the easy-axis single-ion anisotropy along $c$.

Guided by our neutron diffraction results [Fig.~\ref{fig:se1order}(e)], we consider a Y structure with ferromagnetic dimers. The antiferromagnetic in-plane exchange $J_1$ favors $120^\circ$ order within each sheet, while the easy-axis anisotropy $D$ stabilizes the Y configuration at low fields along $c$. Parallel spins within each dimer are favored by both a ferromagnetic $J_0$, plausible given the nearly $90^\circ$ Ni--O--Ni bond angle~\cite{kanamoriSuperexchangeInteractionSymmetry1959}, and an antiferromagnetic $J_2$. For this structure, the six spin-wave branches separate into three in-phase and three out-of-phase modes of the two sheets. Near $l=0$, the bilayer structure factor enhances the neutron scattering intensity of the former and suppresses that of the latter~\cite{perringSpectacularDopingDependence2001}. Since in-phase oscillations preserve the relative spin orientation within each dimer, their dispersion is independent of $J_0$ and depends on the interdimer exchange only through $J=J_1+J_2$. In the Heisenberg limit ($D=0$), linear spin-wave theory (LSWT) predicts that two in-phase modes have zero energy and the third has the Zeeman energy $g_c\muB B$ at the K point. One zero mode is the Goldstone mode associated with spin rotations about the field axis. The other arises from the continuous classical degeneracy at fixed magnetization~\cite{yeQuantumPhaseTransitions2017}, which can be lifted by quantum fluctuations~\cite{syromyatnikovUnusualDynamics2023}. The finite-energy mode corresponds to uniform precession of the magnetization about the applied field~\cite{syromyatnikovUnusualDynamics2023}. In \KNSO, the easy-axis anisotropy $D$ lifts the accidental zero mode to finite energy already within LSWT, while the Goldstone mode remains gapless. The energies of both finite-energy modes now depend on the exchange interactions. This picture qualitatively accounts for the almost linear field dependence of the upper branch and the much weaker field dependence of the lower branch [Fig.~\ref{fig:spectrum}(e)].

\raggedbottom\textit{Correlated exchange disorder}---The broad continuum around the M point spans nearly the entire excitation bandwidth [Figs.~\ref{fig:spectrum}(f)--\ref{fig:spectrum}(i)]. As we show below, quantum fluctuations alone, treated to leading order in $1/S$, are insufficient to account for the observed spectral broadening. This motivates us to consider the role of exchange disorder arising from the two possible orientations of the Se1O$_3$ pyramids. However, if exchange disorder is strong enough to account for the broadening around the M point, why do the excitations near the K point remain well defined?

To address this question, we consider the local environment of Se1 [\figmodel]. The two possible Se1 positions lie on a common threefold rotation axis passing through the centers of two Ni triangles in adjacent sheets. Occupation of either position breaks the mirror symmetry relating the two triangles but preserves the equivalence of the three exchange bonds within each triangle. We therefore propose a binary model of correlated exchange disorder in which the in-plane exchange $J_1$ in Eq.~\eqref{eq:hamiltonian} is replaced by
\begin{equation}
 J_{1,\ell}^{(p)}=J_1\bigl[1-(-1)^\ell\eta_p\delta\bigr],
 \label{eq:disorder}
\end{equation}
where $\eta_p=\pm1$ specifies which of the two Se1 positions is occupied on plaquette $p$ and $\delta$ measures the strength of the exchange disorder. In this model, the three bonds around a triangle in one sheet strengthen together while those around the corresponding triangle in the other sheet weaken by the same amount. We refer to this correlated variation of the six bonds as \textit{plaquette disorder}. Although the neutron PDF favors antipolar correlations between neighboring bilayers, the correlations within a bilayer are less well constrained. As a first approximation, we distribute the two orientations randomly in equal numbers within each simulated bilayer and keep the remaining Hamiltonian parameters uniform.

Within this model, the contrast between the K and M points can be understood by first considering the isotropic zero-field limit. When the three bonds of a triangle are equivalent, its exchange energy depends only on its total spin. At the K point, spin fluctuations perpendicular to the spin plane differ in phase by $120^\circ$ and sum to zero on each triangle, making them insensitive to variations in the exchange strength from one triangle to another. No such cancellation occurs at the M point. Easy-axis anisotropy and a magnetic field along $c$ introduce a residual coupling to disorder at the K point (see \hyperref[sec:em_plaquette]{End Matter}). Nevertheless, the local threefold symmetry of the plaquettes suppresses the coupling of collective spin fluctuations to exchange disorder near the K point, allowing well-defined excitations to persist despite substantial broadening around the M point.

\flushbottom\textit{Interplay between disorder and quantum fluctuations}---For a quantitative comparison with experiment, we simultaneously fit the constant-$\mathbf Q$ spectra at the K and M points, the magnetization for $B\parallel c$ up to 60~T, and the magnetic susceptibility between 100 and 300~K [Fig.~\ref{fig:s9-fit}]. The excitation spectra calculated using \textsc{Sunny}~\cite{Dahlbom2025} include the leading $1/S$ corrections to the magnon energies and neutron scattering intensities and are averaged over realizations of the plaquette disorder. Since the in-phase modes near $l=0$ are primarily sensitive to the combination $J_1+J_2$, we absorb the contribution of $J_2$ into an effective $J_1$ and set $J_2=0$ in the refinement. Multi-objective Bayesian optimization yields a family of parameter sets that capture different aspects of the experimental data [Figs.~\ref{fig:s8-pareto}--\ref{fig:s9-fit}]. Among these, set A provides a balance between the four observables (Table~\ref{tab:s8-sets}, see Sec.~\ref{sec:SM-computation} of the SM), with $J_0=-0.165$~meV, $J_1=1.008$~meV, $D=0.385$~meV, $\delta=0.434$, and $g_c=2.301$. The resulting in-plane exchange takes two values, $J_{1+}=1.446$ and $J_{1-}=0.570$~meV, differing by a factor of 2.54. Substantial exchange disorder is a common feature of all these solutions. Even for the smallest fitted disorder strength, the strong bonds are more than twice as strong as the weak bonds [Fig.~\ref{fig:s8-parameters}(c)].

\begin{figure}[t]
    \centering
    \includegraphics[width=0.94\columnwidth]{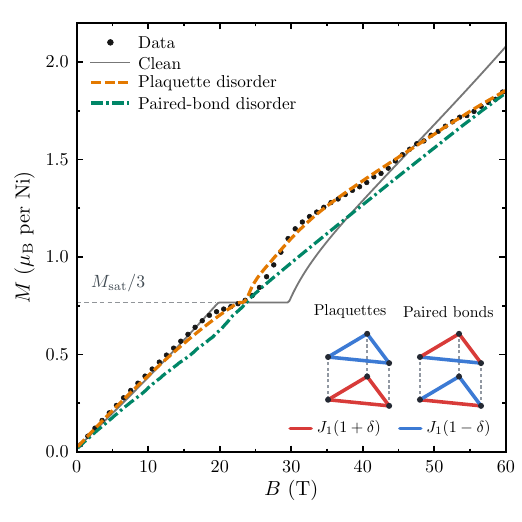}
    \par\vspace{-14pt}
    \caption{Magnetization of \KNSO\ for $B\parallel c$. Black circles show the mean of the 0.55 and 1.5~K pulsed-field data at 1~T intervals. The horizontal dashed line marks $M_{\mathrm{sat}}/3=g_c S\muB/3\simeq0.77\,\muB$ per Ni. Calculations in the clean limit ($\delta=0$, gray), with plaquette disorder (orange), and with paired-bond disorder (green) include the longitudinal $1/S$ correction. The inset shows how strong (red) and weak (blue) bonds interchange between sheets in both disorder models [Fig.~\ref{fig:se1order}(b)]. Only plaquette disorder [Eq.~\eqref{eq:disorder}] requires all three bonds of each Se1-centered triangle to be equal.}
    \label{fig:magnetization}
    \vspace{-18pt}
\end{figure}

To distinguish the contributions of exchange disorder and quantum fluctuations, we compare four calculations with all remaining parameters fixed. In the disorder-free limit, %
LSWT predicts well-defined magnon bands throughout the Brillouin zone [Figs.~\ref{fig:spectrum}(v)--\ref{fig:spectrum}(y)]. The leading $1/S$ corrections renormalize the magnon dispersion and generate a continuum extending well above the one-magnon bands [Figs.~\ref{fig:spectrum}(r)--\ref{fig:spectrum}(u)]. Although the calculated bandwidth at the M point approaches the measured value, much of the spectral weight remains concentrated in distinct peaks, with insufficient intensity at low energies. Introducing plaquette disorder within LSWT substantially broadens the magnon bands around the M point and redistributes spectral weight toward lower energies [Figs.~\ref{fig:spectrum}(n)--\ref{fig:spectrum}(q)], but underestimates the extent of the high-energy continuum.

Including the leading $1/S$ corrections in the disordered model reproduces the coexistence of well-defined excitations near the K point and a broad continuum extending over nearly the entire excitation bandwidth around the M point [Figs.~\ref{fig:spectrum}(f)--\ref{fig:spectrum}(m)]. Several dispersive ridges in the high-energy continuum of the clean model [Figs.~\ref{fig:spectrum}(r)--\ref{fig:spectrum}(u)] are associated with van Hove singularities in the two-magnon density of states. Exchange disorder smears out these ridges, yielding a more diffuse distribution of spectral weight in closer agreement with experiment. With increasing field, spectral weight shifts toward lower energies around the M point in both experiment and calculation, although the apparent gap fills in more rapidly in experiment [Figs.~\ref{fig:spectrum}(i) and \ref{fig:spectrum}(m)]. At the K point, the calculated energies of the two finite-energy modes follow the contrasting field dependences observed experimentally [Figs.~\ref{fig:spectrum}(a)--\ref{fig:spectrum}(e) and \ref{fig:s9-fit}(a)--\ref{fig:s9-fit}(c)]. As shown in the \hyperref[sec:em_plaquette]{End Matter}, assigning the exchange strengths of corresponding plaquettes independently in the two sheets has little effect on these modes, whereas breaking the local threefold symmetry broadens them, particularly the lower mode [Fig.~\ref{fig:em_disorder_spectra}].

The magnetization provides a second test of the role of local threefold symmetry [Fig.~\ref{fig:magnetization}]. In the clean limit, the calculated magnetization exhibits a flat one-third plateau extending from 19.8 to 29.6~T. Introducing plaquette disorder reproduces the observed sloping plateau and the subsequent rapid increase in magnetization. The field interval over which the collinear up-up-down state is stable varies among disorder realizations [Fig.~\ref{fig:SI_magnetization_disorder}(b)]. At a given field, the spins are therefore collinear in some realizations and canted in others, giving the disorder-averaged magnetization a finite slope. To isolate the role of local threefold symmetry, we shuffle the strong and weak bonds within each sheet while keeping corresponding bonds in the two sheets anticorrelated [Fig.~\ref{fig:magnetization}, inset]. In this paired-bond disorder model, the one-third plateau is largely washed out. Conversely, retaining the threefold symmetry of each plaquette while assigning the disorder independently to the two sheets has little effect on the magnetization [Fig.~\ref{fig:SI_magnetization_disorder}(a)]. These results suggest that the local threefold symmetry of the exchange interactions is crucial to the persistence of the one-third plateau.

\textit{Conclusion}---The well-defined excitations near the K point and the one-third magnetization plateau in \KNSO\ together favor a model of exchange disorder that preserves the local threefold symmetry of the triangular plaquettes. Such disorder can account for much of the spectral broadening around the M point, whereas quantum fluctuations are needed to explain the extent of the high-energy continuum. The effects of disorder and quantum fluctuations are nevertheless intertwined, as exchange disorder also modifies the momentum dependence of the high-energy continuum. Our results highlight the importance of accounting for the microscopic origin of disorder when interpreting excitation continua in frustrated quantum magnets.

\begin{acknowledgements}
We thank Raju Baral and Stuart Calder for helpful discussions of the PDF refinement and Melissa Graves-Brook for technical assistance during the neutron-scattering experiment. The work by B.T. and X.B. at Louisiana State University was supported by the U.S. Department of Energy, Office of Science, Basic Energy Sciences, under Award Number DE-SC0025426. Theoretical modeling and analysis  by Y.X. and A.H.N. at Rice University was supported by the U.S. Department of Energy under Basic Energy Sciences Award No. DE-SC0025047. In the later stages of the work, A.H.N. was additionally supported by the U.S. Department of Energy (DOE) Office of Basic Energy Sciences (BES), Division of Materials Sciences and Engineering under contract No.~DE-SC0012704 with Brookhaven National Laboratory. 
Y.X. was supported by the NSF and Intel Corporation through the AI Research Institutes program under NSF Award No. DMR-2433348. K.B. acknowledges support from the U.S. Department of Energy (DOE), Office of Science, Basic Energy Sciences, Scientific User Facilities Division. This project has received funding from the European Research Council (ERC) under the European Union's Horizon 2020 research and innovation programme (grant agreement No. 101001604) and from the Swiss National Science Foundation through a Consolidator Grant (iTQC, TMCG-2213805). The diffractometer used for the single-crystal X-ray measurements was funded by NSF MRI Award No.~CHE-2215262.

This research used resources at the Spallation Neutron Source, a DOE Office of Science User Facility operated by the Oak Ridge National Laboratory.
The beam time was allocated to SEQUOIA on Proposal No.~IPTS-33407, to HYSPEC on Proposal No.~IPTS-34316, to POWGEN on Proposal No.~IPTS-34699, and to NOMAD on Proposal No.~IPTS-37243.
A portion of this work was performed at the National High Magnetic Field Laboratory, which is supported by National Science Foundation Cooperative Agreement No.~DMR-2128556, the State of Florida, and the U.S. Department of Energy.
Portions of this research were conducted with high performance computational resources provided by Louisiana State University.
We used ChatGPT (OpenAI, GPT-6 through GPT-6.3) to polish the manuscript, check analytical derivations, and assist with coding, parameter fitting, data analysis, and plotting. All theoretical data presented in this work were obtained from numerical calculations. The authors reviewed the code, verified the results, and take full responsibility for the manuscript and its scientific conclusions.
\end{acknowledgements}

\bibliographystyle{apsrev4-2}   %
\ArticleReferences

\clearpage
\onecolumngrid
\begin{center}
\textbf{End Matter}
\end{center}
\twocolumngrid

\phantomsection\label{sec:em_plaquette}\textit{Plaquette disorder and collective spin fluctuations}---To understand why well-defined excitations persist near the K point despite strong exchange disorder, we first consider a single triangular sheet in the isotropic limit at zero field ($D=B=0$). Since each nearest-neighbor bond belongs to exactly one Se1-centered triangle [\figmodel], the exchange Hamiltonian can be written as
\begin{equation}
\begin{aligned}
\mathcal H_{\mathrm{ex}}
&=\sum_p J_p\sum_{\langle ij\rangle\in p}\mathbf S_i\cdot\mathbf S_j=\frac{1}{2}\sum_p J_p\mathbf T_p^2+\mathrm{const.},
\end{aligned}
\label{eq:triangle_sum}
\end{equation}
where $J_p=J_1+\delta J_p$ and $\mathbf T_p=\sum_{i\in p}\mathbf S_i$ is the total spin of plaquette $p$. For antiferromagnetic $J_p$, the classical $120^\circ$ structure simultaneously minimizes the exchange energy of every plaquette by satisfying $\mathbf T_p=0$. This remains true for arbitrary spatial variations in $J_p$, provided the three bonds of each plaquette remain equivalent. Consequently, fluctuations that preserve $\mathbf T_p=0$ to linear order are insensitive to exchange disorder at the harmonic level.

We consider small fluctuations about the ideal $120^\circ$ ground state. Taking the ordered spins to lie in the $xz$ plane, we write $\mathbf n_i=(\sin\theta_i,0,\cos\theta_i)$ and introduce two orthogonal transverse directions, $\mathbf t_i=(\cos\theta_i,0,-\sin\theta_i)$ and $\hat{\mathbf y}$. To second order in the angular displacements $x_i$ and $y_i$,
\begin{equation}
\frac{\mathbf S_i}{S}\simeq
\left(1-\frac{x_i^2+y_i^2}{2}\right)\mathbf n_i
+x_i\mathbf t_i+y_i\hat{\mathbf y}.
\label{eq:em_fluctuations}
\end{equation}
Here $x_i$ and $y_i$ describe fluctuations within and perpendicular to the spin plane, respectively. Since the equilibrium spins sum to zero on each plaquette, substituting Eq.~\eqref{eq:em_fluctuations} into Eq.~\eqref{eq:triangle_sum} gives the harmonic contribution from exchange disorder,
\begin{equation}
\delta\mathcal H^{(2)}
=\frac{S^2}{2}\sum_p\delta J_p
\left[
\left|\sum_{i\in p}x_i\mathbf t_i\right|^2
+\left(\sum_{i\in p}y_i\right)^2
\right].
\label{eq:em_harmonic}
\end{equation}

For fluctuations perpendicular to the spin plane, all three spins share the same polarization direction $\hat{\mathbf y}$, although their phases can differ. In terms of the crystallographic vectors $\mathbf a$ and $\mathbf b$, which enclose an angle of $120^\circ$, the vertices of a plaquette are $\mathbf R_p$, $\mathbf R_p+\mathbf a$, and $\mathbf R_p+\mathbf a+\mathbf b$. For a plane wave $y_i=e^{i\mathbf q\cdot\mathbf r_i}$ with wave vector $\mathbf q$ in the first Brillouin zone of the triangular lattice, summing over these vertices gives
\begin{equation*}
\sum_{i\in p}y_i=e^{i\mathbf q\cdot\mathbf R_p}F(\mathbf q),
\end{equation*}
where the geometric factor is
\begin{equation}
F(\mathbf q)=1+e^{i\mathbf q\cdot\mathbf a}+e^{i\mathbf q\cdot(\mathbf a+\mathbf b)}.
\label{eq:em_geometric}
\end{equation}
Substituting $y_i=N^{-1/2}\sum_{\mathbf q}y_{\mathbf q}e^{i\mathbf q\cdot\mathbf r_i}$ into the second term of Eq.~\eqref{eq:em_harmonic} gives
\begin{equation}
\delta\mathcal H_\perp^{(2)}
=\frac{S^2}{2}\sum_{\mathbf q,\mathbf q'}
\delta J_{\mathbf q'-\mathbf q}F^*(\mathbf q')F(\mathbf q)
y_{\mathbf q'}^*y_{\mathbf q},
\label{eq:em_perpendicular}
\end{equation}
where $\delta J_{\mathbf q}=N^{-1}\sum_p\delta J_p e^{-i\mathbf q\cdot\mathbf R_p}$ and $N$ is the number of sites in one sheet. At the K point corresponding to the in-plane propagation vector $\mathbf{k}_{ab}=(\tfrac13,\tfrac13)$ in reciprocal lattice units, the fluctuations on the three vertices differ in phase by $120^\circ$, giving
\begin{equation*}
F(\mathbf{k}_{ab})=1+e^{2\pi i/3}+e^{4\pi i/3}=0.
\end{equation*}
Thus a K-point fluctuation perpendicular to the spin plane decouples from exchange disorder for every realization. Expanding Eq.~\eqref{eq:em_geometric} around the K point gives $|F(\mathbf q)|^2\simeq 3a^2|\mathbf q-\mathbf{k}_{ab}|^2/4$, where $a$ is the nearest-neighbor spacing and $|\mathbf q-\mathbf{k}_{ab}|$ is the distance from the K point in \AA$^{-1}$. No such cancellation occurs at the M point, where $|F(\mathbf q)|^2=1$.

For fluctuations within the spin plane, the local transverse directions themselves differ by $120^\circ$. Using $\mathbf t_i\cdot\mathbf t_j=-1/2$ for neighboring sites, the first term of Eq.~\eqref{eq:em_harmonic} becomes
\begin{equation}
\delta\mathcal H_\parallel^{(2)}
=\frac{S^2}{4}\sum_p\delta J_p
\sum_{\langle ij\rangle\in p}(x_i-x_j)^2.
\label{eq:em_inplane}
\end{equation}
This contribution vanishes for a rigid rotation within the spin plane ($x_i=x$). Although the angular displacement is uniform in the local frame, $\delta\mathbf S_i=Sx\mathbf t_i$ retains the three-sublattice periodicity and contributes to the neutron response at the K point. Global rotations cost no energy for any isotropic exchange Hamiltonian. Plaquette disorder preserves the ideal $120^\circ$ structure and hence the K-point Fourier components of these rotations. Independent bond variations generally distort the structure and mix fluctuations at different wave vectors.

Both easy-axis anisotropy and a magnetic field along $c$ distort the $120^\circ$ structure, giving each triangle a finite net moment. In the clean Y structure with ferromagnetic dimers, one spin points against the field, while the other two have opposite transverse components and the same projection along the field $u=\cos\theta$, where $\theta$ is their angle with the field. Minimizing the spin coherent-state energy within the Y phase ($u<1$) gives
\begin{equation}
u=\frac{3SJ+h}{6SJ-2d},
\label{eq:em_y}
\end{equation}
where $J=J_1+J_2$, $h=g_c\muB B$, and $d=(S-\tfrac12)D$. The factor $S-\tfrac12$ follows from the coherent-state expectation value $\langle(S^z)^2\rangle=S(S-\tfrac12)n_z^2+S/2$, giving $d=D/2$ for $S=1$.
\begingroup\displaywidowpenalty=10000\relax
The three spin directions now sum to $m\hat{\mathbf c}$, with $m=2u-1$. To isolate the direct effect of exchange disorder, we expand the energy of one sheet about the clean Y configuration before local relaxation. Equation~\eqref{eq:em_fluctuations} gives the quadratic term
\begin{equation}
\begin{aligned}
\delta\mathcal H^{(2)}
=\frac{S^2}{2}\sum_p\delta J_p\bigg[
&\left|\sum_{i\in p}x_i\mathbf t_i\right|^2
+\left(\sum_{i\in p}y_i\right)^2\\
&-m\sum_{i\in p}n_i^z(x_i^2+y_i^2)
\bigg].
\end{aligned}
\label{eq:em_finite_field}
\end{equation}
\endgroup
The additional term arises from the finite total spin of each triangle. For a K-point fluctuation perpendicular to the spin plane, the geometric cancellation in Eq.~\eqref{eq:em_perpendicular} persists, leaving a residual coupling proportional to
\begin{equation}
m=\frac{h+d}{3SJ-d}.
\label{eq:em_moment}
\end{equation}
Thus even a spatially uniform single-ion anisotropy modifies the sensitivity to exchange disorder through the equilibrium spin configuration. The residual coupling at the K point grows with field within the Y phase. At the M point, by contrast, the coupling to exchange disorder remains finite even in the isotropic zero-field limit.
A finite $m$ also gives rise to a linear term, $S^2m\sum_p\delta J_p\sum_{i\in p}x_it_i^z$, which describes local torques on the canted spins. We account for these torques by relaxing the spin configuration separately for each disorder realization.

Between 9 and 14~T, the observed linewidth of the lower K-point mode increases from 0.22(3) to 0.37(5)~meV (Table~\ref{tab:em_k_peaks}), consistent with the increasing sensitivity to exchange disorder suggested by Eq.~\eqref{eq:em_moment}. In contrast, the linewidth of the upper mode remains unchanged within uncertainty. This weak field dependence may reflect the origin of the upper mode in the uniform precession of the magnetization. In the Heisenberg limit, this precession is unaffected by exchange disorder, irrespective of its spatial correlations~\cite{syromyatnikovUnusualDynamics2023}. Although magnetic anisotropy removes this exact protection, our LSWT calculations show that most of the spectral weight associated with uniform transverse spin fluctuations lies near the calculated upper K-point mode at 9 and 14~T.

\begin{table}[htb]
\caption{Peak centers $E$ and observed full widths at half maximum (FWHM) of the two finite-energy modes at the K point, in meV, for $B\parallel c$ [Fig.~\ref{fig:spectrum}(e)]. We fitted each background-subtracted cut to two Gaussians plus a constant. Numbers in parentheses denote one standard uncertainty estimated from the fit covariance matrix. The elastic energy resolution is 0.19~meV (FWHM).}
\label{tab:em_k_peaks}
\begin{ruledtabular}
\begin{tabular}{c@{\qquad}cc@{\qquad}cc}
 &\multicolumn{2}{c}{Lower mode}&\multicolumn{2}{c}{Upper mode}\\
$B$ (T)& $E$ & FWHM & $E$ & FWHM\\
\hline
4 & 0.69(1) & 0.17(5) & 0.93(4) & 0.43(6)\\
9 & 0.82(1) & 0.22(3) & 1.76(1) & 0.31(3)\\
14 & 0.89(2) & 0.37(5) & 2.51(2) & 0.31(4)\\
\end{tabular}
\end{ruledtabular}
\end{table}

Figure~\ref{fig:em_disorder_spectra} compares the LSWT spectra of the clean and disordered bilayers at 9~T. With plaquette disorder, two well-defined peaks persist at the K point even when the exchange strengths on corresponding plaquettes in the two sheets are assigned independently. Shuffling the strong and weak bonds while preserving the intersheet anticorrelation [Fig.~\ref{fig:magnetization}, inset] spreads the spectral weight over a wider range of energies, particularly for the lower mode. This comparison suggests that local threefold symmetry helps preserve the K-point excitations. At the M point, even with this symmetry, the spectral weight of the three modes in the clean model spreads over a broad energy range within individual realizations.

\par\newpage\noindent\begin{minipage}{\columnwidth}
\makeatletter\def\@captype{figure}\makeatother
\centering
\setlength{\abovecaptionskip}{3pt}
\includegraphics[width=\columnwidth]{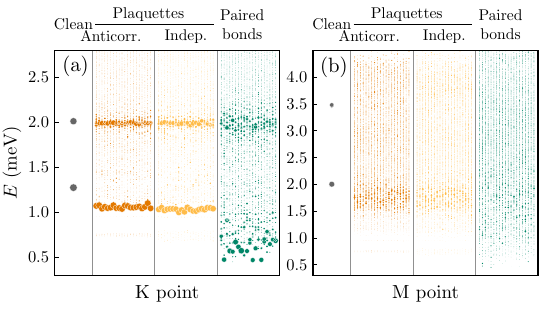}
\caption{LSWT poles above 0.35~meV at 9~T for (a) the K point $(-\tfrac13,\tfrac23,0)$ and (b) the M point $(-\tfrac12,1,0)$. Each dot represents a pole, with area proportional to its spectral weight in $(S^{xx}+S^{yy})/2+S^{zz}$. Each column shows one $12\times12$ bilayer, with 20 realizations per disorder model.}
\label{fig:em_disorder_spectra}
\end{minipage}\par\smallskip
\setlength{\abovedisplayskip}{5pt}\setlength{\belowdisplayskip}{5pt}

\phantomsection\label{sec:em_quantum}\textit{Quantum corrections in the disordered model}---Despite the broad spectrum at the M point, LSWT underestimates the extent of the high-energy continuum [Figs.~\ref{fig:spectrum}(n)--\ref{fig:spectrum}(q)]. To incorporate magnon interactions, we expand the Hamiltonian about the relaxed spin configuration for each realization of the disorder $\{\eta_p\}$,
\begin{equation}
\mathcal H^{(\eta)}
=\mathcal H_0^{(\eta)}
+\mathcal H_2^{(\eta)}
+\mathcal H_3^{(\eta)}
+\mathcal H_4^{(\eta)}+\cdots,
\label{eq:em_expansion}
\end{equation}
where the subscripts denote the order in Holstein--Primakoff bosons. Exchange disorder enters both the harmonic Hamiltonian $\mathcal H_2$ and the interaction terms $\mathcal H_3$ and $\mathcal H_4$. For coplanar spins, the cubic terms from isotropic exchange have coefficients proportional to $J_{ij}\sin(\theta_i-\theta_j)$~\cite{chernyshevSpinWavesTriangular2009}. Variations in bond strengths and spin orientations thus modify the coupling between one- and two-magnon states.

For each realization, we use \textsc{Sunny}~\cite{Dahlbom2025} to evaluate the leading $1/S$ corrections, including the frequency-dependent self-energy from cubic interactions, static corrections from quartic interactions, and corrections to neutron scattering amplitudes~\cite{mourigalDynamicalStructureFactor2013,chernyshevSpinWavesTriangular2009}. The calculated dynamical structure factor includes direct two-magnon scattering and its interference with the one-magnon response. We construct the internal magnon propagators from the harmonic eigenmodes of each disordered supercell and average the corrected spectra over realizations,
\begin{equation}
S(\mathbf Q,\omega)
=\overline{S_{1/S}^{(\eta)}(\mathbf Q,\omega)}.
\label{eq:em_average}
\end{equation}
Several dispersive ridges in the high-energy continuum of the clean model [Figs.~\ref{fig:spectrum}(r)--\ref{fig:spectrum}(u)] follow saddle points of the two-magnon dispersion, consistent with van Hove singularities in the two-magnon density of states~\cite{salaVanHoveSingularity2021}. Exchange disorder modifies both the magnon interaction matrix elements and the available two-magnon phase space, smoothing out these features [Figs.~\ref{fig:spectrum}(j)--\ref{fig:spectrum}(m)].

\MarkSICitations
\clearpage
\onecolumngrid
\setcounter{page}{1}
\renewcommand{\thepage}{\arabic{page}}
\makeatletter
\def\ps@supplement{%
  \let\@oddhead\@empty\let\@evenhead\@empty
  \def\@oddfoot{\hfil\thepage\hfil}%
  \let\@evenfoot\@oddfoot}
\makeatother
\pagestyle{supplement}
\thispagestyle{supplement}
\onecolumngrid
\setcounter{equation}{0}
\setcounter{figure}{0}
\setcounter{table}{0}
\setcounter{section}{0}
\setcounter{secnumdepth}{2}
\renewcommand{\thesection}{S\arabic{section}}
\renewcommand{\thesubsection}{\Alph{subsection}}
\setcounter{subsection}{0}
\renewcommand{\theequation}{S\arabic{equation}}
\renewcommand{\thefigure}{S\arabic{figure}}
\renewcommand{\thetable}{S\arabic{table}}
\renewcommand{\theHequation}{supp.\arabic{equation}}
\renewcommand{\theHfigure}{supp.\arabic{figure}}
\renewcommand{\theHtable}{supp.\arabic{table}}
\renewcommand{\theHsection}{supp.\arabic{section}}
\renewcommand{\theHsubsection}{supp.\arabic{section}.\arabic{subsection}}
\begin{center}
{\large\bfseries Supplemental Material}\\[6pt]
{\bfseries Disentangling Disorder and Quantum Fluctuations in a Triangular Bilayer Antiferromagnet}\par
\makeatletter
\begingroup
\normalfont\normalsize
\frontmatter@authorformat
Bhushan Thipe\textsuperscript{1,\,$\ast$}, Yi Xu (\begin{CJK*}{UTF8}{gbsn}徐熠\end{CJK*})\textsuperscript{2,\,3,\,$\ast$}, Joseph A. Paddison\textsuperscript{4}, David Dahlbom\textsuperscript{4}, Barry Winn\textsuperscript{4}, Alexander I. Kolesnikov\textsuperscript{4}, Matthew~B.~Stone\textsuperscript{4}, Qiang Zhang\textsuperscript{4}, Jue Liu\textsuperscript{4}, Shengzhi Zhang\textsuperscript{5}, Minseong Lee\textsuperscript{5}, Olha Pokhvata\textsuperscript{6}, Sviatoslav Baranets\textsuperscript{6}, David~P.~Young\textsuperscript{1}, Juraj Hasik\textsuperscript{7,\,8}, Philippe~Corboz\textsuperscript{7}, Kipton Barros\textsuperscript{9}, Andriy H. Nevidomskyy\textsuperscript{2,\,10,\,11}, and Xiaojian Bai\textsuperscript{1,\,$\dagger$}\par
\endgroup
\begingroup
\frontmatter@above@affiliation@script
{\frontmatter@affiliationfont\textsuperscript{\normalfont 1}Department of Physics \& Astronomy,\penalty-300\relax{} Louisiana State University,\penalty-300\relax{} Baton Rouge,\penalty-300\relax{} LA 70803,\penalty-300\relax{} USA\par}
{\frontmatter@affiliationfont\textsuperscript{\normalfont 2}Department of Physics and Astronomy,\penalty-300\relax{} Rice University,\penalty-300\relax{} Houston,\penalty-300\relax{} Texas 77005,\penalty-300\relax{} USA\par}
{\frontmatter@affiliationfont\textsuperscript{\normalfont 3}Department of Physics,\penalty-300\relax{} Cornell University,\penalty-300\relax{} Ithaca,\penalty-300\relax{} NY 14853,\penalty-300\relax{} USA\par}
{\frontmatter@affiliationfont\textsuperscript{\normalfont 4}Neutron Scattering Division,\penalty-300\relax{} Oak Ridge National Laboratory,\penalty-300\relax{} Oak Ridge,\penalty-300\relax{} TN 37830,\penalty-300\relax{} USA\par}
{\frontmatter@affiliationfont\textsuperscript{\normalfont 5}National High Magnetic Field Laboratory,\penalty-300\relax{} Los Alamos National Laboratory,\penalty-300\relax{} Los Alamos,\penalty-300\relax{} New Mexico 87545,\penalty-300\relax{} USA\par}
{\frontmatter@affiliationfont\textsuperscript{\normalfont 6}Department of Chemistry,\penalty-300\relax{} Louisiana State University,\penalty-300\relax{} Baton Rouge,\penalty-300\relax{} LA\penalty-300\relax{} 70803,\penalty-300\relax{} USA\par}
{\frontmatter@affiliationfont\textsuperscript{\normalfont 7}Institute for Theoretical Physics and Delta Institute for Theoretical Physics,\penalty-300\relax{} University of Amsterdam,\penalty-300\relax{} Science Park 904,\penalty-300\relax{} 1098 XH Amsterdam,\penalty-300\relax{} The Netherlands\par}
{\frontmatter@affiliationfont\textsuperscript{\normalfont 8}Department of Physics,\penalty-300\relax{} University of Zurich,\penalty-300\relax{} Winterthurerstrasse 190,\penalty-300\relax{} 8057 Zurich,\penalty-300\relax{} Switzerland\par}
{\frontmatter@affiliationfont\textsuperscript{\normalfont 9}Theoretical Division and CNLS,\penalty-300\relax{} Los Alamos National Laboratory,\penalty-300\relax{} Los Alamos,\penalty-300\relax{} New Mexico 87545,\penalty-300\relax{} USA\par}
{\frontmatter@affiliationfont\textsuperscript{\normalfont 10}Rice Center for Quantum Materials and Advanced Materials Institute,\penalty-300\relax{} Rice University,\penalty-300\relax{} Houston,\penalty-300\relax{} Texas 77005,\penalty-300\relax{} USA\par}
{\frontmatter@affiliationfont\textsuperscript{\normalfont 11}Division of Condensed Matter Physics and Materials Science,\penalty-300\relax{} Brookhaven National Laboratory,\penalty-300\relax{} Upton,\penalty-300\relax{} New York 11973,\penalty-300\relax{} USA\par}
\endgroup
\makeatother
\end{center}
\begin{center}
\begin{minipage}{0.94\textwidth}
\small
\noindent\textbf{Contents}\hfill\textbf{Page}\par\medskip
\noindent\hyperref[sec:SM-samples]{\textbf{S1. Experimental methods}}\dotfill\pageref{sec:SM-samples}\par
\smallskip
\noindent\hyperref[sec:SM-structure]{\textbf{S2. Average crystal structure}}\dotfill\pageref{sec:SM-structure}\par
\smallskip
\noindent\hyperref[sec:SM-pdf]{\textbf{S3. Local crystal structure}}\dotfill\pageref{sec:SM-pdf}\par
\smallskip
\noindent\hyperref[sec:SM-bulk]{\textbf{S4. Bulk thermodynamic properties}}\dotfill\pageref{sec:SM-bulk}\par
\smallskip
\noindent\hyperref[sec:SM-magnetic-order]{\textbf{S5. Temperature and field dependence of magnetic order}}\dotfill\pageref{sec:SM-magnetic-order}\par
\smallskip
\noindent\hyperref[sec:SM-powder]{\textbf{S6. Magnetic structure refinement}}\dotfill\pageref{sec:SM-powder}\par
\smallskip
\noindent\hyperref[sec:SM-ins]{\textbf{S7. Additional inelastic neutron scattering data}}\dotfill\pageref{sec:SM-ins}\par
\smallskip
\noindent\hyperref[sec:SM-computation]{\textbf{S8. Determination of the spin Hamiltonian}}\dotfill\pageref{sec:SM-computation}\par
\smallskip
\noindent\hyperref[sec:SM-spectra]{\textbf{S9. Effects of exchange disorder}}\dotfill\pageref{sec:SM-spectra}\par
\smallskip
\noindent\hyperref[sec:SI-refs]{\textbf{References}}\dotfill\pageref{sec:SI-refs}\par
\end{minipage}
\end{center}
\makeatletter
\let\SI@saved@compose\compose@footnotes
\let\SI@saved@compose@two\compose@footnotes@two
\let\compose@footnotes\compose@footnotes@one
\let\compose@footnotes@two\compose@footnotes@one
\makeatother
\begingroup
\makeatletter\ltx@footnote@pop\makeatother
\renewcommand{\thefootnote}{\fnsymbol{footnote}}
\footnotetext[1]{These authors contributed equally to this work.}
\footnotetext[2]{\href{mailto:xbai@lsu.edu}{xbai@lsu.edu}}
\endgroup
\label{supp:start}
\clearpage
\twocolumngrid
\makeatletter
\let\compose@footnotes\SI@saved@compose
\let\compose@footnotes@two\SI@saved@compose@two
\makeatother

\raggedbottom
\makeatletter
\@booleantrue\raggedcolumn@sw
\setlength{\@fptop}{0pt}
\setlength{\@fpsep}{12pt plus 2pt minus 2pt}
\setlength{\@fpbot}{0pt plus 1fil}
\makeatother

\section{Experimental methods}
\label{sec:SM-samples}
\begingroup\linespread{0.97}\selectfont Single crystals of K$_2$Ni$_2$(SeO$_3$)$_3$ were grown by a reactive flux method~\cite{yueMagneticPhaseTransitions2024}. In a nitrogen-filled glovebox, we ground NiO, KOH, and SeO$_2$ together in a 1:4.8:4.8 molar ratio. The mixture was placed in a dried alumina crucible and sealed in an evacuated silica tube. The tube was heated to 700~$^\circ$C over 4~h, held there for 8~h, and cooled to 200~$^\circ$C over 100~h. After a 4~h dwell, we switched off the furnace and allowed the sample to cool naturally. The residual flux was dissolved in water to recover yellow, translucent crystals. We co-aligned $\sim$4~g of crystals by X-ray Laue diffraction for inelastic neutron scattering [Fig.~\ref{fig:SI_Laue}] and ground smaller crystals for neutron diffraction and total scattering.

\par\smallskip\noindent\begin{minipage}{\columnwidth}
  \makeatletter\def\@captype{figure}\makeatother
  \centering
  \setlength{\abovecaptionskip}{3pt}
\includegraphics[width=0.83\linewidth]{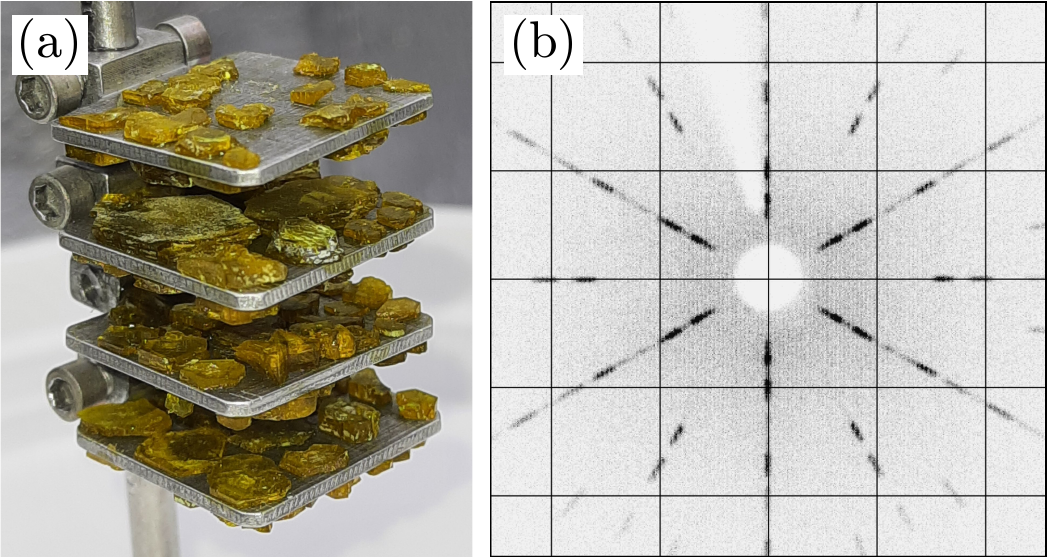}
    \caption{(a) Co-aligned K$_2$Ni$_2$(SeO$_3$)$_3$ crystals mounted for SEQUOIA and HYSPEC. (b) X-ray Laue pattern with the incident beam along $c$.}
    \label{fig:SI_Laue}
\end{minipage}\par\smallskip

Single-crystal X-ray data were collected at 100~K on a Bruker diffractometer with Ag~K$\alpha$ radiation ($\lambda=0.56086$~\AA). A multi-scan absorption correction and merging of 16\,811 measured reflections yielded 302 independent reflections. We solved the structure with SHELXT~\cite{sheldrickSHELXT2015} and refined it against $F^2$ by full-matrix least squares in SHELXL-2018~\cite{sheldrickSHELXL2015}, with anisotropic atomic displacement parameters for all atoms and an extinction correction. The Se1 site occupancy factor was fixed at 0.5. The structure is deposited with the Cambridge Crystallographic Data Centre (\href{https://www.ccdc.cam.ac.uk/structures/}{CCDC 2614080}).

\begin{figure}[b]
  \centering
  \includegraphics[width=0.46\columnwidth]{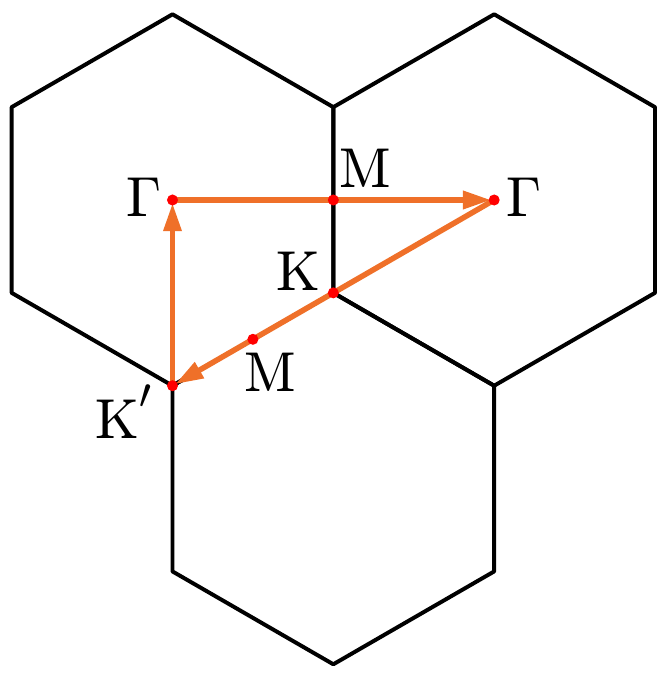}
  \setlength{\abovecaptionskip}{2pt}
  \caption{In-plane path through the hexagonal Brillouin zones for Fig.~\ref{fig:spectrum}. The arrows trace $\Gamma$--K--M--K$'$--$\Gamma$--M--$\Gamma$ starting at the right-hand $\Gamma$ point.}
  \label{fig:SI_brillouin_zone_path}
\end{figure}

Magnetic susceptibility and isothermal magnetization were measured on single crystals using a Quantum Design Physical Property Measurement System (PPMS) with the magnetic field applied along the $a$ and $c$ axes. Susceptibility was \mbox{measured} at 0.1~T and magnetization up to 9~T. Pulsed-field measurements at the National High Magnetic Field Laboratory in Los Alamos extended the magnetization measurements to 60~T. For each field orientation, the pulsed-field data were \mbox{calibrated} against the PPMS measurements over 2--9~T using the average scale factor obtained at temperatures common to both measurements. The individual scale factors agreed within 3\%. Specific heat was measured using the relaxation method in the PPMS.

Neutron powder diffraction measurements were performed on the time-of-flight diffractometer POWGEN~\cite{huqPOWGENRebuildThirdgeneration2019} at the Spallation Neutron Source (SNS), Oak Ridge National Laboratory. A 3.67~g powder sample was sealed in an 8-mm-diameter vanadium can and mounted in an Orange cryostat. Diffraction patterns were collected at 1.5 and 10~K using a center wavelength of 2.665~\AA. The data were reduced using \textsc{mantid}~\cite{Arnold2014} and normalized against a vanadium standard. The 10~K pattern was refined by the Rietveld method using FullProf~\cite{rodriguezcarvajalRecentAdvances1993} [Fig.~\ref{fig:SI_POWGEN_nuclear}]. Neutron total scattering measurements were performed at 100~K on the NOMAD diffractometer~\cite{neuefeindNanoscaleOrderedMAterials2012} at the SNS. The reduced structure function $F(Q)=Q[S(Q)-1]$ was Fourier transformed with $Q_{\max}=40$~\AA$^{-1}$ to obtain the nuclear pair distribution function (PDF) $G(r)$.

Single-crystal inelastic neutron scattering measurements were performed on the time-of-flight spectrometers SEQUOIA~\cite{granrothSEQUOIANewlyOperating2010} and HYSPEC~\cite{winnRecentProgressHYSPEC2015} at the SNS. Both experiments used the same co-aligned crystal assembly [Fig.~\ref{fig:SI_Laue}(a)], mounted with the $(h,k,0)$ plane horizontal and rotated about the $c$ axis in $1^\circ$ steps. On SEQUOIA, we measured the zero-field excitation spectrum at 1.4, 7, and 30~K using the high-resolution chopper setting with an incident energy of $E_i=8$~meV and an elastic energy resolution of 0.19~meV (FWHM). Field-dependent measurements were performed on HYSPEC at 1.8~K using a vertical-field cryomagnet with fields of 0, 4, 9, and 14~T applied along $c$. At each field, we used $E_i=8.4$~meV to map the full excitation spectrum and $E_i=5.1$~meV to resolve the low-energy modes near the K point. The Fermi chopper was operated at 180~Hz for both incident energies, yielding elastic energy resolutions of 0.35 and 0.19~meV (FWHM), respectively.

The neutron scattering data were reduced using \textsc{mantid}~\cite{Arnold2014,Savici2022} and \href{https://neutrons.github.io/Shiver/}{\textsc{shiver}}. Momentum transfers are expressed as $\mathbf Q=h\mathbf a^\ast+k\mathbf b^\ast+l\mathbf c^\ast$ in reciprocal lattice units (r.l.u.) of the hexagonal cell, using nominal lattice parameters $a\simeq5.447$~\AA\ and $c\simeq17.49$~\AA\ for the single-crystal neutron scattering data reduction. The high-symmetry points of the two-dimensional Brillouin zone are denoted by $\Gamma=(0,0,0)$, $\mathrm K=(\tfrac13,\tfrac13,0)$, and $\mathrm M=(0,\tfrac12,0)$ [Fig.~\ref{fig:SI_brillouin_zone_path}]. All experimental spectra in Fig.~\ref{fig:spectrum} were integrated over the measured range within $|l|\leq1$~r.l.u.

Figures~\ref{fig:spectrum}(a)--\ref{fig:spectrum}(d) show the $E_i=5.1$~meV HYSPEC data along $(-2h,h,0)$, integrated over $\pm0.10$~r.l.u.\ along $(0,k,0)$. The peak energies and widths in Fig.~\ref{fig:spectrum}(e) were extracted from constant-$\mathbf Q$ cuts centered at the K point using a square in-plane integration window of $\pm0.025$~\AA$^{-1}$ along each axis (Table~\ref{tab:em_k_peaks}). At each field, we estimated the background by fitting the inelastic peaks together with an exponential and a linear background over a wider momentum window. Figures~\ref{fig:spectrum}(f)--\ref{fig:spectrum}(i) show the $E_i=8.4$~meV HYSPEC data along the path indicated in Fig.~\ref{fig:SI_brillouin_zone_path}, integrated over $\pm0.100$~\AA$^{-1}$ perpendicular to each segment in the plane. These data and the SEQUOIA spectra were symmetrized using the twelve in-plane symmetry operations of $6/mmm$.\par\endgroup

\clearpage

\section{Average crystal structure}
\label{sec:SM-structure}

Our single-crystal X-ray diffraction measurements at 100~K confirm the previously reported $P6_3/mmc$ structure~\cite{yueMagneticPhaseTransitions2024,liMagnetism1Triangular2024}. The refinement converged to $R_1=2.45\%$ and $wR_2=5.92\%$ (Table~\ref{tab:structure}). Figure~\ref{fig:SI_SCXRD_FoFc} compares the observed and calculated squared structure factors. The Se1 displacement ellipsoids are flattened along $c$ [Fig.~\ref{fig:SI_ADP}(a)], with a root-mean-square displacement of $\sqrt{U_{33}}\simeq0.03$~\AA\ along this direction, much smaller than the separation of 1.238(2)~\AA\ between the two positions. This is consistent with two well-defined local Se1 positions. The same structural model accounts for the neutron powder diffraction pattern measured on POWGEN at 10~K, above $T_{\mathrm N}$ [Fig.~\ref{fig:SI_POWGEN_nuclear}]. Tables~\ref{tab:structure} and~\ref{tab:bonds} summarize the refined structural parameters and selected bond lengths and angles, respectively.

Each Se1O$_3$ pyramid bridges the three Ni ions at the vertices of a triangle in each sheet [Fig.~\ref{fig:SI_ADP}(b)]. At 100~K, the Ni--O2--Se1 bond angles for Ni ions in the two sheets are $115.69(4)^\circ$ and $159.02(11)^\circ$ (Table~\ref{tab:bonds}). Occupation of the mirror-related Se1 position interchanges these angles between the two sheets. A similar angular difference persists at 10~K. This local structural asymmetry provides a microscopic basis for the correlated exchange disorder considered in the main text.

\par\medskip\noindent\begin{minipage}{\columnwidth}
  \makeatletter\def\@captype{figure}\makeatother
  \centering
  \setlength{\abovecaptionskip}{5pt}
\includegraphics[width=1.0\linewidth]{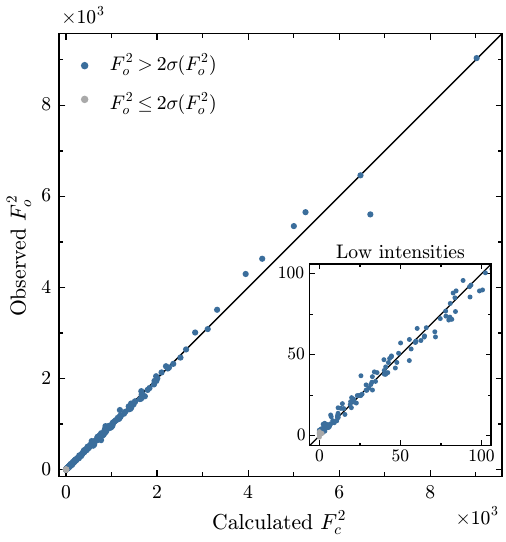}
  \caption{Observed and calculated squared structure factors from the single-crystal X-ray diffraction refinement at 100~K. Blue and gray symbols denote reflections with $F_o^2>2\sigma(F_o^2)$ and $F_o^2\leq2\sigma(F_o^2)$, respectively. The solid line denotes $F_o^2=F_c^2$. The inset highlights weak reflections.}
  \label{fig:SI_SCXRD_FoFc}
\end{minipage}\par
\newpage
\par\medskip\noindent\begin{minipage}{\columnwidth}
  \makeatletter\def\@captype{figure}\makeatother
  \centering
  \setlength{\abovecaptionskip}{5pt}
\includegraphics[width=\linewidth]{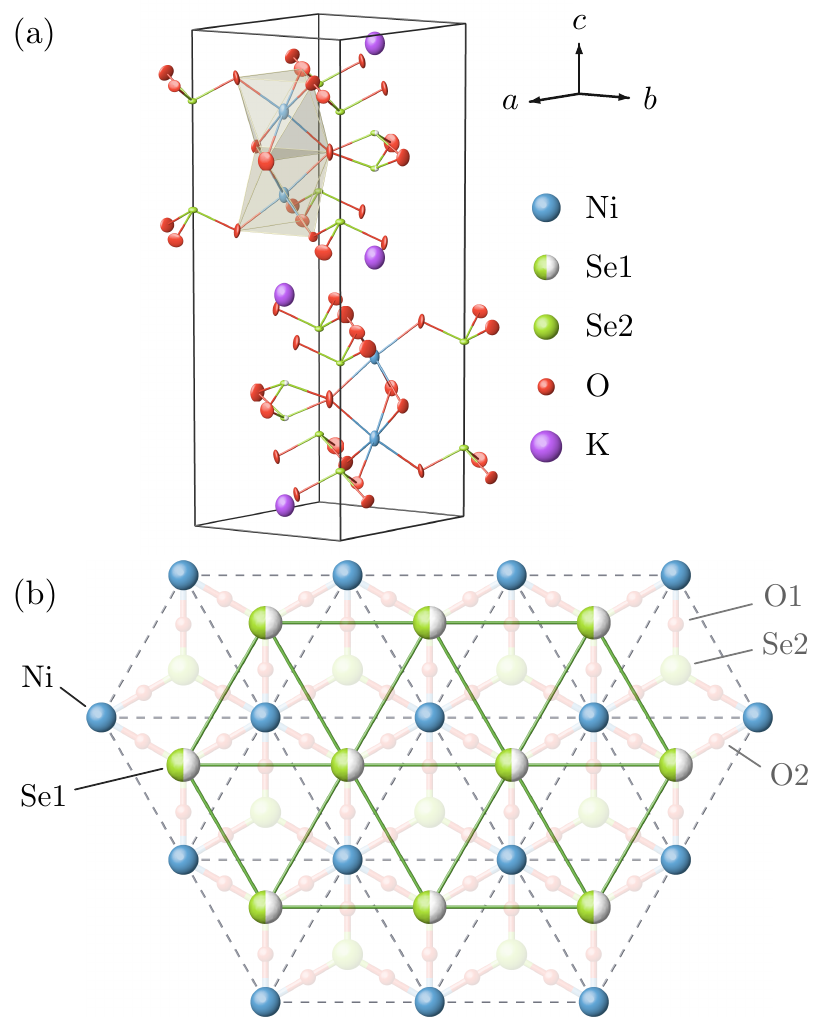}
  \caption{(a) Average structure at 100~K with atomic displacement ellipsoids drawn at the 99\% probability level. The unit cell is outlined. Half-green, half-white ellipsoids denote the two alternative positions of Se1. (b) Projection along $c$. Dashed lines connect Ni sites (blue). Green lines trace the triangular lattice of Se1 sites, whose two alternative positions coincide in projection. Se1 and Se2 project onto the centers of oppositely oriented Ni triangles. Se2, O1, O2, and their bonds are faded for clarity.}
  \label{fig:SI_ADP}
\end{minipage}\par
\par\bigskip
\noindent\begin{minipage}{\columnwidth}
  \makeatletter\def\@captype{figure}\makeatother
  \centering
  \setlength{\abovecaptionskip}{5pt}
\includegraphics[width=1.0\linewidth]{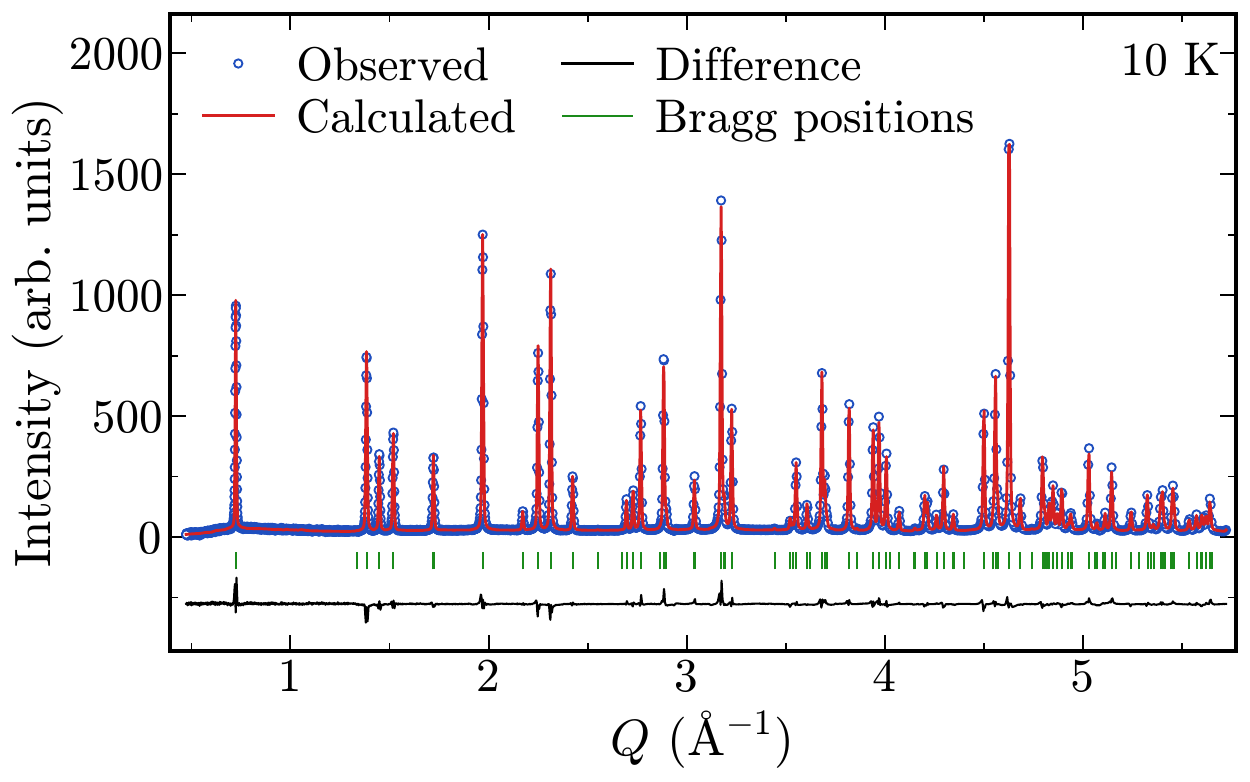}
  \caption{Rietveld refinement of the neutron powder diffraction pattern collected on POWGEN at 10~K using the $P6_3/mmc$ structural model. The difference between observed and calculated intensities is shown below the diffraction pattern.}
  \label{fig:SI_POWGEN_nuclear}
\end{minipage}\par

\clearpage
\twocolumngrid
\par\medskip\noindent\begin{minipage}{\columnwidth}\makeatletter\def\@captype{table}\makeatother
\caption{Crystal data, refinement details and atomic parameters of K$_2$Ni$_2$(SeO$_3$)$_3$ ($P6_3/mmc$, No.~194, $Z=2$, $M = 576.50$~g\,mol$^{-1}$) from single-crystal X-ray diffraction (SCXRD, Ag K$\alpha$) at 100~K and from Rietveld refinement of neutron powder diffraction (NPD, POWGEN) at 10~K. Sites: K, Ni and Se1 (occupancy fixed at 1/2) $4f$ $(\frac13,\frac23,z)$; Se2 $4e$ $(0,0,z)$; O1 $12k$ $(x,2x,z)$; O2 $6h$ $(x,2x,\frac14)$. }
\label{tab:structure}
\begin{ruledtabular}
\begin{tabular}{lcc}
 & SCXRD, 100~K & NPD, 10~K \\
\hline
$a$ (\AA)                        & 5.4279(1)   & 5.4310(3) \\
$c$ (\AA)                        & 17.3551(7)  & 17.3497(9) \\
$V$ (\AA$^3$)                    & 442.81(2)   & 443.18(4) \\
$\rho_{\mathrm{calc}}$ (g\,cm$^{-3}$) & 4.324  & 4.320 \\
Reflections / parameters         & 302 / 24    & 131 / 26 \\
$R_1$ ($I>2\sigma$) / $R_p$      & 2.45\%      & 5.86\% \\
$wR_2$ / $R_{wp}$                & 5.92\%      & 5.71\% \\
GooF / $\chi^2$                  & 1.28        & 27.9 \\
$R_{\mathrm{Bragg}}$             & --          & 6.90\% \\
\hline
$z$(K)                           & 0.53508(8)  & 0.53449(19) \\
$z$(Ni)                         & 0.16641(4)  & 0.16658(7) \\
$z$(Se1)                         & 0.71433(6)  & 0.71516(16) \\
$z$(Se2)                         & 0.14124(3)  & 0.14078(10) \\
$x$(O1)                          & 0.1606(2)   & 0.1619(4) \\
$z$(O1)                          & 0.09695(12) & 0.09696(6) \\
$x$(O2)                          & 0.5009(4)   & 0.50110(19) \\
\hline
 & $U_\mathrm{eq}$ (\AA$^2$) & $U_\mathrm{iso}$ (\AA$^2$) \\
K                                & 0.0118(3)   & 0.0136(9) \\
Ni                              & 0.0037(2)   & 0.0077(4) \\
Se1                              & 0.0016(3)   & 0.0080(8) \\
Se2                              & 0.0020(2)   & 0.0052(5) \\
O1                               & 0.0047(5)   & 0.0076(4) \\
O2                               & 0.0052(6)   & 0.0076(5) \\
\end{tabular}
\end{ruledtabular}

\medskip
\begingroup\small
\begin{ruledtabular}
\begin{tabular}{lcccccc}
\multicolumn{7}{l}{SCXRD anisotropic atomic displacement parameters ($10^{-3}$\,\AA$^2$)} \\
\hline
 & $U_{11}$ & $U_{22}$ & $U_{33}$ & $U_{23}$ & $U_{13}$ & $U_{12}$ \\
\hline
K   & 10.5(4)  & 10.5(4)  & 14.5(6)  & 0        & 0        & 5.2(2)   \\
Ni & 2.5(3)   & 2.5(3)   & 6.2(4)   & 0        & 0        & 1.27(14) \\
Se1 & 1.9(3)   & 1.9(3)   & 0.9(5)   & 0        & 0        & 0.96(17) \\
Se2 & 2.4(2)   & 2.4(2)   & 1.0(3)   & 0        & 0        & 1.22(12) \\
O1  & 5.7(8)   & 1.1(10)  & 5.7(9)   & 0.9(9)   & 0.4(5)   & 0.5(5)   \\
O2  & 4.9(11)  & 1.3(15)  & 8.1(13)  & 0        & 0        & 0.6(7)   \\
\end{tabular}
\end{ruledtabular}
\endgroup
\end{minipage}\par\medskip

\newpage
\par\medskip\noindent\begin{minipage}{\columnwidth}\makeatletter\def\@captype{table}\makeatother
\caption{Selected interatomic distances (\AA) and angles ($^\circ$) of K$_2$Ni$_2$(SeO$_3$)$_3$, with multiplicities in brackets. SCXRD values are from SHELXL. NPD values were calculated from the refined coordinates and cell; their uncertainties include those of the coordinates and of the cell, but not that of the time-of-flight calibration. The two Ni--O2--Se1 angles belong to the two half-occupied Se1 positions on either side of the O2 plane.}
\label{tab:bonds}
\begin{ruledtabular}
\begin{tabular}{lcc}
 & SCXRD, 100~K & NPD, 10~K \\
\hline
K--O1 [$\times 3$]                  & 2.808(2)    & 2.793(4) \\
K--O1 [$\times 6$]                  & 2.9192(9)   & 2.9241(13) \\
Ni--O1 [$\times 3$]                 & 2.023(2)    & 2.015(3) \\
Ni--O2 [$\times 3$]                 & 2.141(3)    & 2.1413(16) \\
Se1--O2 [$\times 3$]                & 1.677(3)    & 1.6706(19) \\
Se2--O1 [$\times 3$]                & 1.694(2)    & 1.702(3) \\
\hline
Ni--Ni, intradimer ($J_0$)          & 2.9013(15)  & 2.895(2) \\
Ni--Ni, in-plane ($J_1$) [$\times 6$] & 5.4279(1) & 5.4310(3) \\
Ni--Ni, diagonal ($J_2$) [$\times 6$] & 6.1547(7) & 6.1542(12) \\
Ni--Ni, interbilayer [$\times 3$]     & 6.5715(12)  & 6.576(2) \\
\hline
O1--Ni--O1                          & 88.11(9)    & 87.76(11) \\
O2--Ni--O2                          & 79.14(10)   & 79.32(6) \\
O1--Ni--O2 (cis)                    & 96.23(6)    & 96.33(6) \\
O1--Ni--O2 (trans)                  & 173.94(9)   & 174.31(9) \\
Ni--O2--Ni                          & 85.29(13)   & 85.05(8) \\
O2--Se1--O2                         & 107.19(6)   & 107.68(10) \\
Ni--O2--Se1                         & 115.69(4)   & 116.26(9) \\
                                    & 159.02(11)  & 158.69(11) \\
O1--Se2--O1                         & 101.02(9)   & 101.58(10) \\
Ni--O1--Se2                         & 116.43(11)  & 116.64(8) \\
\end{tabular}
\end{ruledtabular}
\end{minipage}\par\medskip

\clearpage

\section{Local crystal structure}
\label{sec:SM-pdf}

\label{sec:SM-nuclear-pdf}

The average structure determined by Bragg diffraction is consistent with equal populations of the two orientations of the Se1O$_3$ pyramids but provides limited information about correlations between neighboring pyramids. We therefore analyzed the neutron PDF measured at 100~K on NOMAD~\cite{neuefeindNanoscaleOrderedMAterials2012}. Using PDFgui~\cite{farrowPDFfit2PDFguiComputer2007}, we refined the average $P6_3/mmc$ structure against the measured PDF over $0.5\leq r\leq10$~\AA. Extending the calculation to 30~\AA\ without further refinement reproduces the principal features of the measured PDF at larger distances, with $R_w=0.236$ over 10--30~\AA\ [Fig.~\ref{fig:SI_NOM_P63mmc_fixed}].

\newsavebox{\SINomadPlot}
\begin{lrbox}{\SINomadPlot}
\begin{minipage}{\textwidth}\makeatletter\def\@captype{figure}\makeatother
    \centering
    \includegraphics[width=\textwidth]{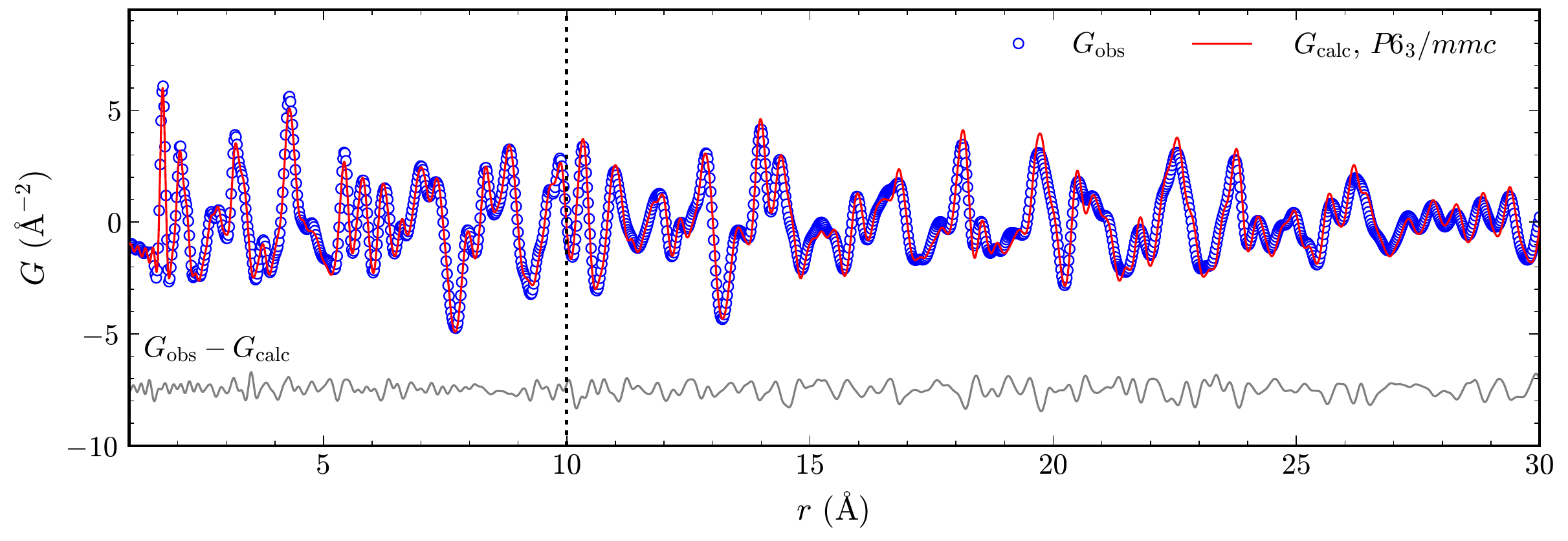}
    \caption{Neutron PDF of K$_2$Ni$_2$(SeO$_3$)$_3$ measured at 100~K on NOMAD (blue circles, every second point shown).
    The red line shows the PDF calculated from the average $P6_3/mmc$ structure refined over $0.5\leq r\leq10$~\AA. The calculation extends to 30~\AA\ without further refinement.
    The vertical dotted line marks the upper limit of the fitting range. The difference $G_{\mathrm{obs}}-G_{\mathrm{calc}}$ (gray) is offset vertically for clarity.}
    \label{fig:SI_NOM_P63mmc_fixed}
\end{minipage}
\end{lrbox}

To investigate local Se1 order, we used ISODISTORT~\cite{campbellISODISPLACEWebbasedTool2006} to generate the two symmetry-distinct arrangements that preserve the translational symmetry of the average structure with one position of each split Se1 site fully occupied and the other vacant. Both models assume that all Se1O$_3$ pyramids within a bilayer point in the same direction along $c$. Their orientations in neighboring bilayers are parallel in the polar $P6_3mc$ model and antiparallel in the antipolar $P\bar{3}m1$ model [Fig.~\ref{fig:SI_se1_order}]. Starting from the refined average structure, we calculated the PDFs of both models by varying only the choice of Se1 position. The resulting weighted residuals over $0.5\leq r\leq10$~\AA\ are $R_w=0.118$, 0.120, and 0.116 for the average, polar, and antipolar models, respectively.

The differences between the calculated PDFs arise from the redistribution of Se1--Se1 pair distances and are most apparent in three regions [Fig.~\ref{fig:se1order}(d), insets]. Within a bilayer, parallel and antiparallel orientations of neighboring Se1O$_3$ pyramids give Se1--Se1 distances of 5.44 and 5.58~\AA, respectively. Both ordered models concentrate the nearest-neighbor Se1--Se1 contribution at 5.44~\AA, reproducing the height of the measured peak more closely than the average structure. Between neighboring bilayers, the polar arrangement places six Se1 neighbors at 9.24~\AA, whereas the antipolar arrangement splits these into three neighbors at 8.09~\AA\ and three at 10.40~\AA. This redistribution improves agreement with the measured PDF near 8.1~\AA\ and avoids the excess intensity predicted by the polar model at the pronounced minimum near 9.2~\AA. These observations favor local antipolar correlations between neighboring bilayers. The peak near 5.4~\AA\ places a weaker constraint on the relative orientations of neighboring pyramids within a bilayer.

\par\medskip\noindent\begin{minipage}{\columnwidth}\makeatletter\def\@captype{figure}\makeatother
  \centering
  \includegraphics[width=\columnwidth]{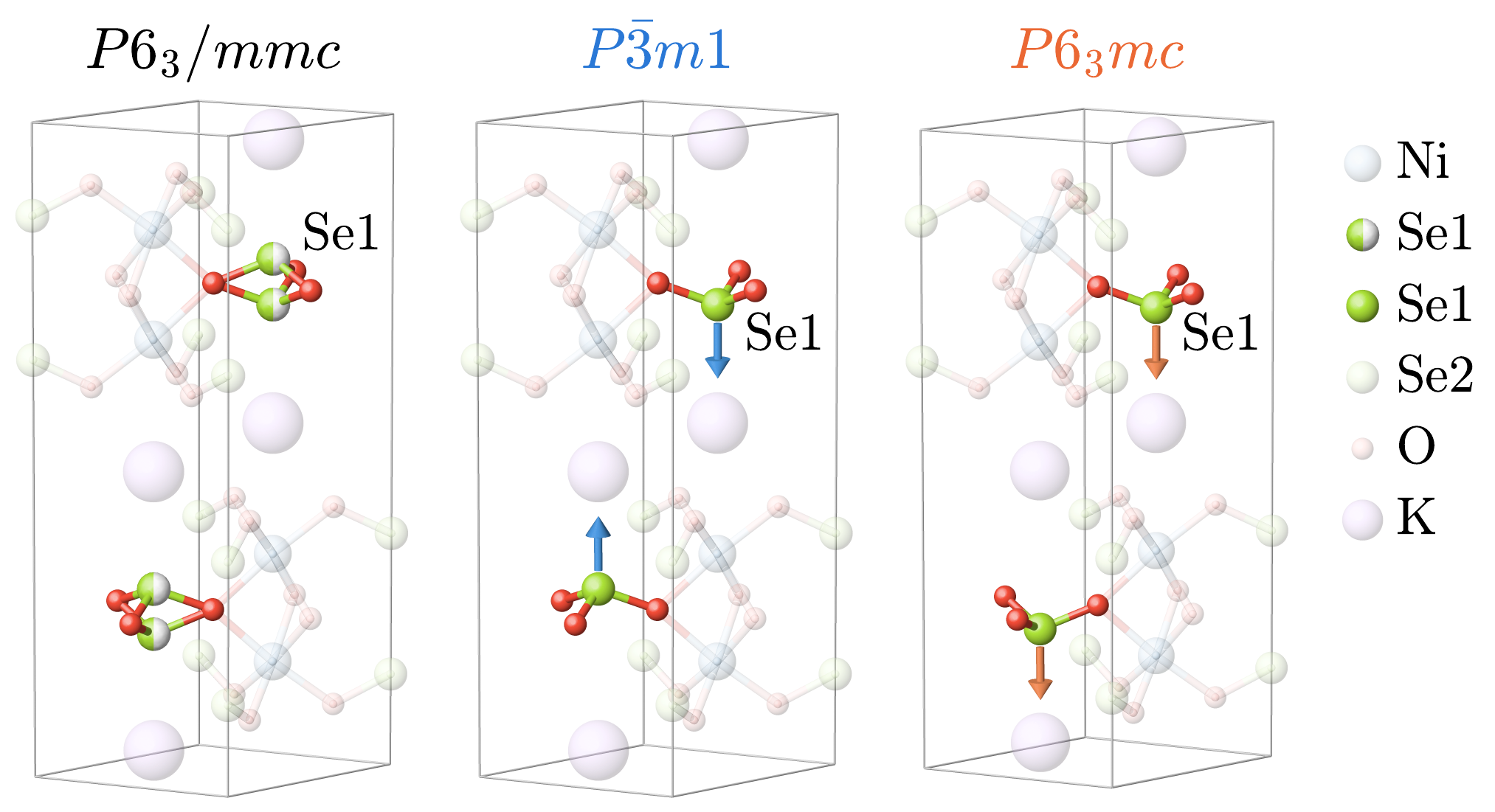}
  \caption{Average ($P6_3/mmc$, left), antipolar ($P\bar{3}m1$, middle), and polar ($P6_3mc$, right) structural models of K$_2$Ni$_2$(SeO$_3$)$_3$.
  Half-filled and solid green spheres denote half-occupied and fully occupied Se1 positions, respectively.
  Arrows indicate the orientations of the Se1 lone pairs in neighboring bilayers.}
  \label{fig:SI_se1_order}
\end{minipage}\par\medskip
\onecolumngrid
\vspace*{\fill}
\noindent\usebox{\SINomadPlot}\par
\clearpage
\twocolumngrid
\begingroup
\setlength{\abovedisplayskip}{5pt}
\setlength{\belowdisplayskip}{5pt}
\section{Bulk thermodynamic properties}
\label{sec:SM-bulk}

Above 100~K, the magnetic susceptibility follows the Curie--Weiss law, $\chi^{-1}=(T-\theta_{\mathrm W})/C$ [Fig.~\ref{fig:SI_bulk}(a)]. We performed unweighted least-squares fits over 100--300, 150--300, and 200--300~K and estimated the uncertainties from the variation among these fitting ranges. We obtain $\theta_{\mathrm W}^{a}=-55(2)$~K and $\theta_{\mathrm W}^{c}=-51(2)$~K. The Curie constants from the 100--300~K fits yield effective moments of $3.13(2)$ and $3.28(2)\,\mu_{\mathrm B}$ per Ni, respectively. Using $\mu_{\mathrm{eff}}=g\sqrt{S(S+1)}\,\mu_{\mathrm B}$ with $S=1$, we obtain $g_a=2.22(1)$ and $g_c=2.32(1)$. Neither field orientation exhibits a pronounced susceptibility cusp at $T_{\mathrm N}$. The susceptibility anisotropy grows upon cooling, with $\chi_c/\chi_a$ increasing from 1.2 at 10~K to 1.9 at 2.5~K.

The zero-field specific heat exhibits a sharp peak at $T_{\mathrm N}=5.7(1)$~K [Fig.~\ref{fig:SI_bulk}(b)], with no additional anomalies up to room temperature. We estimated the lattice contribution by fitting the specific heat between 40 and 295~K to a Debye--Einstein model,
\begin{equation}
\begin{split}
C_{\mathrm{ph}}(T)=(1+\alpha T)\big[&(8-n_{\mathrm E})D(T,\Theta_{\mathrm D})\\
&+n_{\mathrm E}E(T,\Theta_{\mathrm E})\big],
\end{split}
\end{equation}
where $D$ and $E$ are the Debye and Einstein heat capacities per mole of atoms, respectively. The weights sum to eight atoms per Ni, and the factor $1+\alpha T$ accounts for anharmonicity. The fit yields $\Theta_{\mathrm D}=280$~K, $\Theta_{\mathrm E}=739$~K, $n_{\mathrm E}=3.46$, and $\alpha=0.86\times10^{-4}$~K$^{-1}$.

The magnetic entropy was obtained by integrating the magnetic specific heat $C_{\mathrm{mag}}=C_p-C_{\mathrm{ph}}$ divided by temperature,
\begin{equation}
\Delta S_{\mathrm{mag}}(T)=\int_{1.95\,\mathrm K}^{T}\frac{C_{\mathrm{mag}}(T')}{T'}\,dT'.
\end{equation}

The magnetic entropy reaches 9.1~J\,mol$_{\mathrm{Ni}}^{-1}$\,K$^{-1}$ at 55~K, consistent with the full spin-1 entropy of $R\ln 3$ [Fig.~\ref{fig:SI_bulk}(b), inset]. Varying $\Theta_{\mathrm D}$ by $\pm10\%$ and refitting the remaining parameters yields an entropy between 7.1 and 11.1~J\,mol$_{\mathrm{Ni}}^{-1}$\,K$^{-1}$ at 55~K (red band in Fig.~\ref{fig:SI_bulk}(b), inset). The entropy recovered at $T_{\mathrm N}$, however, varies by less than 1\% and amounts to only 22\% of $R\ln 3$, indicating substantial short-range magnetic correlations above the ordering temperature.

For both field orientations, the magnetization increases smoothly up to 9~T [Figs.~\ref{fig:SI_bulk}(c) and~\ref{fig:SI_bulk}(d)]. For $B\parallel a$, it rises smoothly at higher fields, reaching $1.63\,\mu_{\mathrm B}$ per Ni at 60~T and 2~K [Fig.~\ref{fig:SI_bulk}(e)]. For $B\parallel c$, the magnetization curves at 0.55 and 1.5~K nearly overlap and exhibit a sloping one-third plateau [Fig.~\ref{fig:SI_bulk}(f)]. At 0.55~K, the differential susceptibility $dM/dB$ exhibits a minimum near 21~T, where $M=0.74\,\mu_{\mathrm B}$ per Ni, followed by a maximum near 29~T. The plateau becomes less pronounced at 5~K and disappears above $T_{\mathrm N}$. Neither field orientation reaches saturation at 60~T.

\newpage
\noindent\begin{minipage}{\columnwidth}\makeatletter\def\@captype{figure}\makeatother
\setlength{\abovecaptionskip}{4pt}
\centering
\includegraphics[width=\columnwidth]{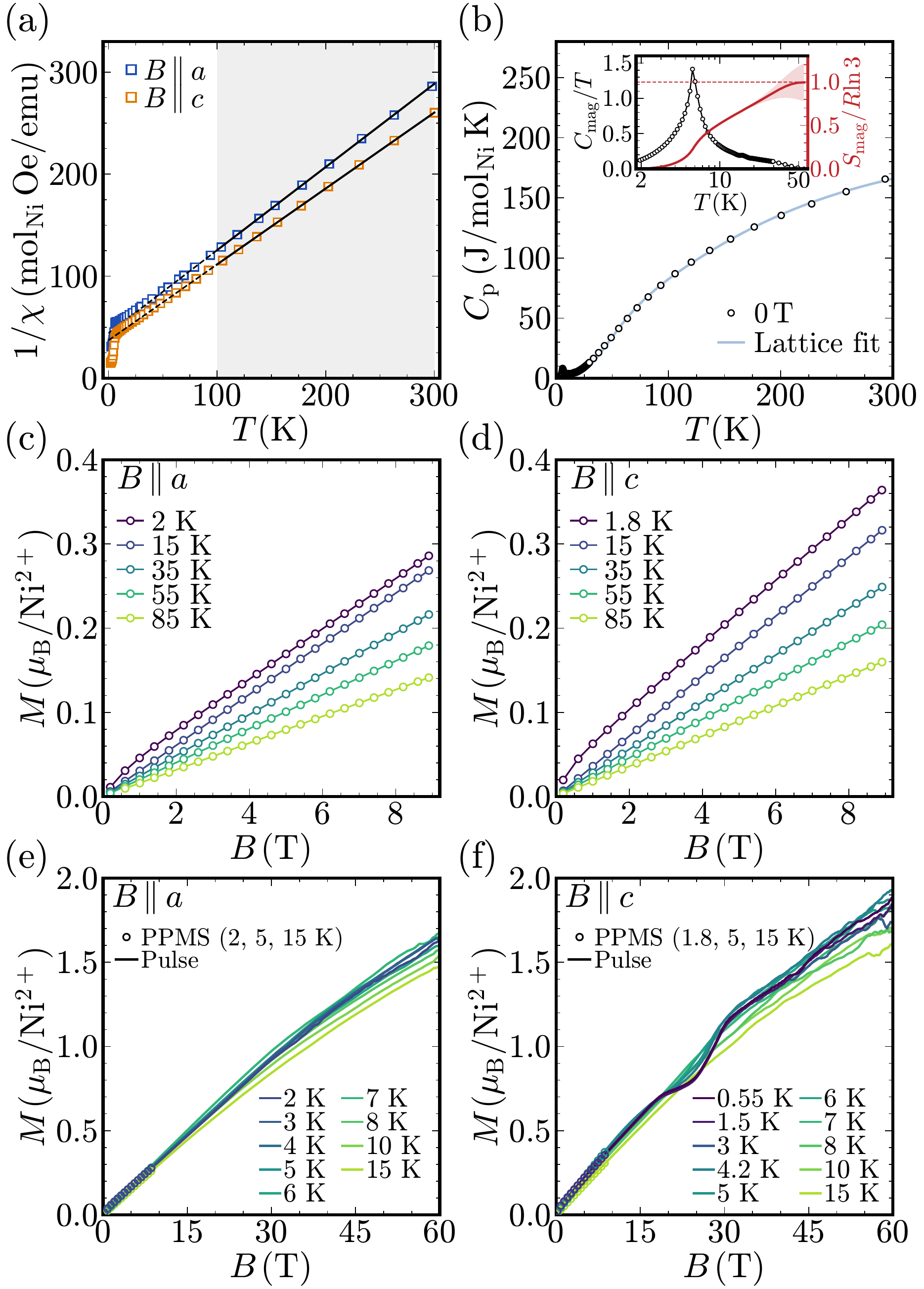}
\caption{Bulk magnetic and thermodynamic properties of K$_2$Ni$_2$(SeO$_3$)$_3$.
(a)~Inverse susceptibility at 0.1~T for $B\parallel a$ and $B\parallel c$. Solid lines show Curie--Weiss fits over 100--300~K (shaded) and dashed lines show their extrapolations.
(b)~Zero-field specific heat and the Debye--Einstein fit (solid blue line). The inset shows $C_{\mathrm{mag}}/T$ (left axis) and the magnetic entropy normalized to $R\ln 3$ (right axis). The red band indicates the sensitivity to the phonon background.
(c),(d)~Isothermal magnetization measured in the PPMS for $B\parallel a$ and $B\parallel c$, respectively.
(e),(f)~Corresponding pulsed-field magnetization (lines) with PPMS measurements (circles) overlaid.}
\label{fig:SI_bulk}
\end{minipage}\par\medskip

\clearpage
\endgroup
\twocolumngrid
\section{Temperature and field dependence of magnetic order}
\label{sec:SM-magnetic-order}

Zero-field elastic cuts from our SEQUOIA measurements reveal magnetic peaks at the K points of the triangular lattice upon cooling [Fig.~\ref{fig:SI_SEQ_elastic}(a)--(c)]. At 1.4~K, these peaks are sharp in the $hk$ plane and extend into rods of diffuse scattering along $l$, with intensity maxima near both integer and half-integer $l$ [Fig.~\ref{fig:SI_SEQ_elastic}(d),(h)]. The magnetic peaks weaken markedly at 7~K and are no longer resolved at 30~K, whereas the nuclear reflection at $(-1,0,0)$ persists [Fig.~\ref{fig:SI_SEQ_elastic}(g),(i)].

Our HYSPEC measurements at 1.8~K show that a magnetic field along $c$ suppresses the magnetic peaks at the K points in the $l=0$ plane and enhances the intensity at the nuclear reflection $(1,0,0)$ [Fig.~\ref{fig:SI_HYS_elastic}(a)--(d)]. At 14~T, the integrated intensity at $(-\tfrac13,\tfrac23,0)$ decreases to $0.72\pm0.04$ of its zero-field value, while that at $(1,0,0)$ increases by a factor of $4.2\pm0.5$ [Fig.~\ref{fig:SI_HYS_elastic}(i),(k)], consistent with the development of a uniform magnetization along $c$.

The magnetic field also redistributes intensity along the rods of diffuse scattering from $l=0$ toward $l=\pm\tfrac12$ [Fig.~\ref{fig:SI_HYS_elastic}(e)--(h)]. Along $(-\tfrac23,\tfrac43,l)$, the intensity near $l=0$ decreases by 38\% at 14~T, while that near $l=\pm\tfrac12$ nearly doubles relative to zero field [Fig.~\ref{fig:SI_HYS_elastic}(j)]. This redistribution suggests that the applied field favors interbilayer correlations associated with the half-integer stacking component.
\par\onecolumngrid
\vspace*{\fill}
\noindent\begin{minipage}{\textwidth}\makeatletter\def\@captype{figure}\makeatother
\centering
\includegraphics[width=.958\textwidth]{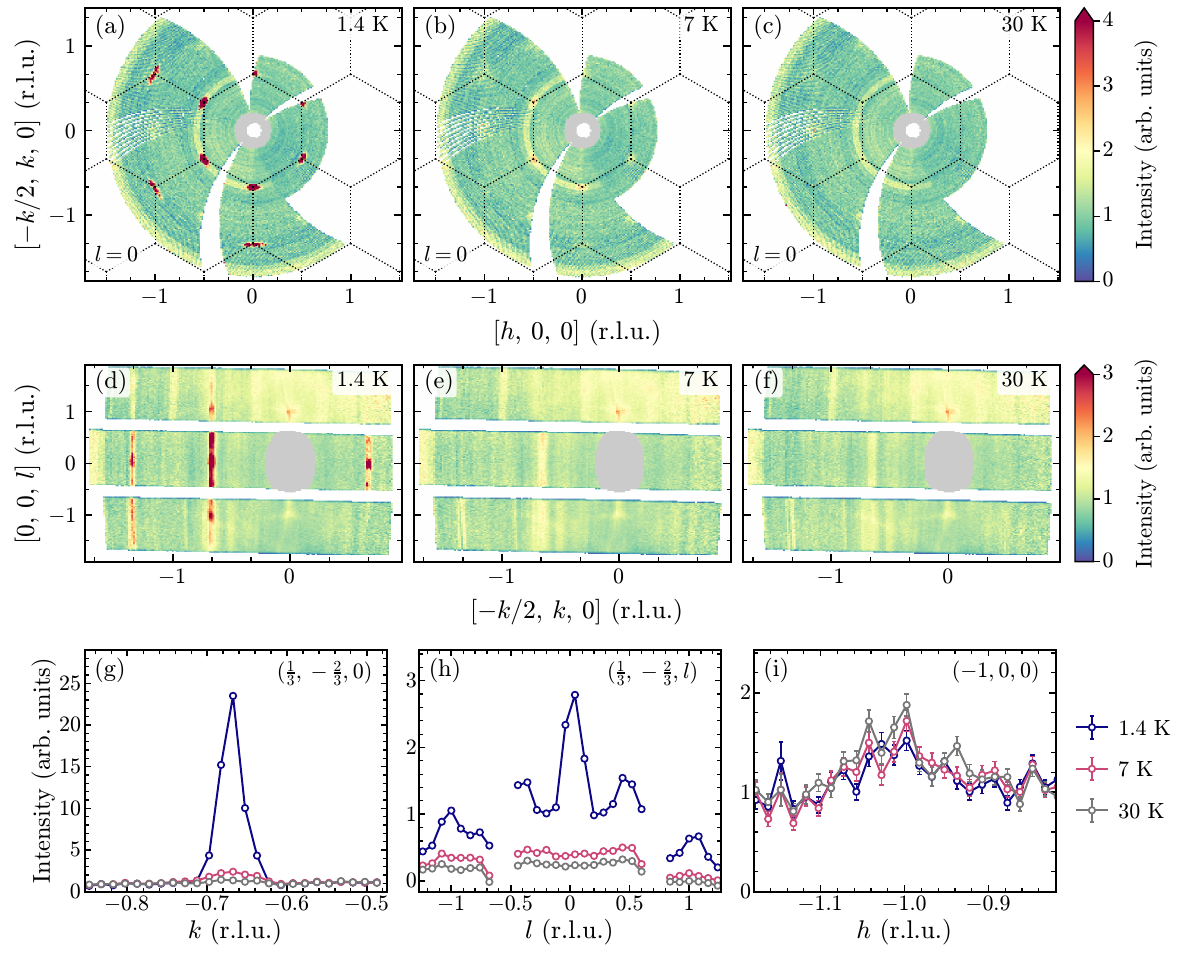}
\caption{Zero-field elastic scattering measured on SEQUOIA at 1.4, 7, and 30~K ($|E|\leq0.11$~meV). (a)--(c)~$(h,k,0)$ maps integrated over $|l|\leq0.15$. Dotted lines mark Brillouin-zone boundaries. (d)--(f)~Maps in the $(-k/2,k,l)$ plane integrated over $|h+k/2|\leq0.2$. Each row is normalized to the median intensity of its 30~K map. White indicates missing coverage and gray masks the direct beam. (g)~$k$ scan through $(\tfrac13,-\tfrac23,0)$. (h)~$l$ scan along $(\tfrac13,-\tfrac23,l)$, integrated over $|\Delta k|<0.05$ with the background estimated from $0.07<|\Delta k|<0.13$ subtracted at each $l$. Here $\Delta k$ denotes the offset from the magnetic rod. Gaps indicate insufficient common coverage. (i)~$h$ scan through $(-1,0,0)$. The in-plane cuts in (g) and (i) are integrated over $\pm0.05$~r.l.u.\ transverse to the scan. Error bars show counting uncertainties.}
\label{fig:SI_SEQ_elastic}
\end{minipage}\par
\vspace*{\fill}
\clearpage
\vspace*{\fill}
\noindent\begin{minipage}{\textwidth}\makeatletter\def\@captype{figure}\makeatother
\centering
\includegraphics[width=.99\textwidth]{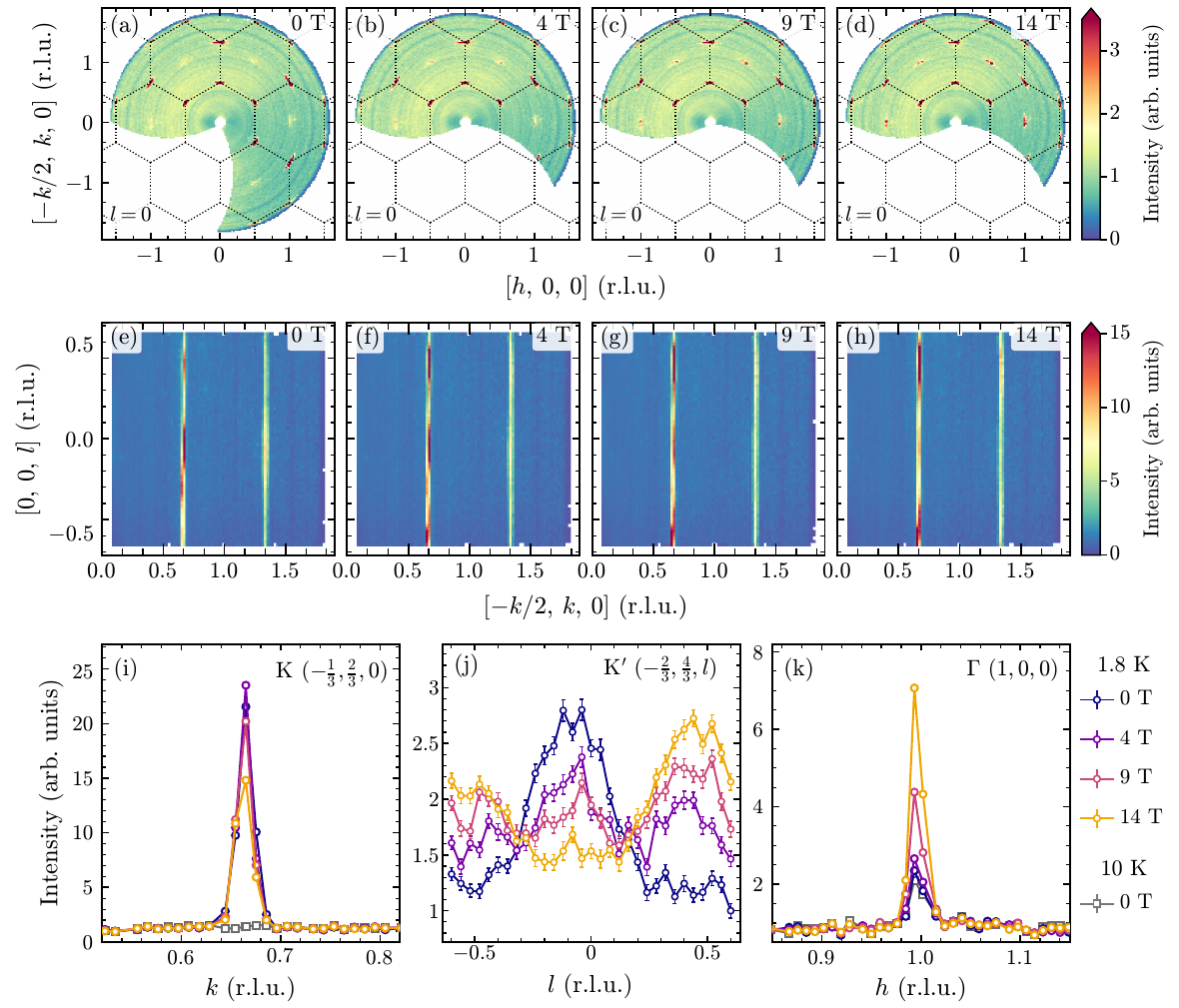}
\caption{Elastic scattering measured on HYSPEC at 1.8~K for $B\parallel c$ ($E_i=8.4$~meV, $|E|\leq0.1$~meV). (a)--(d)~$(h,k,0)$ maps integrated over $|l|\leq0.15$. Dotted lines mark Brillouin-zone boundaries. (e)--(h)~Maps in the $(-k/2,k,l)$ plane integrated over $|h+k/2|\leq0.05$. Each row is normalized to the median intensity of the corresponding zero-field map at 10~K. White indicates missing coverage. (i)~$k$ scan through $(-\tfrac13,\tfrac23,0)$. (j)~$l$ scan along $(-\tfrac23,\tfrac43,l)$, with the same integration and background subtraction as in Fig.~\ref{fig:SI_SEQ_elastic}(h). Intensities near $l=0$ and $\pm\tfrac12$ are averaged over windows of half-width 0.10~r.l.u. (k)~$h$ scan through $(1,0,0)$. Integrated intensities in (i) and (k) are obtained from Gaussian fits to cuts integrated over $|l|\leq0.15$ and $\pm0.05$~r.l.u.\ transverse to the scan. Gray squares show the 10~K zero-field reference. Error bars indicate counting uncertainties.}
\label{fig:SI_HYS_elastic}
\end{minipage}\par
\vspace*{\fill}
\clearpage
\twocolumngrid
\section{Magnetic structure refinement}
\label{sec:SM-powder}
The maxima near integer and half-integer $l$ observed in our single-crystal measurements [Figs.~\ref{fig:SI_SEQ_elastic} and \ref{fig:SI_HYS_elastic}] motivate a two-component analysis of the zero-field neutron powder diffraction data. We fitted the difference pattern $\Delta I=I_{1.5\,\mathrm K}-I_{10\,\mathrm K}$ over $0.63\leq Q\leq3.70$~\AA$^{-1}$, excluding the shaded intervals around nuclear Bragg peaks in Fig.~\ref{fig:SI_powgen_difference}(a).

We considered two stacking arrangements of ferromagnetic Ni dimers with $120^\circ$ order within each triangular sheet [Fig.~\ref{fig:SI_powgen_spin_stacking}]. The Ni ions occupy the $4f$ sites of $P6_3/mmc$ (Table~\ref{tab:structure}). We used the 10~K neutron diffraction values $a=5.4310$~\AA, $c=17.3497$~\AA, and $z_{\mathrm{Ni}}=0.16658$. The three sublattice spins make angles of $0^\circ$ and $\pm120^\circ$ with the $c$ axis in a common plane perpendicular to $\mathbf{k}_{ab}=(\tfrac13,\tfrac13)$. Translation by $c$ preserves the spin orientations for $\mathbf{k}_1=(\tfrac13,\tfrac13,0)$ and reverses them for $\mathbf{k}_2=(\tfrac13,\tfrac13,\tfrac12)$.

Following Paddison \textit{et al.}~\cite{paddisonSPINVERTProgramRefinement2013}, we calculated the powder-averaged magnetic scattering by summing the contributions from distinct pairs of spins,
\begin{equation}
I(Q)=\frac{F^2(Q)}{N}\!\sum_{i\ne j}\!
\Bigl[
A_{ij}\frac{\sin x}{x}
+B_{ij}\Bigl(
\frac{\sin x}{x^3}-\frac{\cos x}{x^2}
\Bigr)
\Bigr],
\end{equation}
where $x=Qr_{ij}$, $N$ is the number of reference spins, and
\begin{equation}
\begin{aligned}
A_{ij}&=\langle\mathbf S_i\cdot\mathbf S_j\rangle
-\langle(\mathbf S_i\cdot\hat{\mathbf r}_{ij})(\mathbf S_j\cdot\hat{\mathbf r}_{ij})\rangle,\\
B_{ij}&=3\langle(\mathbf S_i\cdot\hat{\mathbf r}_{ij})(\mathbf S_j\cdot\hat{\mathbf r}_{ij})\rangle
-\langle\mathbf S_i\cdot\mathbf S_j\rangle.
\end{aligned}
\end{equation}
Here $\hat{\mathbf r}_{ij}$ is the unit vector connecting the two Ni sites, and the brackets denote an average over the three magnetic sublattices. We used unit-length spins and absorbed the overall magnetic scattering amplitude into a common scale factor.

At 1.5~K, we assumed long-range $120^\circ$ correlations within each sheet and exponentially decaying correlations between bilayers. For each stacking arrangement, we multiplied the pair contributions from bilayers separated by $nc/2$ by $\exp[-nc/(2\xi_c)]$, retaining the lateral offset between successive bilayers. Averaging over the two choices of the reference bilayer gives the stacking correlation function
\begin{equation}
C_n=e^{-nc/(2\xi_c)}
\biggl[w+(1-w)\cos\left(\frac{\pi n}{2}\right)\biggr],
\end{equation}
where $w$ is the relative weight of the $\mathbf{k}_1$ component. We accounted for the $Q$-dependent resolution using the 10~K nuclear Bragg peak profiles. The pair sums included bilayer separations up to $n=47$, with pair distances binned in intervals of 0.01~\AA.

To account for residual magnetic correlations at 10~K, we assumed short-range $120^\circ$ correlations confined to individual triangular sheets,
\begin{equation}
\langle\mathbf S_i\cdot\mathbf S_j\rangle_{10\,\mathrm K}
=\cos(\phi_i-\phi_j)e^{-r_{ij}/\xi_{ab}},
\end{equation}
where $\phi_i=0,\pm2\pi/3$ labels the three sublattices. An isotropic average over spin orientations gives $A_{ij}=\tfrac23\langle\mathbf S_i\cdot\mathbf S_j\rangle$ and $B_{ij}=0$. We multiplied the squared free-ion Ni$^{2+}$ magnetic form factor by the Debye--Waller factor,
\begin{equation}
F^2(Q)=f_{\mathrm{Ni}^{2+}}^2(Q)
\exp(-U_{\mathrm{iso}}Q^2).
\end{equation}
For both temperatures, we fixed $U_{\mathrm{iso}}$ at the Ni value of $0.0077(4)$~\AA$^2$ refined from the 10~K neutron diffraction pattern (Table~\ref{tab:structure}).

We fitted the difference pattern [Fig.~\ref{fig:SI_powgen_difference}(b) and (d)--(h)] to
\begin{equation}
\Delta I(Q)=A\biggl[
wI_1(Q)+(1-w)I_2(Q)-I_{10\,\mathrm K}(Q)
\biggr],
\end{equation}
where $I_1$ and $I_2$ are the calculated profiles for the two stacking arrangements [Fig.~\ref{fig:SI_powgen_difference}(c)]. We refined the scale factor $A$, the relative weight $0\leq w\leq1$, the interbilayer correlation length $\xi_c$ at 1.5~K, and the in-plane correlation length $\xi_{ab}$ at 10~K by minimizing the reduced chi-squared
\begin{equation}
\chi^2_{\mathrm{red}}=\frac{1}{N_Q-p}\sum_{i=1}^{N_Q}
\frac{[\Delta I_{\mathrm{obs}}(Q_i)
-\Delta I_{\mathrm{calc}}(Q_i)]^2}
{\sigma_i^2},
\end{equation}
where $N_Q$ is the number of data points, $p$ is the number of fitted parameters, and $\sigma_i$ is the counting uncertainty at $Q_i$.

The $\mathbf{k}_1$ component alone underestimates the high-$Q$ shoulder of the first magnetic peak [Fig.~\ref{fig:SI_powgen_difference}(b)]. Including the $\mathbf{k}_2$ component improves the fit to this shoulder and reduces $\chi^2_{\mathrm{red}}$ from 0.826 to 0.768. The refinement yields an interbilayer correlation length of $\xi_c=21.0(9)$~\AA\ at 1.5~K, a relative weight of $w=0.789(14)$ for the $\mathbf{k}_1$ component, and an in-plane correlation length of $\xi_{ab}=10.5(14)$~\AA\ at 10~K. The quoted uncertainties are estimated from the least-squares covariance matrix. Allowing independent correlation lengths for the two components does not appreciably improve the fit. The predominance of the $\mathbf{k}_1$ component indicates that the spin arrangement preferentially repeats upon translation by $c$ [Fig.~\ref{fig:SI_powgen_spin_stacking}]. Both stacking correlations can arise within a single disordered stacking sequence, and the powder diffraction data alone cannot distinguish this scenario from the coexistence of two magnetic phases. The model overestimates the peak intensity near $2.04$~\AA$^{-1}$ and underestimates it near $2.07$~\AA$^{-1}$ [Fig.~\ref{fig:SI_powgen_difference}(e)].
\par\onecolumngrid
\clearpage
\vspace*{\fill}
\noindent\begin{minipage}{\textwidth}\makeatletter\def\@captype{figure}\makeatother
\centering
\includegraphics[width=.965\linewidth]{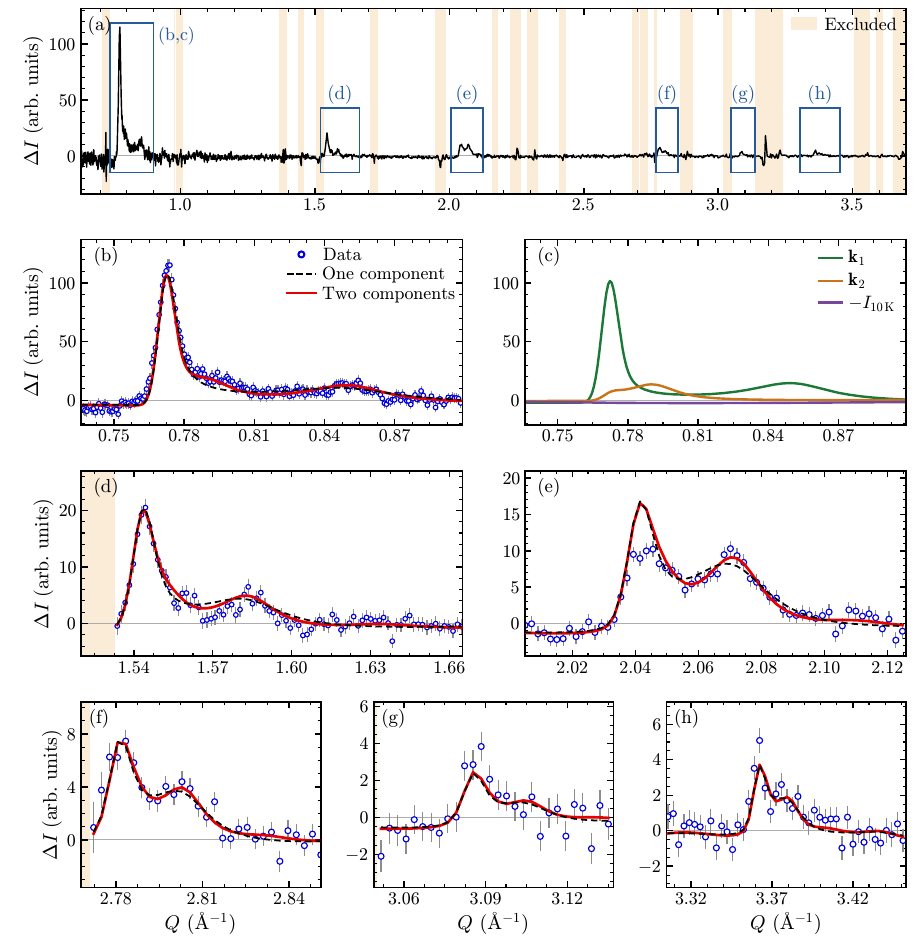}
\caption{(a) POWGEN difference pattern $I_{1.5\,\mathrm K}-I_{10\,\mathrm K}$. The shaded intervals around nuclear Bragg peaks were excluded from the fit. Figure~\ref{fig:se1order}(e) shows the data in (a) with these intervals omitted and adjacent bins averaged in pairs for display. Blue boxes indicate the $Q$ ranges shown below. (b) and (d)--(h) Enlarged views of the magnetic peaks. Dashed black curves show fits with $\mathbf{k}_1$ alone and solid red curves include both stacking components. (c) Contributions of the two stacking components and the subtracted 10~K signal over the same $Q$ range as in (b).}
\label{fig:SI_powgen_difference}
\end{minipage}\par
\vspace*{\fill}
\clearpage
\twocolumngrid
We tested the sensitivity of the refinement to the assumed spin structure [Fig.~\ref{fig:SI_powgen_spin_stacking}] by varying one angle at a time and refining $A$, $w$, $\xi_c$, and $\xi_{ab}$ at each fixed angle. Rotating the upper-sheet spins by $\varphi$ within the common spin plane preserves the $120^\circ$ order in each sheet while varying the angle between spins within each dimer. The minimum in $\chi^2_{\mathrm{red}}$ near $\varphi=23^\circ$ is broad, and the parallel configuration fits nearly as well [Fig.~\ref{fig:SI_powgen_spin_sensitivity}(a)]. Antiparallel alignment is strongly disfavored. The diffraction data thus favor ferromagnetic intradimer correlations while allowing moderate canting.

For a symmetric Y structure, the opening angle $\beta$ between the spin along $c$ and either of the two canted spins refines to $104^\circ$ for equal moments [Fig.~\ref{fig:SI_powgen_spin_sensitivity}(b)], implying a finite net moment within each sheet. Allowing a smaller moment along $c$ while requiring the net moment of each sheet to vanish, $m_{\mathrm{axial}}=-2m_{\mathrm{inclined}}\cos\beta$, shifts the minimum to $108^\circ$. However, the improvement over the ideal $120^\circ$ structure arises primarily from the two peaks near $Q=2.04$ and $2.07$~\AA$^{-1}$ [Fig.~\ref{fig:SI_powgen_difference}(e)]. Excluding this region yields $\beta\simeq117^\circ$. We therefore retain the ideal $120^\circ$ structure as our reference.

For ideal $120^\circ$ order, a common rotation $\alpha$ of all spins within their plane leaves the sublattice-averaged spin correlation tensor unchanged [Fig.~\ref{fig:SI_powgen_spin_sensitivity}(c)]. Rotating the spin plane about $c$, however, changes the magnetic polarization factor. The minimum at $\Delta\psi=0$ favors a spin plane perpendicular to $\mathbf{k}_{ab}$ [Fig.~\ref{fig:SI_powgen_spin_sensitivity}(d)].
\par\onecolumngrid
\vspace{18pt}
\noindent\begin{minipage}[t]{.485\textwidth}\vspace{0pt}\makeatletter\def\@captype{figure}\makeatother
\centering
\includegraphics[width=\linewidth]{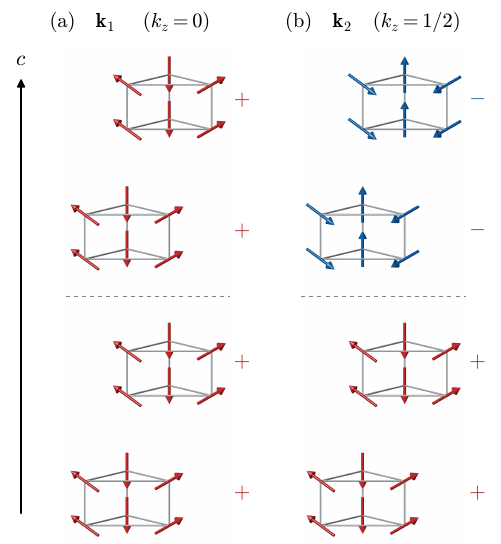}
\caption{Stacking patterns for (a)~$\mathbf{k}_1$ and (b)~$\mathbf{k}_2$. Each bilayer shows three dimers. Red ($+$) and blue ($-$) denote the reference spin pattern and its reversal. Upon translation by $c$ across the dashed line, the pattern repeats in (a) and reverses in (b).}
\label{fig:SI_powgen_spin_stacking}
\end{minipage}\hfill
\begin{minipage}[t]{.485\textwidth}\vspace{0pt}\makeatletter\def\@captype{figure}\makeatother
\centering
\includegraphics[width=\linewidth]{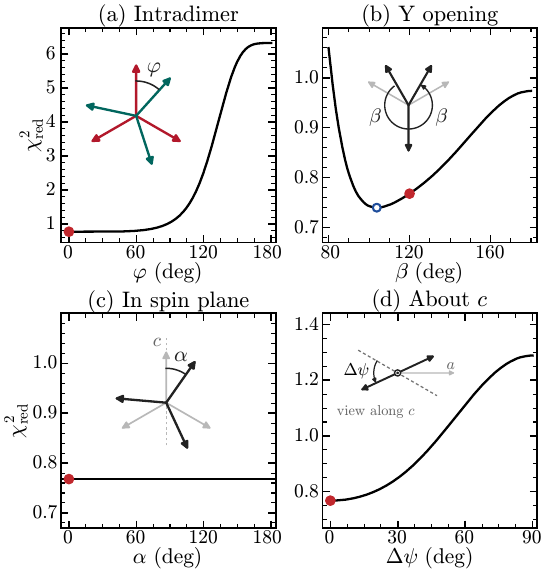}
\caption{Sensitivity of the powder diffraction fit to (a) the intradimer angle, (b) the Y opening angle for equal moments, (c) a common rotation within the spin plane, and (d) a rotation of the spin plane about $c$. Red dots mark the reference structure of Fig.~\ref{fig:se1order}(e). The open circle marks the minimum in (b).}
\label{fig:SI_powgen_spin_sensitivity}
\end{minipage}\par
\vspace*{\fill}
\clearpage
\twocolumngrid

\section{Additional inelastic neutron scattering data}
\label{sec:SM-ins}

At 1.4~K, the zero-field SEQUOIA spectra show intense low-energy scattering near the K points and a broad continuum around the M point [Fig.~\ref{fig:SI_SEQ_INS}(a)]. The 1.3~meV peak at the M point disperses downward toward the K point and upward toward the $\Gamma$ point, consistent with a saddle point [Figs.~\ref{fig:SI_SEQ_INS}(d)--\ref{fig:SI_SEQ_INS}(f)]. At 7~K, just above $T_{\mathrm N}$, the scattering near the K points broadens in momentum, the M-point peak disappears, and spectral weight fills the apparent gap. Broad inelastic scattering persists up to 30~K [Figs.~\ref{fig:SI_SEQ_INS}(b) and \ref{fig:SI_SEQ_INS}(c)].

Figure~\ref{fig:SI_HYS_QE_K} shows the excitation spectrum along the out-of-plane direction through the K point measured on HYSPEC in fields up to 14~T. Neither branch shows measurable dispersion along $l$. This observation is consistent with the short-range interbilayer correlations inferred from neutron diffraction [Fig.~\ref{fig:se1order}(e)] and supports the integration over $l$ used in Fig.~\ref{fig:spectrum}. We therefore neglect exchange interactions between neighboring bilayers in our spin-wave calculations.
\par\onecolumngrid
\vspace*{\fill}
\noindent\begin{minipage}{\textwidth}\makeatletter\def\@captype{figure}\makeatother
\centering
\includegraphics[width=\linewidth]{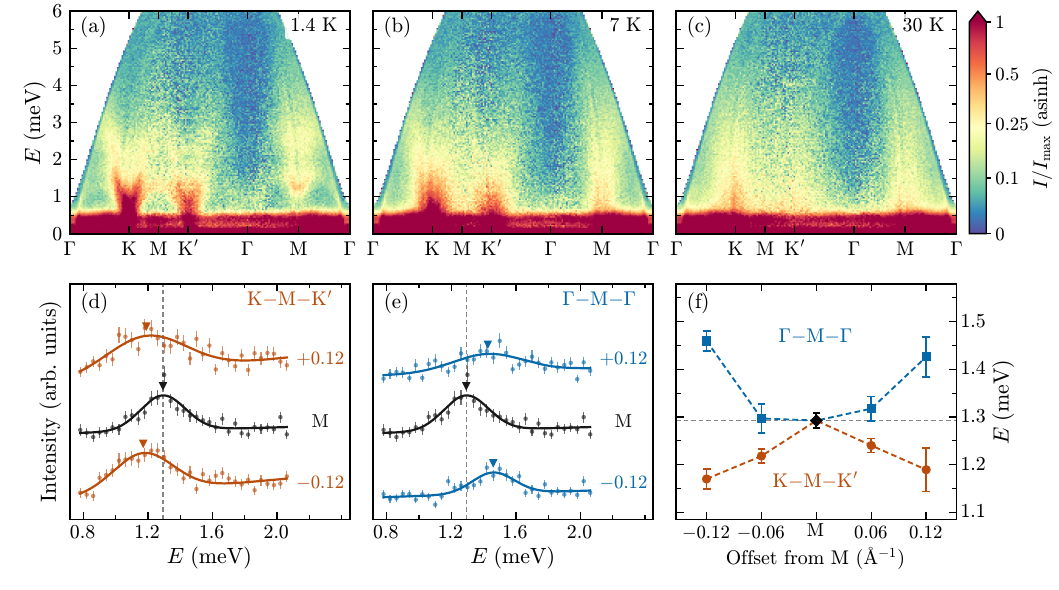}\vspace{-7pt}
\caption{(a)--(c) Zero-field SEQUOIA spectra at 1.4, 7, and 30~K with $E_i=8$~meV along the path in Fig.~\ref{fig:SI_brillouin_zone_path}. The maps share an intensity scale and use the binning and integration ranges of Figs.~\ref{fig:spectrum}(f)--\ref{fig:spectrum}(i). The nearly flat band near 0.4~meV arises from the cryostat. (d),(e) \mbox{Constant-$\mathbf{Q}$} cuts at and near the M point $(\tfrac12,0,0)$ at 1.4~K, offset vertically and labeled by displacement from the M point in \AA$^{-1}$. Each cut integrates over $\pm0.03$~\AA$^{-1}$ in both in-plane directions and $|l|\leq1$. Triangles mark the centers of Gaussian fits with a linear background (solid lines). (f) Fitted peak energies with standard errors. Dashed curves guide the eye. Gray lines mark the peak energy at the M point.}
\label{fig:SI_SEQ_INS}
\end{minipage}\par
\vspace*{\fill}
\noindent\begin{minipage}{\textwidth}\makeatletter\def\@captype{figure}\makeatother
\centering
\includegraphics[width=\linewidth]{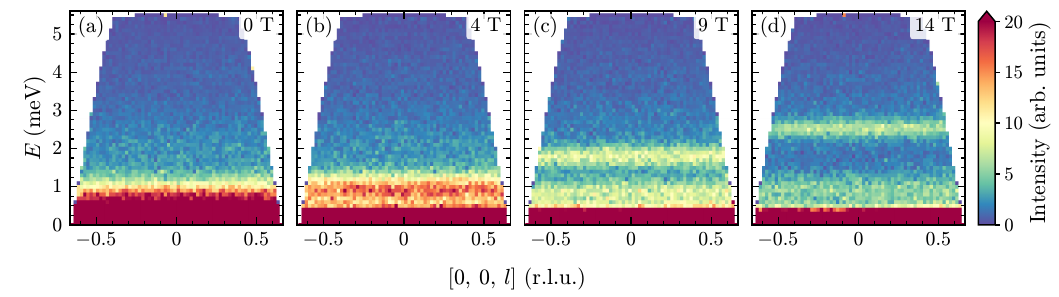}\vspace{-7pt}
\caption{INS spectra along the out-of-plane direction through the K point, measured on HYSPEC at 1.8~K with $E_i=8.4$~meV. Fields of (a)~0, (b)~4, (c)~9, and (d)~14~T were applied along $c$. The data were integrated over $\pm0.05$~r.l.u.\ along both $[h,0,0]$ and $[-k/2,k,0]$ about $(-\tfrac13,\tfrac23,l)$.}
\label{fig:SI_HYS_QE_K}
\end{minipage}\par
\vspace*{\fill}
\clearpage
\twocolumngrid
\providecommand{\SQScite}{\cite{zungerSpecialQuasirandomStructures1990}}
\providecommand{\Sunnycite}{\cite{Dahlbom2025}}
\providecommand{\ParetoGPcite}{\cite{balandatBoTorch2020,gardnerGPyTorch2018}}
\providecommand{\ParetoAcqcite}{\cite{daultonParallel2021,amentUnexpected2023}}
\section{Determination of the spin Hamiltonian}
\label{sec:SM-computation}

We investigate how well the experimental data constrain the parameters of the spin Hamiltonian, particularly the strength of the exchange disorder. We ask whether a single set of parameters can simultaneously account for the field evolution of the sharp excitations at the K point and the broad continuum at the M point, the field dependence of the magnetization $M_c(B)$, and the temperature dependence of the magnetic susceptibility $\chi_c(T)$. Since the parameters obtained from a simultaneous fit may depend on the relative weights assigned to these four datasets, we quantify the agreement with each dataset separately using multi-objective Bayesian optimization. This approach allows us to examine which features of the Hamiltonian are robust against changes in the relative importance assigned to the different measurements and which discrepancies with experiment persist across the range of solutions explored.

For completeness, we write the spin Hamiltonian used in the optimization as
\begin{equation}
\begin{aligned}
\mathcal H={}&J_0\sum_i\mathbf S_{i,1}\cdot\mathbf S_{i,2}\\
&+\sum_{p,\ell}J_{1,\ell}^{(p)}
\sum_{\langle ij\rangle\in p}
\mathbf S_{i,\ell}\cdot\mathbf S_{j,\ell}\\
&-D\sum_{i,\ell}(S_{i,\ell}^{z})^2
-g_c\mu_{\mathrm B}B\sum_{i,\ell}S_{i,\ell}^{z},
\end{aligned}
\label{eq:s8-hamiltonian}
\end{equation}
where the plaquette-dependent exchange is given by
\begin{equation}
J_{1,\ell}^{(p)}=J_1\left[1-(-1)^\ell\eta_p\delta\right].
\label{eq:s8-plaquette}
\end{equation}
Here, $i$ labels the dimers, $\ell=1,2$ the two sheets of a bilayer, and $p$ the Se1-centered triangular plaquettes. The binary variable $\eta_p=\pm1$ specifies which of the two mirror-related Se1 positions is occupied. As discussed in the main text, we absorb the diagonal exchange $J_2$ into an effective $J_1$ and assume isotropic exchange interactions. The Hamiltonian thus contains five adjustable parameters, $J_0$, $J_1$, $\delta$, $D$, and $g_c$, whose search ranges are summarized in Table~\ref{tab:s8-ranges}.

\nopagebreak[4]\vfill\nobreak
\noindent\begin{minipage}{\columnwidth}\makeatletter\def\@captype{table}\makeatother
\caption{Parameter ranges used in the refinement. We imposed $J_0<0$ and allowed the bond contrast to approach zero.}
\label{tab:s8-ranges}
\centering
\setlength{\tabcolsep}{1pt}
\begin{tabular*}{\linewidth}{@{\extracolsep{\fill}}ccccc@{}}
\hline\hline
$J_0$ (meV) & $J_1$ (meV) & $\delta$ & $D$ (meV) & $g_c$\\
\hline
$[-0.25,0)$ & $[0.80,1.25]$ & $(0,0.65]$ & $[0.10,0.65]$ & $[2.26,2.36]$\\
\hline\hline
\end{tabular*}
\end{minipage}\par
\newpage

\begingroup\clubpenalty=10000
The three exchange interactions within each plaquette are correlated by construction [Fig.~\ref{fig:s8-sqs}(a)]. The plaquette centers form a triangular lattice [Fig.~\ref{fig:s8-sqs}(b)], on which we assume that the two Se1 orientations are equally probable and statistically independent. To reproduce the short-range correlations of this random distribution in a finite supercell, we adopt the special quasirandom structure (SQS) approach of Zunger \textit{et al.}~\SQScite. We construct 20 symmetry-inequivalent SQSs, each consisting of a $6\times6$ bilayer with periodic boundary conditions, containing 72 Ni sites and $N_p=36$ plaquettes with 18 of each orientation. We require the orientational pair correlation function
\begin{equation}
C(\mathbf r)=\frac{1}{N_p}\sum_{p=1}^{N_p}\eta_p\eta_{p+\mathbf r},
\label{eq:s8-pair}
\end{equation}
to vanish along each first- and second-neighbor direction. For each such displacement $\mathbf r$, this condition requires that equal numbers of plaquette pairs have parallel and antiparallel Se1 orientations across the supercell. Locally, the two orientations need not occur equally often. For example, four of the six first neighbors and only one of the six second neighbors of the plaquette highlighted in Fig.~\ref{fig:s8-sqs}(b) share its orientation. Figures~\ref{fig:s8-sqs}(c) and \ref{fig:s8-sqs}(d) show the corresponding exchange networks in the two sheets. We use the same 20 SQSs throughout the optimization to minimize statistical fluctuations when comparing different parameter sets.\par\endgroup

Residual correlations at larger separations are unavoidable in a finite supercell with equal populations of the two orientations. In particular, $\sum_p\eta_p=0$ imposes the sum rule
\begin{equation}
\sum_{\mathbf r\ne0}C(\mathbf r)=-1,
\label{eq:s8-sumrule}
\end{equation}
where the sum runs over all distinct nonzero displacement vectors in the periodic supercell. This constraint accounts for the overall negative bias of the correlations beyond the second coordination shell [Fig.~\ref{fig:s8-sqs}(e)]. To assess how well the 20 selected SQSs represent the full ensemble, we enumerate all $3\,528\,000$ configurations satisfying the same constraints. The corresponding averages of the pair correlations differ by less than 0.017 for every coordination shell.

\onecolumngrid
\clearpage
\vspace*{\fill}
\noindent\begin{minipage}{\textwidth}\makeatletter\def\@captype{figure}\makeatother
\centering
\includegraphics[width=.994\linewidth]{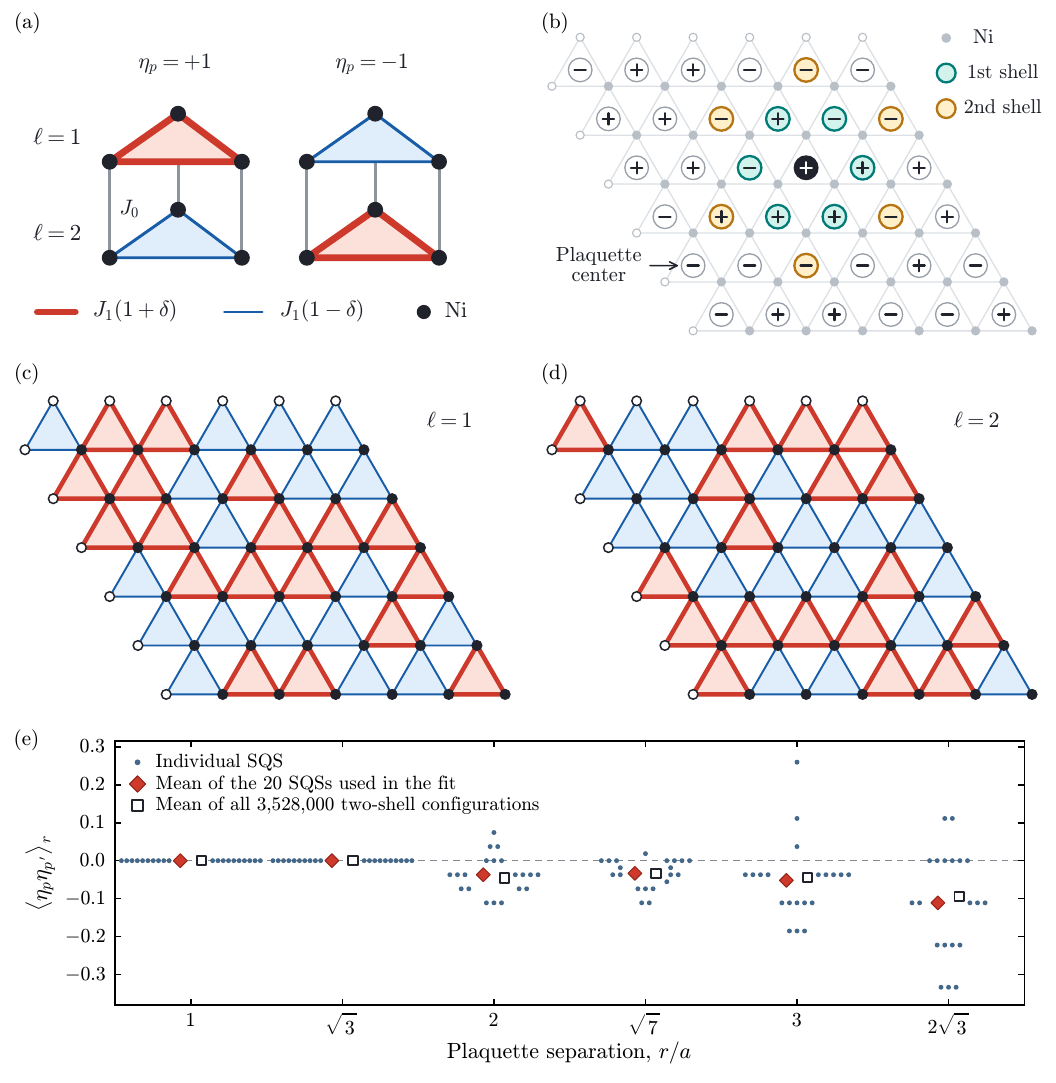}
\caption{Plaquette exchange disorder and special quasirandom structures. (a) The two mirror-related Se1 orientations, $\eta_p=\pm1$, interchange the strong (thick red lines) and weak (thin blue lines) exchange interactions between the two sheets of a bilayer. Black circles denote Ni sites, and gray lines represent the intradimer exchange $J_0$. (b) Triangular lattice of plaquette centers superimposed on the underlying Ni lattice (light gray) for one of the 20 SQSs used in the optimization. The symbols $+$ and $-$ indicate the two Se1 orientations. Green and yellow circles denote the first and second neighbors of the plaquette highlighted in black, respectively. (c,d) Corresponding exchange networks in sheets $\ell=1$ and 2, respectively. Open circles denote periodic images of Ni sites. (e) Orientational pair correlations averaged over all plaquette pairs in each coordination shell and plotted as a function of the plaquette separation $r$, expressed in units of the nearest-neighbor plaquette spacing $a$. Blue dots represent individual SQSs, red diamonds their average, and open squares the average over all $3\,528\,000$ configurations satisfying the same constraints. The dashed line indicates the correlation expected for an infinite, perfectly random system. Symbols are horizontally displaced for clarity.}
\label{fig:s8-sqs}
\end{minipage}\par
\vspace*{\fill}
\clearpage
\twocolumngrid

\begingroup
\linespread{1.0}\selectfont
\setlength{\abovedisplayskip}{4pt plus 1pt minus 1pt}
\setlength{\belowdisplayskip}{4pt plus 1pt minus 1pt}
For each parameter set, we minimize the classical energy independently for each disorder configuration and applied magnetic field. Starting from the resulting ground states, we calculate the dynamical spin structure factor using nonlinear spin-wave theory as implemented in \textsc{Sunny}~\Sunnycite, including the leading $1/S$ corrections. The internal momentum summations are performed on a $6\times6\times1$ grid in the Brillouin zone of the supercell, and the dynamical response is evaluated at complex energies $E+i\eta$, with $\eta=0.05$~meV. The calculated intensities include the Ni$^{2+}$ magnetic form factor and the neutron polarization factor. The spectra are averaged over the 20 disorder configurations and convolved with the energy-dependent instrumental resolution calculated using PyChop and scaled to reproduce the measured elastic linewidths. The energy scans in Figs.~\ref{fig:s9-fit} and~\ref{fig:SI_hyspec_k_m_comparison} correspond to the K point $(-\tfrac23,\tfrac13,0)$ and the M point $(-\tfrac12,1,0)$.

We compare the full energy-dependent INS profiles at the K and M points to account for the excitation energies, linewidths, and relative spectral weights, even when individual peaks overlap, as in the 4~T K-point spectrum. For each wave vector $Q=\mathrm{K},\mathrm{M}$, we define the root-mean-square (RMS) deviation in units of the experimental counting uncertainties as
\begin{equation}
\epsilon_Q=\left[\frac{1}{N_Q}\sum_{i=1}^{N_Q}
 \left(\frac{a_Q I^{\mathrm{calc}}_{Qi}-I^{\mathrm{obs}}_{Qi}}{\sigma_{Qi}}\right)^2\right]^{1/2},
\label{eq:SM_joint_fit}
\end{equation}
where $i$ runs over all energy bins and magnetic fields included at $Q$, $I^{\mathrm{calc}}_{Qi}$ and $I^{\mathrm{obs}}_{Qi}$ are the calculated and measured intensities, respectively, and $\sigma_{Qi}$ is the corresponding counting uncertainty. For each parameter set, we determine a single nonnegative intensity scale factor $a_Q$ at each wave vector by minimizing $\epsilon_Q^2$~\cite{paddisonSPINVERTProgramRefinement2013}, which gives
\begin{equation}
a_Q=\max\left[0,\,
\frac{\displaystyle\sum_{i=1}^{N_Q} I^{\mathrm{calc}}_{Qi} I^{\mathrm{obs}}_{Qi}/\sigma_{Qi}^2}
     {\displaystyle\sum_{i=1}^{N_Q} (I^{\mathrm{calc}}_{Qi})^2/\sigma_{Qi}^2}
\right].
\label{eq:s8-ins-scale}
\end{equation}
Using a common scale factor across all fields preserves the relative field dependence of the calculated intensity. At the K point, we include the spectra measured at 4, 9, and 14~T from 0.45 to 2.70~meV in 0.05~meV bins ($N_{\mathrm K}=135$). At the M point, we include the spectra measured at 0, 4, 9, and 14~T from 0.80 to 6.88~meV in 0.08~meV bins ($N_{\mathrm M}=304$).

\clubpenalty=10000\brokenpenalty=10000We calculate the field-dependent magnetization including the leading $1/S$ correction to the ordered moment at each Ni site while keeping the classical spin orientations fixed. We obtain the local spin reductions from the zero-point occupation of the Holstein--Primakoff bosons on a $6\times6\times1$ momentum grid. At each field, we verify the stability of the classical spin configuration on a finer $12\times12\times1$ grid and retain only configurations for which the spin reduction is smaller than $S=1$ at every site. We calculate the magnetization at 0.15~T and in 1~T increments from 1 to 60~T, average over the accepted configurations at each field, and linearly interpolate the resulting curve to the experimental fields.

For comparison with experiment, we average the calibrated rising-field magnetization curves measured at 0.55 and 1.5~K. We divide the measured curve into four field intervals, 0--14, 14--24, 24--32, and 32--60~T, corresponding approximately to the low-field response, the development of the one-third plateau, the rapid increase in magnetization upon leaving the plateau, and the subsequent high-field response [Fig.~\ref{fig:SI_bulk}(f)]. We assign equal weight to each interval in the objective function
\begin{equation}
\epsilon_{\mathrm{mag}}=
\bigg[\sum_{j=1}^4\frac{1}{4n_j}
 \sum_{i\in j}\!\left(M_{c,i}^{\mathrm{calc}}-M_{c,i}^{\mathrm{obs}}\right)^2\bigg]^{1/2},
\label{eq:s8-mag}
\end{equation}
where $n_j$ is the number of measured fields in interval $j$, and $M_{c,i}^{\mathrm{calc}}$ and $M_{c,i}^{\mathrm{obs}}$ are the calculated and measured magnetizations at $B_i$, respectively.

We calculate the uniform magnetic susceptibility along the $c$ axis, $\chi_c$, using a high-temperature series expansion of $T\chi_c$ through sixth order in $\beta=1/(k_{\mathrm B}T)$. Since the total spin projection $S_{\mathrm{tot}}^z=\sum_{i,\ell}S_{i,\ell}^z$ commutes with the Hamiltonian, the zero-field susceptibility per mole of Ni is
\begin{equation}
\chi_c(T)=\frac{N_{\mathrm A}g_c^2\mu_{\mathrm B}^2}{Nk_{\mathrm B}T}
\frac{\operatorname{Tr}\!\left[(S_{\mathrm{tot}}^z)^2e^{-\beta\mathcal H}\right]}
{\operatorname{Tr}\!\left[e^{-\beta\mathcal H}\right]},
\label{eq:s8-chi-trace}
\end{equation}
where $N$ is the number of spins, $N_{\mathrm A}$ is Avogadro's constant, and $\mathcal H$ is evaluated at $B=0$. We evaluate the expansion on connected clusters containing up to six exchange bonds, including the single-ion anisotropy explicitly in each cluster Hamiltonian. We recursively subtract the contributions of all connected proper subclusters and sum the resulting cluster weights over all embeddings in the infinite bilayer.

Following previous applications of linked-cluster expansions to disordered spin systems~\cite{furusakiRandomExchange1995,tangThermodynamics2015}, we perform the quenched disorder average exactly at each order in the expansion. For each embedding involving $n_p$ distinct Se1-centered plaquettes, we average the cluster weights over all $2^{n_p}$ equally probable configurations of $\eta_p=\pm1$. This procedure preserves the correlations among the six exchange bonds associated with each plaquette and makes the susceptibility calculation independent of the finite set of SQSs used for the INS and magnetization calculations. We verify the expansion against the analytical susceptibility of an isolated spin-1 ion with single-ion anisotropy, the HTE10 graph coefficients~\cite{lohmannTenthOrder2014} in the absence of anisotropy, and exact diagonalization of a four-dimer cluster with the full Hamiltonian. In all cases, the expansion coefficients agree through sixth order within numerical precision.

We compare the calculated absolute susceptibility with nine measurements taken upon warming in a field of 0.1~T between 100 and 300~K. The calculation uses the same $g_c$ as the INS and magnetization calculations, with no additional scale factor or a temperature-independent offset. The susceptibility objective function is the relative RMS deviation expressed as a percentage,
\begin{equation}
\epsilon_\chi=100\left[\frac{1}{9}\sum_{i=1}^{9}
\left(\frac{\chi_c^{\mathrm{calc}}(T_i)-\chi_c^{\mathrm{obs}}(T_i)}
{\chi_c^{\mathrm{obs}}(T_i)}\right)^2\right]^{1/2}.
\label{eq:s8-chi}
\end{equation}
\par

We use multi-objective Bayesian optimization to explore the five-dimensional parameter space defined in Table~\ref{tab:s8-ranges}. Our goal is to identify the Pareto front, comprising parameter sets for which improving the agreement with one dataset necessarily worsens the agreement with at least one other dataset. The search starts with 32 parameter sets, 16 derived from preliminary fits and 16 generated using a scrambled Sobol sequence. We model each of the four objective functions using an independent Gaussian process~\ParetoGPcite{} to predict the errors and their uncertainties at unexplored points in parameter space. Subsequent parameter sets are selected in batches of four using the logarithmic formulation of noisy expected hypervolume improvement (qLogNEHVI)~\ParetoAcqcite, which favors parameter sets expected to improve the Pareto front while accounting for uncertainties in the predicted errors. After each batch, we update the Gaussian process models. The search proceeds for 75 iterations, yielding 332 parameter sets in total. We require at least 16 of the 20 SQSs to satisfy the magnetization stability criteria at each calculated field up to 32~T and at least 10 at each higher field. Of the 332 parameter sets, 185 satisfy this requirement and 72 form the Pareto front [Fig.~\ref{fig:s8-pareto}].

To assess the sensitivity of the results to the choice of disorder configurations, we repeat the calculations for all 72 Pareto-optimal parameter sets using a second, independent set of 20 disorder configurations (SQSs). The objective functions are evaluated separately for each set of configurations, including the optimization of the INS intensity scale factors, and the resulting errors are averaged. The susceptibility is independent of the choice of SQSs because the disorder average is performed analytically. Nearly all parameter sets remain on the Pareto front after averaging, indicating that the trade-offs among the four observables are largely insensitive to the choice of disorder configurations.

\textsc{Sunny} flags a possible breakdown of the one-loop expansion for all spectra used in the fit. For set A, this warning is primarily associated with pairs of low-energy magnons on the Goldstone branch arising from the spontaneous breaking of $U(1)$ symmetry. We verified that removing the unstable pole contributions has a negligible effect on the calculated high-energy continuum at the M point.

To select a representative parameter set that balances agreement with all four observables, we normalize each averaged error by its minimum among the 185 eligible parameter sets in the original search and minimize the largest normalized error,
\begin{equation}
R=\max_{\alpha\in\{\mathrm{K},\mathrm{M},\mathrm{mag},\chi\}}
\frac{\epsilon_\alpha}{\epsilon_\alpha^{\mathrm{min}}}.
\label{eq:s8-minimax}
\end{equation}
Among the parameter sets satisfying the magnetization stability criteria for both sets of disorder configurations, this criterion selects set A (Table~\ref{tab:s8-sets}). Several other sets yield comparable values of $R$. To assess how the inferred Hamiltonian depends on the relative importance assigned to different measurements, we also consider three parameter sets that favor the INS spectra (B), the bulk magnetic properties (C), and the M-point spectra (D). All four sets remain on the Pareto front after averaging the errors over the two sets of disorder configurations.

\onecolumngrid
\clearpage
\newcommand{\sfigstart}{\noindent\begin{minipage}{\textwidth}\defSfigure\centering}
\makeatletter
\def\defSfigure{\def\@captype{figure}}
\def\defStable{\def\@captype{table}}
\makeatother
\newcommand{\stabstart}{\noindent\begin{minipage}{\textwidth}\defStable\centering}
\sfigstart
\includegraphics[width=.988\linewidth]{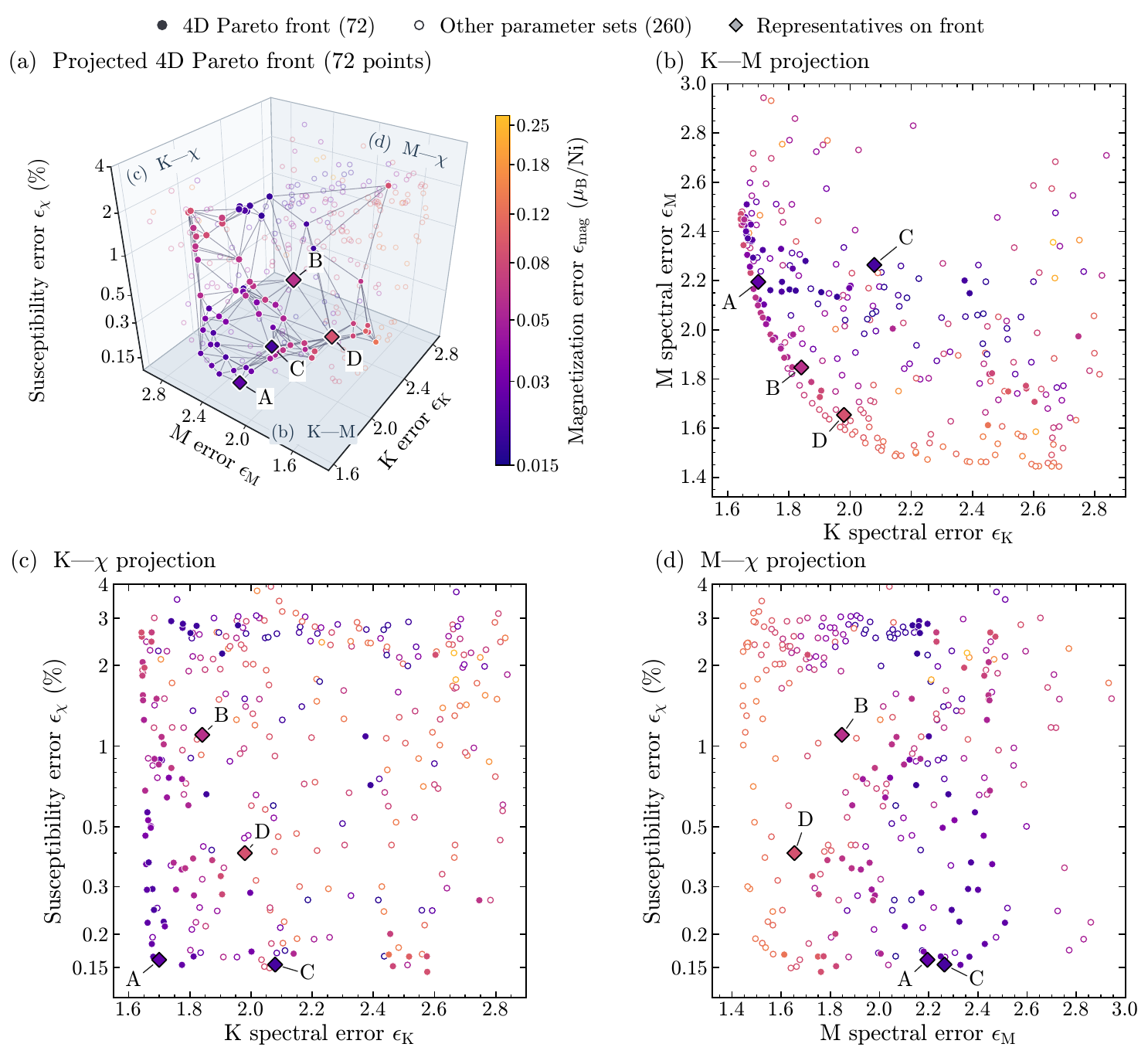}
\caption{Multi-objective optimization of the spin Hamiltonian using the first set of 20 disorder configurations. (a) Projection of the four errors onto the three axes $\epsilon_{\rm K}$, $\epsilon_{\rm M}$ and $\epsilon_\chi$. Color indicates $\epsilon_{\rm mag}$. Filled symbols mark the 72 sets on the original Pareto front among the 185 sets satisfying the magnetization stability requirement. Open circles denote the remaining search sets, including those excluded by this requirement. Diamonds identify sets A--D (Table~\ref{tab:s8-sets}). Thin lines connect Pareto-optimal points by triangulation as a guide to the eye. (b)--(d) Projections onto the K--M, K--$\chi$ and M--$\chi$ planes indicated in (a). Smaller errors indicate closer agreement. A parameter set on the four-dimensional Pareto front may lie inside the projected front. For clarity, the axes extend to $\epsilon_{\rm M}=3$ and $\epsilon_\chi=4\%$ where applicable. All 72 Pareto-optimal sets lie within these limits.}
\label{fig:s8-pareto}
\end{minipage}\par
\smallskip
\stabstart
\caption{Representative parameter sets A--D and their objective functions averaged over two independent sets of 20 disorder configurations each. $J_0$, $J_1$ and $D$ are in meV, $\kappa=(1+\delta)/(1-\delta)$ is the ratio of strong to weak in-plane exchange interactions, and $\epsilon_{\mathrm{mag}}$ is in $\mu_{\mathrm B}$/Ni. The second column indicates the observables favored by each representative solution.}
\label{tab:s8-sets}
\begin{tabular*}{\linewidth}{@{\extracolsep{\fill}}llrrrrrrrrrr@{}}
\hline\hline
Set & Priority & $J_0$ & $J_1$ & $\delta$ & $D$ & $g_c$ & $\kappa$ & $\epsilon_{\rm K}$ & $\epsilon_{\rm M}$ & $\epsilon_{\rm mag}$ & $\epsilon_\chi$ (\%)\\
\hline
A & Balanced & $-0.1650$ & 1.0083 & 0.4344 & 0.3852 & 2.3005 & 2.54 & 1.689 & 2.203 & 0.0254 & 0.160 \\
B & INS & $-0.1426$ & 0.9989 & 0.4893 & 0.4131 & 2.2857 & 2.92 & 1.824 & 1.851 & 0.0589 & 1.102 \\
C & Bulk & $-0.1949$ & 1.0238 & 0.4390 & 0.4439 & 2.3029 & 2.57 & 2.093 & 2.270 & 0.0210 & 0.154 \\
D & M point & $-0.0955$ & 1.0098 & 0.5220 & 0.4425 & 2.2977 & 3.18 & 1.966 & 1.655 & 0.0888 & 0.400 \\
\hline\hline
\end{tabular*}
\end{minipage}\par
\clearpage
\sfigstart
\includegraphics[width=.865\linewidth]{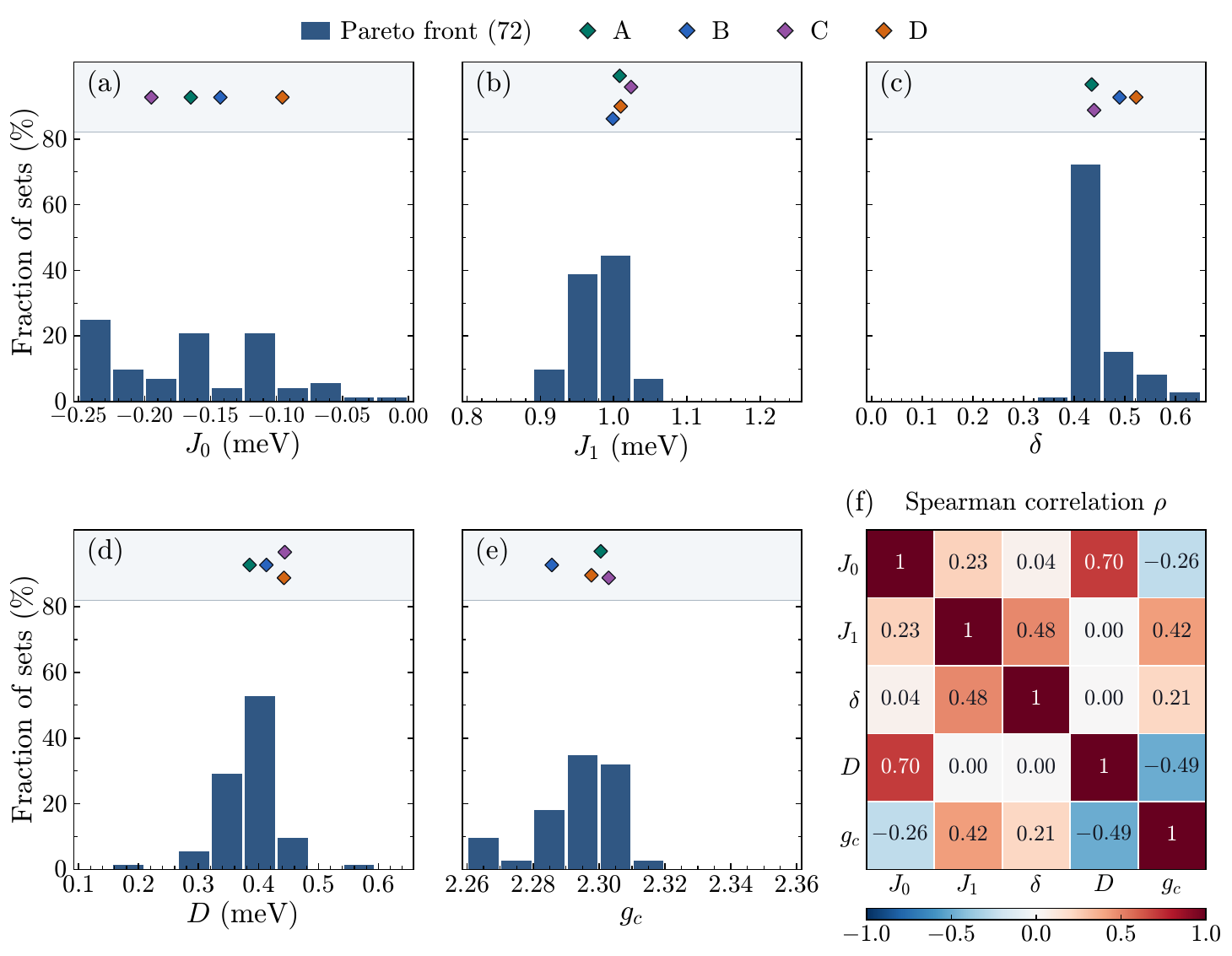}
\caption{Distributions and correlations of the Hamiltonian parameters for the 72 sets on the original Pareto front. (a)--(e) Histograms of $J_0$, $J_1$, $\delta$, $D$, and $g_c$, respectively, spanning the search ranges in Table~\ref{tab:s8-ranges}. Colored diamonds indicate sets A--D (Table~\ref{tab:s8-sets}). Because the optimization samples parameter space adaptively, the histograms do not represent probability distributions. (f) Spearman rank correlation coefficients among the five parameters.}
\label{fig:s8-parameters}
\end{minipage}\par
\medskip
\twocolumngrid

Among the 72 parameter sets on the original Pareto front [Figs.~\ref{fig:s8-parameters}(a)--\ref{fig:s8-parameters}(e)], the average in-plane exchange $J_1$ is well constrained to 0.91--1.03~meV, and the $g$ factor clusters around $g_c=2.30$. In contrast, the intradimer exchange $J_0$ spans nearly the entire search range, while most values of the single-ion anisotropy $D$ fall between 0.35 and 0.43~meV. The strongest correlation occurs between $J_0$ and $D$ [Fig.~\ref{fig:s8-parameters}(f)], with stronger ferromagnetic intradimer exchange generally accompanied by weaker easy-axis anisotropy.

Despite this uncertainty, all 72 parameter sets favor substantial exchange disorder [Fig.~\ref{fig:s8-parameters}(c)]. The minimum disorder strength is $\delta=0.385$, corresponding to a ratio of strong to weak exchange interactions
\begin{equation}
\kappa=\frac{J_{\rm strong}}{J_{\rm weak}}=\frac{1+\delta}{1-\delta}\geq 2.25.
\label{eq:s8-contrast}
\end{equation}
This lower bound remains unchanged when we average the errors over two independent sets of 20 disorder configurations each. Furthermore, all 32 parameter sets tested with $\delta<0.30$ in the original search yield poorer agreement than set A for each of the four observables, irrespective of their relative weights.

\onecolumngrid
\clearpage
\sfigstart
\includegraphics[width=.739\linewidth]{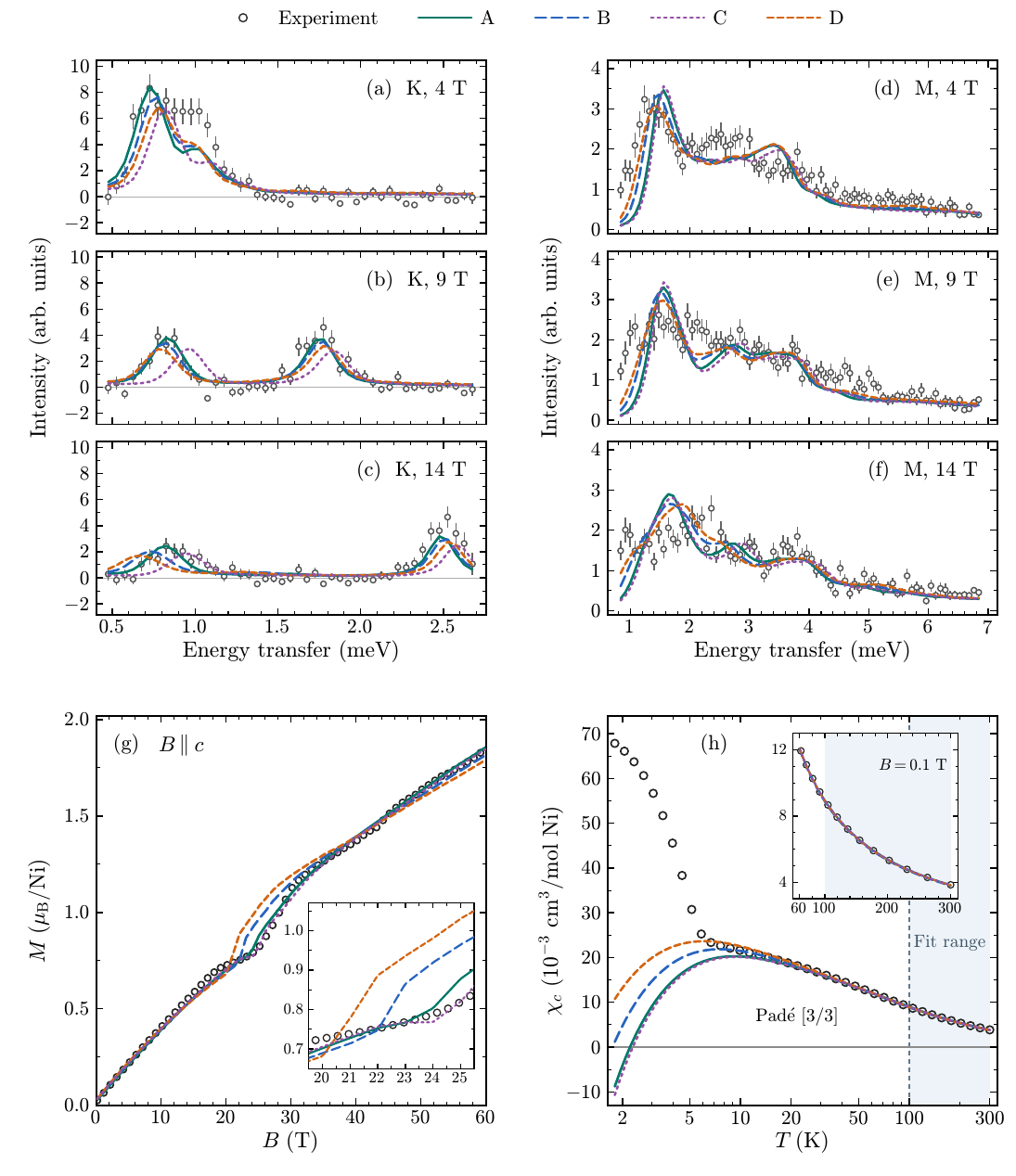}
\caption{Four observables used in the fit for $B\parallel c$. Open circles show measurements and lines show calculations for sets A--D (Table~\ref{tab:s8-sets}). Energy scans at the K point (a)--(c) and the M point (d)--(f) at 4, 9, and 14~T, from top to bottom. Error bars indicate counting uncertainties. We subtracted an empirical background only from the K-point spectra. Each set uses one intensity scale factor per wave vector across all fields. The fit also includes the zero-field M-point scan. (g) Rising-pulse magnetization and detail of the upper plateau edge (inset). Panels (a)--(g) use the second set of 20 disorder configurations, subject in (g) to the stability and spin-depletion criteria. (h) Susceptibility measured on warming in 0.1~T. Lines show the Pad\'e approximants described in the text. The inset shows the 60--300~K range on a linear scale, with shading indicating the fitting interval.}
\label{fig:s9-fit}\label{fig:s8-spectra}\label{fig:SI-bulk-repeat}\label{fig:s8-bulk}
\end{minipage}\par
\medskip
\noindent\begin{minipage}[t]{\dimexpr(\textwidth-\columnsep)/2\relax}
\setlength{\parindent}{1em}
At the K point, all four parameter sets (Table~\ref{tab:s8-sets}) reproduce the increasing separation of the two excitation branches with field, with set A giving the best agreement [Figs.~\ref{fig:s9-fit}(a)--\ref{fig:s9-fit}(c)]. At the M point, all four reproduce the broad spectrum but underestimate the suppression of the low-energy maximum with increasing field [Figs.~\ref{fig:s9-fit}(d)--\ref{fig:s9-fit}(f)]. Set D, which has the largest $\delta$, gives the best agreement at the M point but predicts a premature rise in magnetization above the one-third plateau. Sets A and C better reproduce the upper plateau boundary [Fig.~\ref{fig:s9-fit}(g)].
\end{minipage}\hfill%
\begin{minipage}[t]{\dimexpr(\textwidth-\columnsep)/2\relax}
\setlength{\parindent}{1em}
All four sets reproduce the susceptibility between 100 and 300~K with relative RMS deviations of 0.15--1.10\% [Fig.~\ref{fig:s9-fit}(h)]. For comparison at lower temperatures, we use a $[3/3]$ Pad\'e approximant to $T\chi_c$~\cite{lohmannTenthOrder2014}, a ratio of two cubic polynomials in $\beta$ that reproduces the high-temperature series through sixth order. The extrapolation becomes unreliable near 2~K, yielding negative susceptibilities for sets A and C. Only the original high-temperature series enters the optimization.
\end{minipage}\par
\clearpage
\sfigstart
\includegraphics[width=\linewidth]{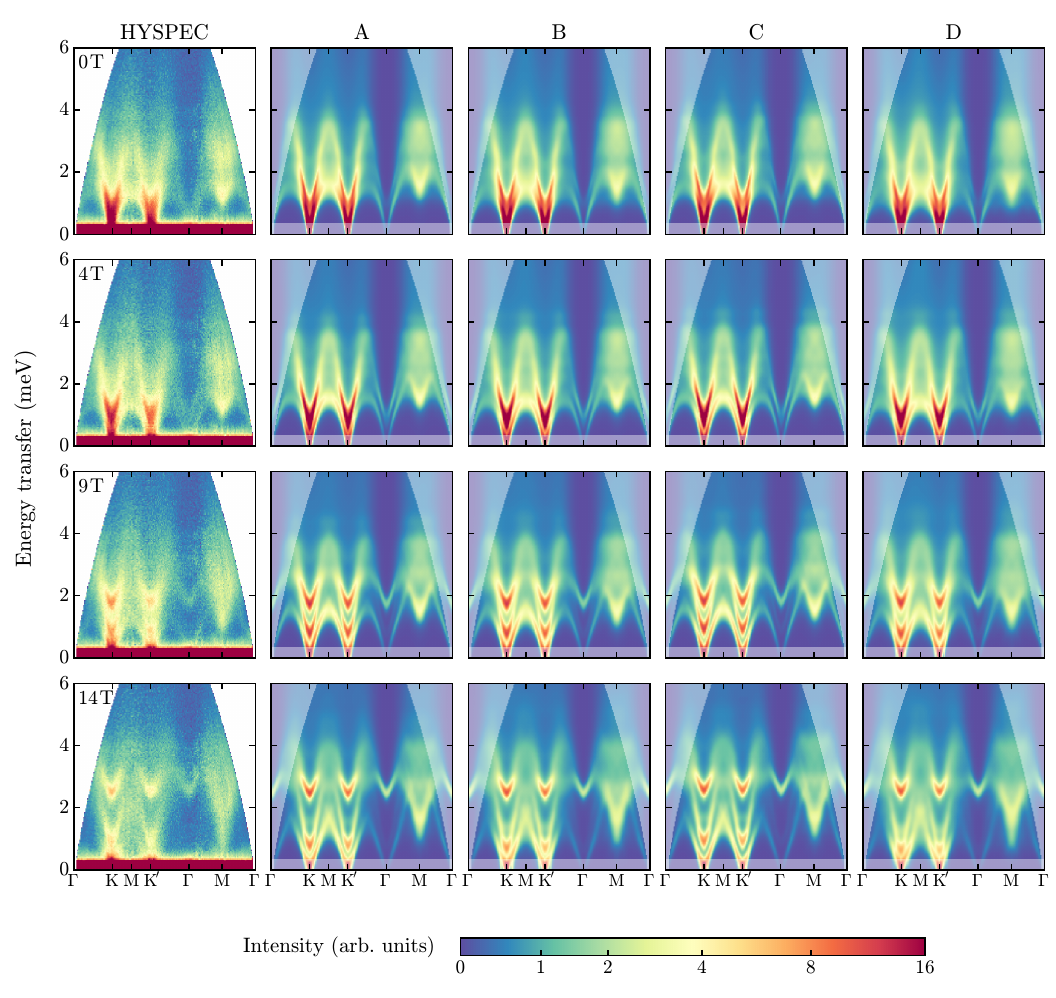}
\caption{Measured and calculated excitation spectra at 0, 4, 9, and 14~T for $B\parallel c$. The first column shows HYSPEC measurements at 1.8~K integrated over $\pm0.100$~\AA$^{-1}$ perpendicular to the path. The remaining columns show the one-loop spectra for parameter sets A--D (Table~\ref{tab:s8-sets}), calculated along the center of the experimental cuts at $l=0$ and averaged over the second set of 20 disorder configurations. White shading marks the same regions as in Fig.~\ref{fig:spectrum}. All panels share an inverse hyperbolic sine color scale.}
\label{fig:s9-maps}
\end{minipage}\par
\medskip
\noindent\begin{minipage}[t]{\dimexpr(\textwidth-\columnsep)/2\relax}
\setlength{\parindent}{1em}
Although the INS fits are restricted to the K and M points, all four parameter sets yield remarkably similar excitation spectra along the full high-symmetry path (Fig.~\ref{fig:s9-maps}). The calculations omit averaging over the transverse momentum window and sample mosaic, accounting in part for the sharper excitations near the K and K$^\prime$ points compared with experiment. At all four fields, set D yields the smallest unweighted RMS deviation from experiment along the full path between 0.6 and 6~meV. Its M-point spectrum also extends to the lowest energies.
\end{minipage}\hfill%
\begin{minipage}[t]{\dimexpr(\textwidth-\columnsep)/2\relax}
\setlength{\parindent}{1em}
We adopt set A as a representative solution because it balances agreement with all four observables. Despite the nearly twofold variation in $|J_0|$, all four parameter sets require the strong bonds to be at least 2.5 times as strong as the weak bonds (Table~\ref{tab:s8-sets}).
\end{minipage}\par
\clearpage
\section{Effects of exchange disorder}
\label{sec:SM-spectra}

\noindent\begin{minipage}[t]{\dimexpr(\textwidth-\columnsep)/2\relax}
\setlength{\parindent}{1em}
To isolate the effects of exchange disorder, we compare set A with its clean counterpart, obtained by setting $\delta=0$ in Eq.~(\ref{eq:s8-plaquette}) while keeping $J_0$, $J_1$, $D$, and $g_c$ fixed. Within linear spin-wave theory, exchange disorder broadens the excitation branches near the M point while leaving distinct modes near the K point (Fig.~\ref{fig:spectrum}). The leading $1/S$ corrections redistribute additional spectral weight into the continuum.

The disordered spectra in Figs.~\ref{fig:spectrum}(j)--\ref{fig:spectrum}(q) are averaged over 20 disorder configurations. For both models, we interpolate the calculated spectra at $l=0$ and average over rotations of $\mathbf Q$ about $c$ using a Gaussian distribution with a FWHM of $8^\circ$. This effective mosaic spread, estimated from a nuclear Bragg peak measured on SEQUOIA, includes instrumental \mbox{broadening}. The spectra are integrated over $\pm0.100$~\AA$^{-1}$ perpendicular to each segment of the path. Although the INS fits were restricted to the K and M points, the calculation also reproduces the upward shift of the weak excitation near the $\Gamma$ point from approximately 1.9~meV at 9~T to 2.6~meV at 14~T [Figs.~\ref{fig:spectrum}(h), \ref{fig:spectrum}(i), \ref{fig:spectrum}(l), and~\ref{fig:spectrum}(m)].
\end{minipage}\hfill%
\begin{minipage}[t]{\dimexpr(\textwidth-\columnsep)/2\relax}
\setlength{\parindent}{1em}
\looseness=1\relax Figure~\ref{fig:SI_hyspec_k_m_comparison} compares the calculated spectra with \mbox{constant-$\mathbf Q$} scans at the K and M points. At zero field, the \mbox{K-point} spectrum, which was excluded from the fit, exhibits a broader peak in the calculation than in experiment, with excess spectral weight at lower energies [Fig.~\ref{fig:SI_hyspec_k_m_comparison}(a)]. At 9 and 14~T, both \mbox{K-point} peaks remain well resolved after averaging over disorder [Figs.~\ref{fig:SI_hyspec_k_m_comparison}(c) and~\ref{fig:SI_hyspec_k_m_comparison}(d)]. The upper peak shows remarkably little variation among disorder configurations. As discussed in the \hyperref[sec:em_plaquette]{\mbox{End Matter}}, most of the spectral weight associated with uniform transverse spin fluctuations lies near this mode. In contrast, the intensity near the low-energy maximum at the M point varies considerably among configurations. At 14~T, this maximum persists in the disorder-averaged spectrum but is barely discernible in~experiment~[Fig.~\ref{fig:SI_hyspec_k_m_comparison}(h)].
\end{minipage}\par
\vspace*{\fill}
\sfigstart
\includegraphics[width=.755\linewidth]{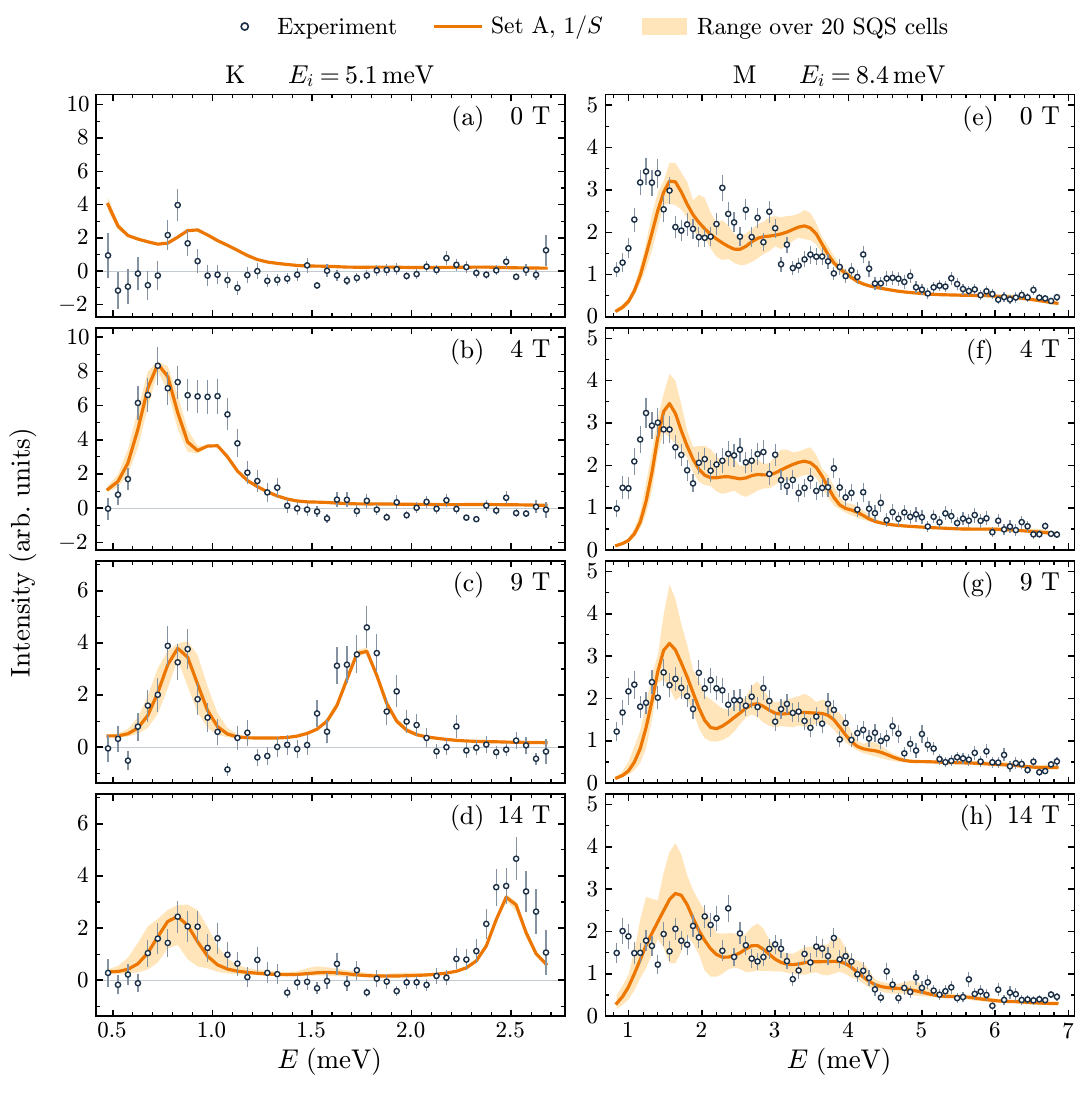}
\caption{Energy scans at the K point [(a)--(d), $E_i=5.1$~meV] and the M point [(e)--(h), $E_i=8.4$~meV] for $B\parallel c$ at 0, 4, 9, and 14~T from top to bottom. The measured intensities are integrated over $\pm0.025$~\AA$^{-1}$ along each in-plane direction. Open circles show HYSPEC data with counting uncertainties. We subtracted an empirical background only from the K-point scans. Orange lines show the one-loop spectra for set A averaged over the same 20 disorder configurations as in Fig.~\ref{fig:s8-spectra}. Shading spans the intensity range at each energy. Each wave vector has one scale factor for all fields, including the zero-field K-point prediction.}
\label{fig:SI_hyspec_k_m_comparison}
\end{minipage}\par
\vspace*{\fill}
\clearpage
\twocolumngrid

\looseness=1\relax To distinguish the roles of local threefold symmetry and intersheet anticorrelation in the magnetization, we construct four disorder models from the same 100 SQSs [Fig.~\ref{fig:SI_magnetization_disorder}]. Starting from Eq.~(\ref{eq:s8-plaquette}), we independently vary whether the three bonds of each Se1-centered plaquette have the same strength and whether corresponding bonds in the two sheets are anticorrelated. To break the local threefold symmetry, we shuffle the bonds along each of the three bond directions. To remove the intersheet anticorrelation, we pair each plaquette pattern with a translated pattern from a different SQS or shuffle the bonds independently in each sheet. In all four models, each sheet contains 18 strong and 18 weak bonds along each direction, preserving both~$J_1$~and~$\delta$.

\begingroup\widowpenalty=10000\relax For the clean model and all four disorder models, we calculate $M_c(B)$ including the longitudinal $1/S$ correction described in Sec.~\ref{sec:SM-computation}. At each field, we average over the disorder realizations that satisfy the stability and spin-depletion criteria. The clean model exhibits a flat one-third plateau from 19.8 to 29.6~T. In contrast, the measured magnetization rises gradually through the plateau and more steeply above $\sim$24~T. Both models with plaquette disorder reproduce this change in slope, whereas shuffling the bonds largely washes out the~plateau~[Fig.~\ref{fig:SI_magnetization_disorder}(a)].\par\endgroup

For each realization of disorder, the Hamiltonian in Eq.~(\ref{eq:s8-hamiltonian}) commutes with the total spin projection along the field. Whenever the collinear up-up-down (UUD) state is stable, the zero-temperature magnetization remains fixed at $M_c=M_{\mathrm{sat}}/3=g_cS\mu_{\mathrm B}/3\simeq0.77\,\mu_{\mathrm B}$ per Ni, even with the longitudinal $1/S$ correction. Plaquette disorder substantially narrows the field interval over which the UUD state is stable, and the boundaries of this interval vary among realizations. For the model in Eq.~(\ref{eq:s8-plaquette}), the fraction of realizations in the UUD state rises from 30\% at 22.5~T to 98\% at 23~T and falls to 19\% at 24~T [Fig.~\ref{fig:SI_magnetization_disorder}(b)]. The magnetization continues to increase with field in realizations with canted spins, giving the disorder-averaged plateau its~finite~slope.

When the three bonds of each Se1-centered triangle have the same strength, the UUD state appears in most realizations, whether the two sheets are anticorrelated or independent. When the bonds are shuffled, the UUD state is almost entirely absent [Fig.~\ref{fig:SI_magnetization_disorder}(b)]. Thus, local threefold symmetry stabilizes the UUD state even in the absence of \mbox{intersheet anticorrelation}.

\par\onecolumngrid
\vspace*{\fill}
\sfigstart
\includegraphics[width=.975\linewidth]{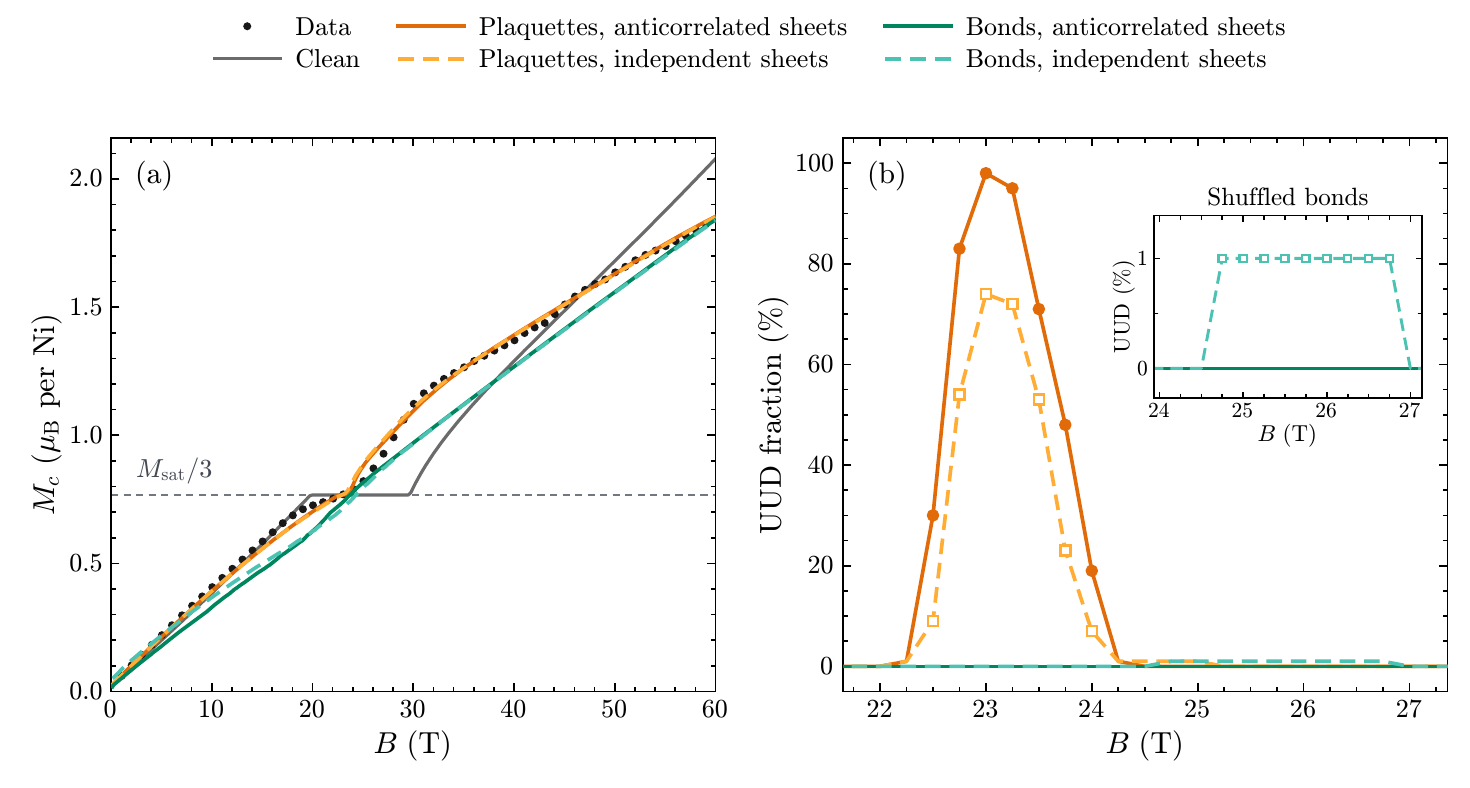}
\caption{Effect of spatial correlations in the exchange disorder on the magnetization for $B\parallel c$. (a) Pulsed-field data (black circles) and calculations for set A. The gray curve shows the clean limit and the horizontal dashed line marks $M_{\mathrm{sat}}/3$. (b) Fraction of the 100 realizations of each disorder model in the collinear UUD state at each field. The field spacing is 0.25~T. The inset enlarges the vertical scale for the two models with shuffled bonds. In both panels, orange curves show the results for plaquette disorder and green curves for shuffled bonds. Solid and dashed colored curves correspond to anticorrelated and independent bond assignments in the two sheets, respectively.}
\label{fig:SI_magnetization_disorder}
\end{minipage}\par
\vspace*{\fill}

\clearpage
\onecolumngrid
\phantomsection\label{sec:SI-refs}
\pdfbookmark[0]{References}{si-references}
\begin{center}\textbf{REFERENCES}\end{center}
\twocolumngrid
\setlength{\bibsep}{0.4pt}
\SIReferences
\label{supp:end}
\end{document}